\documentclass[aps,prl,nobibnotes,twocolumn,superscriptaddress,bibliography]{revtex4-2}

\usepackage{amsfonts}
\usepackage{mathrsfs}
\usepackage{amsmath}
\usepackage{color}
\usepackage{graphicx}
\usepackage{bm}
\usepackage{amssymb}
\usepackage{xspace}
\usepackage{epstopdf}
\usepackage{dcolumn}
\usepackage{longtable}
\usepackage{multirow}
\usepackage{float}
\usepackage{comment}
\usepackage{tabularx}
\usepackage{dsfont}
\usepackage{fontenc}
\usepackage{verbatim}
\usepackage{color}
\usepackage{natbib}
\usepackage{bm}
\usepackage{amssymb}
\usepackage{xspace}
\usepackage{epstopdf}
\usepackage{dcolumn}
\usepackage{multirow}
\usepackage{tabularx}
\usepackage{bbding}
\usepackage{booktabs}
\usepackage{placeins}
\usepackage[colorlinks=true, letterpaper=true, pdfstartview=FitV, linkcolor=blue, citecolor=blue, urlcolor=blue]{hyperref}

\usepackage[colorlinks=true, letterpaper=true, pdfstartview=FitV, linkcolor=blue, citecolor=blue, urlcolor=blue]{hyperref}

\makeatother

\allowdisplaybreaks

\begin{document}

\title{Ferroelectric control of topological charges in charged nodal surfaces}

\author{Zeling Li}
\altaffiliation{These authors contributed equally to this work.}
\address{Research Center for Quantum Physics and Technologies, School of Physical Science and Technology, Inner Mongolia University, Hohhot 010021, China}
\address{Key Laboratory of Semiconductor Photovoltaic Technology and Energy Materials at Universities of Inner Mongolia Autonomous Region, Inner Mongolia University, Hohhot 010021, China}

\author{Yu Liu}
\altaffiliation{These authors contributed equally to this work.}
\address{School of Information Engineering, Ordos Institute of Technology, Ordos, Inner Mongolia 017000, China}

\author{Dongliang Mao}
\address{Research Center for Quantum Physics and Technologies, School of Physical Science and Technology, Inner Mongolia University, Hohhot 010021, China}
\address{Key Laboratory of Semiconductor Photovoltaic Technology and Energy Materials at Universities of Inner Mongolia Autonomous Region, Inner Mongolia University, Hohhot 010021, China}

\author{Lei Wang}
\address{Research Center for Quantum Physics and Technologies, School of Physical Science and Technology, Inner Mongolia University, Hohhot 010021, China}
\address{Inner Mongolia Key Laboratory of Microscale Physics and Atom Innovation, Inner Mongolia University, Hohhot 010021, China}

\author{Botao Fu}
\email{fubotao2008@gmail.com}
\address{College of Physics and Electronic Engineering, Center for Computational Sciences, Sichuan Normal University, Chengdu 610068, China}

\author{Xiao-Ping Li}
\email{xpli@imu.edu.cn}
\address{Research Center for Quantum Physics and Technologies, School of Physical Science and Technology, Inner Mongolia University, Hohhot 010021, China}
\address{Key Laboratory of Semiconductor Photovoltaic Technology and Energy Materials at Universities of Inner Mongolia Autonomous Region, Inner Mongolia University, Hohhot 010021, China}

\begin{abstract}
Charged nodal surfaces (CNSs), as the highest-dimensional degenerate manifolds carrying nontrivial Chern numbers in the Brillouin zone, provide an unique platform for exploring unconventional topological phenomena. However, how to manipulate their topological charges remains largely unexplored. Here, we propose a mechanism for controlling charged nodal surfaces through ferroelectric polarization switching and establish a symmetry-based framework for identifying candidate systems. By combining symmetry analysis and lattice model constructions, we identify 22 chiral space groups that can host charged nodal surfaces, where the associated topological charges can be distributed among one, two, or three nodal surfaces, each exhibiting a distinct Berry curvature geometries. Further considering the constraints imposed by electric polarization, we find that 6 of these space groups allow ferroelectricity, enabling the switching of topological charges through ferroelectric polarization reversal. Based on first-principles calculations, we further identify La(OH)$_3$ and BaAl$_2$O$_4$ as promising phononic platforms hosting ferroelectrically switchable CNSs. Ferroelectric switching reverses the topological charges of the nodal surfaces and associated Weyl points, accompanied by reversed Berry-curvature distributions and winding structures of the associated surface phonon states. Our work establishes ferroelectricity as a means of controlling high-dimensional topological charges and provides a general strategy for designing electrically tunable topological phonon systems.
\end{abstract}

\maketitle

\textit{\textcolor{blue}{Introduction}}\textit{.}
Topological charges, characterized by Chern numbers, are fundamental invariants of band topology~\cite{RevModPhys.88.035005, RevModPhys.82.1959, volovik2003universe}. In three-dimensional momentum space, band degeneracies can form zero-dimensional (0D) nodal points~\cite{murakami2007phase, PhysRevLett.108.140405, PhysRevB.85.195320, PhysRevB.88.125427, PhysRevX.5.011029, meng2020ternary, PhysRevB.103.L081402, bradlyn2016beyond}, one-dimensional (1D) nodal lines~\cite{PhysRevB.84.235126, PhysRevLett.115.036806, PhysRevB.92.045108, fang2016topological, PhysRevLett.117.096401, c7s8-bh4d, PhysRevB.99.121106, PhysRevB.95.235138, PhysRevB.110.235163, feng2017experimental}, or two-dimensional (2D) nodal surfaces~\cite{zhong2016towards, liang2016node, wu2018nodal, zhang2018nodal}. Among these band degeneracies, Weyl points (WPs) are prototypical sources or sinks of Berry curvature, carrying quantized Chern numbers~\cite{RevModPhys.90.015001, PhysRevB.83.205101}. Their nontrivial topology gives rise to protected surface states~\cite{PhysRevB.83.205101} and various unconventional transport and optical phenomena~\cite{nagaosa2020transport, burkov2015chiral, yu2016predicted, de2017quantized, PhysRevB.75.205418, PhysRevB.91.035114, PhysRevLett.125.076801}. Beyond these point-like degeneracies, two-dimensional degenerate manifolds can also carry nonzero Chern numbers, forming charged nodal surfaces (CNSs)~\cite{xiao2017, yang2019observation, xiao2020experimental, chang2018, PhysRevB.100.041118, wilde2021symmetry}. Unlike isolated WPs, CNSs constitute extended sources or sinks of Berry curvature in momentum space, providing a distinct platform for exploring high-dimensional topological phenomena and potentially large topological charges~\cite{ma2021observation, PhysRevLett.129.026401, PhysRevB.105.115118}. Their extended band degeneracies also give rise to characteristic surface states. However, an effective strategy for actively controlling the topological charges of CNSs and their associated surface properties remains to be established.

Ferroelectricity, characterized by switchable spontaneous polarization and nonvolatile electrical tunability~\cite{RevModPhys.77.1083, scott2007applications}, offers a promising route for controlling topological properties. Previous studies have demonstrated that ferroelectric polarization switching can tune the Chern numbers of Chern insulators~\cite{li2025ferroelectric, chen2024selective}, modify the spin textures of topological insulators~\cite{PhysRevB.92.220101, PhysRevB.108.045114, liu2016strain, PhysRevLett.117.076401}, redistribute corner states in higher-order topological phases~\cite{PhysRevB.107.045125, bai2023engineering}, and reverse the chirality of WPs~\cite{mrls-4v3d}. These advances raise the possibility of extending electrical control from point-like topological objects to higher-dimensional band degeneracies. Nevertheless, ferroelectric control of CNSs requires the simultaneous fulfillment of two distinct symmetry conditions. First, the crystalline symmetries must protect the nodal surfaces without forbidding their nonzero Chern numbers. Second, the symmetry relation between the two oppositely polarized states must allow the topological charges of the corresponding nodal surfaces to be reversed. Identifying space groups that satisfy both conditions is therefore essential for realizing ferroelectrically switchable CNSs.

\begin{figure}[t]
\includegraphics[width=8.4cm]{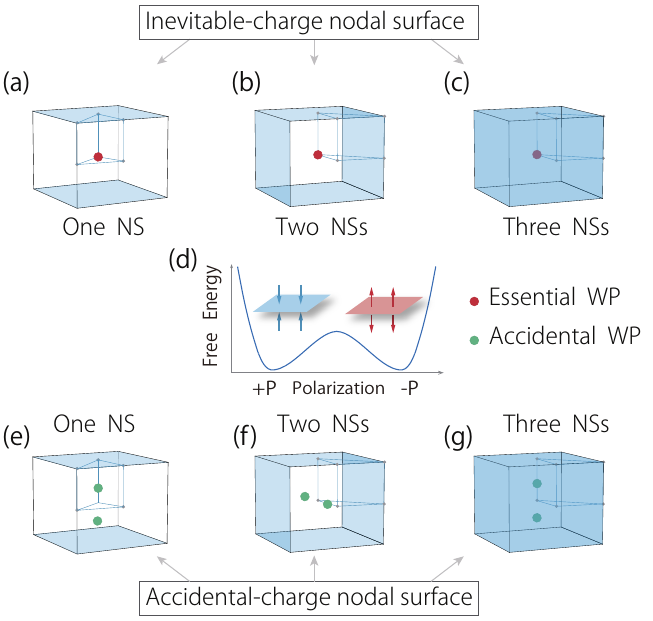}
\caption{Schematic classification of CNSs and their ferroelectric switching. (a)-(c) Nodal surfaces with inevitable topological charges and (e)-(g) accidental topological charges, where the chirality-compensating Weyl points reside at high-symmetry points and along high-symmetry lines, respectively, in systems hosting one, two, and three independent nodal surfaces. Red (green) dots denote essential (accidental) Weyl points. (d) Sign reversal of the CNS Berry curvature induced by ferroelectric polarization switching.
\label{fig1}}
\end{figure}

In this work, we develop a symmetry-based framework for identifying and controlling CNSs through ferroelectric polarization switching. By combining symmetry analysis with lattice model constructions, we identify 22 chiral space groups (SGs) that can host charged CNSs, with configurations involving one, two, or three nodal surfaces in the Brillouin zone (BZ). We further distinguish two types of CNSs according to the nature of the Weyl points (WPs) that compensate their topological charges [Fig.~\ref{fig1}]. For inevitable-charge CNSs, the compensating WPs are symmetry-enforced degeneracies located at high-symmetry points [Figs.~\ref{fig1}(a)--(c)], whereas for accidental-charge CNSs, they arise from accidental band crossings along high-symmetry lines [Figs.~\ref{fig1}(e)--(g)]. By imposing the additional symmetry requirements for ferroelectricity, we identify six space groups in which polarization reversal can switch the topological charges of the CNSs [Fig.~\ref{fig1}(d)].
Guided by this symmetry-based principle, we further apply the framework to phononic systems and identify La(OH)$_3$ and BaAl$_2$O$_4$, both experimentally synthesized compounds, as candidate materials hosting ferroelectrically switchable CNSs. First-principles calculations show that reversing the ferroelectric polarization changes the sign of the topological charges of the nodal surfaces, accompanied by corresponding changes in the Berry curvature distributions and the helicity of the phonon surface states. Our results establish a general symmetry-based strategy for electrically controlling high-dimensional topological charges.

%
\begin{figure}[t]
\includegraphics[width=7cm]{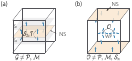}
\caption{Schematic illustrations of topological nodal structures and their Berry curvature distributions in the BZ.  Blue arrows indicate the local Berry curvature. (a) $\mathcal{S}_{2z}\mathcal{T}$-protected nodal surface (NS) in a system breaking inversion $\mathcal{P}$ and mirror $\mathcal{M}$ symmetries ($\mathcal{G} \neq \mathcal{P}, \mathcal{M}$). (b) Coexistence of an NS and two WPs connected by a symmetry operation $\mathcal{O}$ that excludes improper rotations ($\mathcal{O} \neq \mathcal{P}, \mathcal{M}, \mathcal{S}_n$).  
\label{fig2}}
\end{figure}
%


\textit{\textcolor{blue}{General analysis and candidate groups.}} To identify space groups that can host ferroelectrically switchable CNSs, we first establish the symmetry conditions required for a nodal surface to carry a nonzero topological charge. In spinless systems with time-reversal symmetry $\mathcal T$, a twofold screw rotation $S_{2j}$ ($j$= {$x$, $y$, $z$}) combined with $\mathcal T$ can protect a nodal surface on the Brillouin-zone boundary plane $k_j=\pi$. On this plane, the antiunitary symmetry satisfies $(S_{2j}\mathcal T)^2=-1$, enforcing a twofold degeneracy throughout the entire plane~\cite{wu2018nodal}. However, symmetry protection of the nodal degeneracy alone does not guarantee a nonzero Chern number; the Berry curvature must also be compatible with a finite topological charge.

For an $S_{2j}\mathcal T$-protected nodal surface, the Berry curvature normal to the surface obeys
\begin{equation}
\Omega_j(\mathbf{k}_{\parallel},\pi+\delta)
=
-\Omega_j(\mathbf{k}_{\parallel},\pi-\delta),
\end{equation}
where $\mathbf{k}_{\parallel}$ denotes the momentum components parallel to the nodal surface, and $\delta$ is a small momentum displacement normal to the surface. Consequently, the Berry fluxes through two gapped BZ slices ($S_1$, $S_2$) on opposite sides of the nodal surface can have opposite signs [see Fig.~\ref{fig2} (a)], allowing their difference, and hence the Chern charge of the nodal surface, to be nonzero. In contrast, the inversion symmetry $\mathcal P$ or the combined symmetry $S_{2j}M_j\mathcal T$, where $M_j$ denotes the mirror reflection perpendicular to the screw axis, forces the Berry curvature to vanish. Therefore, a nonzero Chern number requires not only the presence of $S_{2j}\mathcal T$ but also the absence of these additional Berry-curvature-forbidding symmetries.

Beyond these local symmetry requirements, the topological charge of a CNS is also constrained by the global charge neutrality of the Brillouin zone. In the systems considered here, the total charge carried by the nodal surfaces is compensated by the net chirality of WPs, according to
\begin{equation}
\sum_i C_{{\rm NS},i}
+
\sum_{\alpha} C_{{\rm WP},\alpha}
=0,
\end{equation}
where $C_{{\rm NS},i}$ and $C_{{\rm WP},\alpha}$ denote the Chern number of the $i$th nodal surface and the chirality of the $\alpha$th WP, respectively~\cite{xiao2017, xiao2020experimental}. Thus, a nonzero total charge of the CNS requires a compensating nonzero net WP chirality [see Fig.~\ref{fig2} (b)]. The symmetry properties of the WPs therefore provide an additional constraint on the candidate space groups. Specifically, proper spatial operations and time reversal preserve WP chirality, whereas improper spatial operations, including inversion, mirror reflection, and rotoinversion, reverse it. Consequently, an improper symmetry can relate symmetry-equivalent WPs with opposite chiralities, enforcing their cancellation in the net WP charge. To avoid such symmetry-enforced cancellation and allow a nonzero compensating WP charge, we restrict our search to the 65 Sohncke space groups, which
contain only proper spatial operations.

Applying these symmetry criteria to the 65 Sohncke space groups, we identify 22 candidate groups that possess the required twofold screw symmetries and can accommodate nodal surfaces together with compensating WPs. Depending on their screw symmetries, these groups can host one, two, or three nodal surfaces. The resulting candidate groups and their corresponding nodal-surface configurations are summarized in Table~\ref{table1}.

The charged nodal surfaces can be distinguished according to the mechanisms responsible for generating their compensating WP charges. In the first scenario, symmetry-enforced WPs occur at high-symmetry momenta and carry a symmetry-determined nonzero net chirality. Global charge neutrality then requires the accompanying nodal surfaces to carry a compensating nonzero Chern number. We refer to such configurations as \textit{inevitable-charge CNSs}, since their nonzero topological charges are enforced by the symmetry-related WP configuration and persist under symmetry-preserving changes of model parameters that retain the relevant band connectivity [Figs.~\ref{fig1}(a)–\ref{fig1}(c)]. In the second scenario, the compensating WPs arise from accidental band crossings along high-symmetry lines. Their existence and net chirality depend on the band ordering and model parameters, so the associated nodal surfaces acquire nonzero Chern numbers only when the required WP configuration is realized [Figs.~\ref{fig1}(e)–\ref{fig1}(g)]. We refer to these as \textit{accidental-charge CNSs}.

Notably, the two mechanisms are not mutually exclusive at the space-group level. The realization of either mechanism in a specific tight-binding model depends on its band representations, which are determined by the Wyckoff positions and the symmetry properties of the chosen orbitals, as well as on the resulting band ordering and connectivity. Consequently, a given space group in the first class
may accommodate different charge-generating mechanisms under different orbital configurations and model parameters. The classification in Table~\ref{table1} therefore summarizes the symmetry-allowed mechanisms rather than assigning each space group to a unique category.
 
\begin{table}[tb]
    \centering
    \renewcommand{\arraystretch}{1.2}
    \caption{Candidate space groups supporting different charge-generating mechanisms of CNSs. SGs denotes space-group numbers, NSs denotes the number of nodal surfaces, and FE switch indicates whether ferroelectric switching is symmetry-allowed.}
    \begin{tabularx}{\columnwidth}{llll}
        \hline\hline
        C-type & NSs & SG (No.) & FE Switch \\
        \hline
        Inevitable & One NS    & 76, 78, 169, 170, 173 & Y \\
        charge     &           & 91, 95, 178, 179, 182; & N \\
                   & Two NSs   & 90, 94;              & N \\
                   & Three NSs & 92, 96;                 & N \\
        \hline
        Accidental & One NS    & 4,                      & Y \\
        charge     &           & 17, 20, 76, 78, 91, 95,  & N \\
                   &           & 169, 170, 173, 178, 179, & N \\
                   &           &                       182; & N \\
                   & Two NSs   & 18, 90, 94;             & N \\
                   & Three NSs & 19, 92, 96, 198, 212, 213; & N \\
        \hline\hline
    \end{tabularx}
    \label{table1}
\end{table}




Having established the symmetry conditions and classified the candidate CNSs, we next examine which space groups allow their topological charges to be controlled by ferroelectric switching. Among the 22 candidate groups, six are polar, namely SGs 4, 76, 78, 169, 170, and 173. For these groups, we consider two oppositely polarized states related by spatial inversion $\mathcal P$, with polarizations $\mathbf P$ and $-\mathbf P$. Since the electric polarization is a polar vector, it reverses its direction under inversion. In contrast, the Berry curvature is an axial vector and remains invariant under inversion, such that $\boldsymbol{\Omega}_{-\mathbf P}(-\mathbf{k})=\boldsymbol{\Omega}_{\mathbf P}(\mathbf{k})$. Consequently, inversion exchanges the two sides of the nodal surface, interchanging the Chern numbers of the corresponding two-dimensional momentum planes. Since the topological charge of a CNS is defined as the difference between these two Chern numbers, it changes sign under inversion, giving
\[
C_{\rm NS}(-\mathbf P)=-C_{\rm NS}(\mathbf P).
\]
Thus, spatial inversion provides a symmetry mechanism for coupling ferroelectric polarization reversal to the reversal of the CNS topological charge [Fig.~\ref{fig1}(d)]. An external electric field can therefore control the topological charge by switching between the two ferroelectric states, while retaining the symmetry protection of the nodal surface~\cite{mrls-4v3d}. Among these six polar groups, five host inevitable-charge CNSs (SGs 76, 78, 169, 170, and 173), whereas SG 4 hosts an accidental-charge CNS. These groups are therefore symmetry-compatible candidates for ferroelectrically switchable CNSs, although their realization in specific materials further requires two stable oppositely polarized states and an accessible switching pathway. The corresponding classifications, numbers and types of nodal surfaces, and compatibility with ferroelectric switching are summarized in Table~\ref{table1}.

\begin{figure*}[t]
\includegraphics[width=16.2cm]{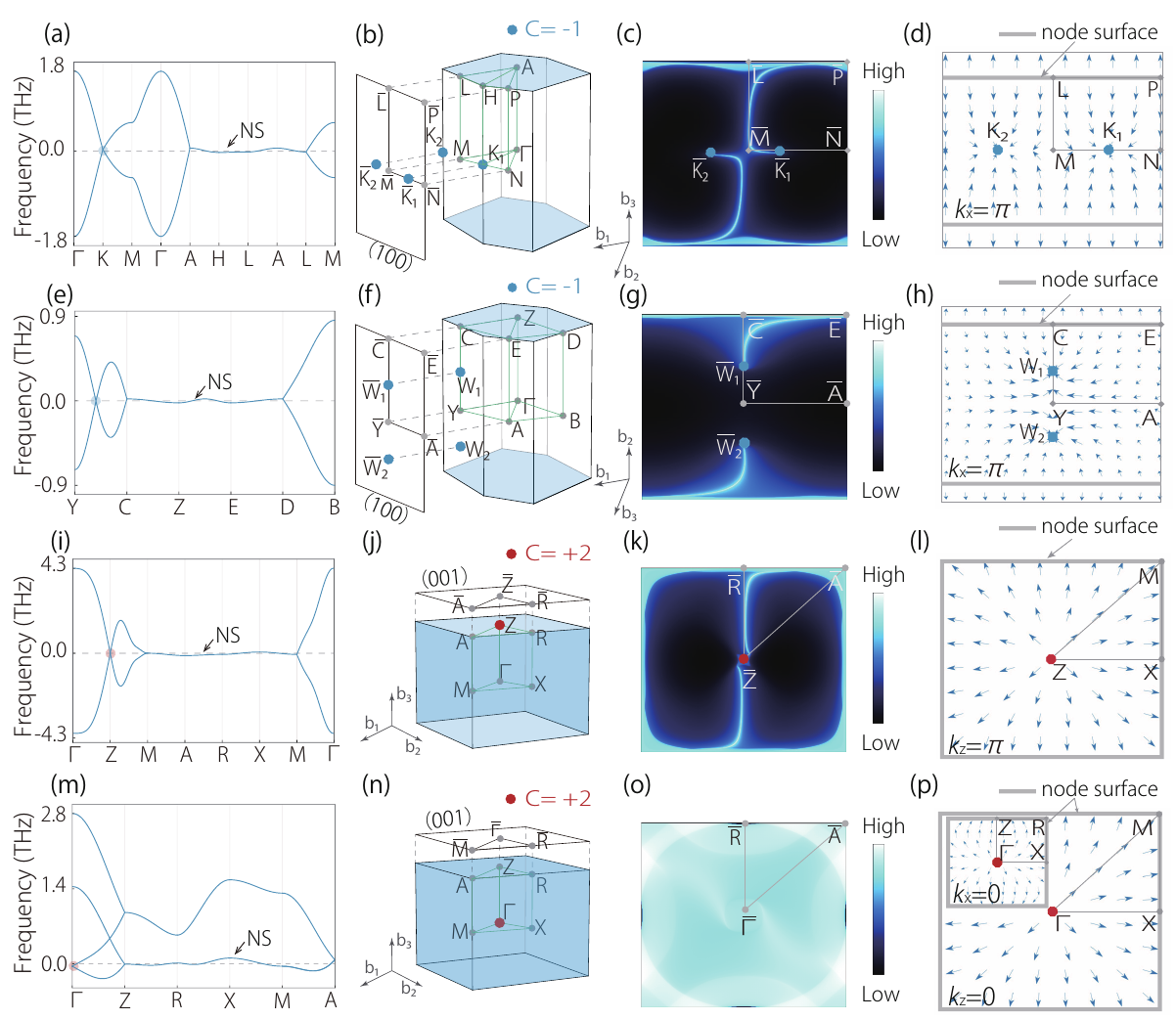}
\caption{Topological properties of lattice models hosting one, two, and three CNSs. (a), (e), (i), and (m) Band structures obtained from the corresponding Hamiltonians given by Eqs.~(S87), (S2), (S52), and (S67), respectively, in the SM~\cite{sm}. (b), (f), (j), and (n) Brillouin zones showing the CNSs (blue planes) and WPs (blue or red spheres) in the corresponding models. (c), (g), (k), and (o) Projected surface Fermi arcs. (d), (h), (l), and (p) Berry curvature distributions around the CNSs and WPs in the corresponding $k$-planes.\label{fig3}}
\end{figure*}

\textit{\textcolor{blue}{Lattice model.}} These models illustrate two distinct mechanisms for generating nonzero topological charges in single CNSs, together with configurations involving multiple intersecting CNSs. Specifically, the SG 173 and SG 4 models represent inevitable- and accidental-charge CNSs, respectively, whereas the SG 94 and SG 96 models demonstrate the formation of connected nodal structures comprising two and three intersecting nodal surfaces, respectively. The orbital configurations, symmetry representations, and explicit tight-binding Hamiltonians are provided in the Supplemental Material (SM)~\cite{sm}.

The SG 173 model (Eq. S87 in SM~\cite{sm}) provides a representative realization of an inevitable-charge CNS, which preserves the threefold rotation symmetry $C_{3z}$, the twofold screw symmetry $\widetilde{C}_{2z}$, and time-reversal symmetry $\mathcal{T}$. As shown in Fig.~\ref{fig3}(a), a nodal surface emerges on the $k_z=\pi$ plane, protected by the antiunitary symmetry ($\widetilde{C}_{2z}$). In addition, the little group at the high-symmetry point $K$ enforces a twofold band degeneracy, which forms a WP $K_1$. Its time-reversal partner, $K_2$, carries the same chirality [Fig.~\ref{fig3}(b)]. Our topological charge calculations confirm that the two WPs carry a total chirality of $-2$. According to global topological charge neutrality, the nodal surface must therefore carry an opposite Chern number of $+2$. Thus, once the symmetry-enforced WP configuration is realized, the nonzero topological charge of the nodal surface is dictated by global charge neutrality, giving rise to an inevitable-charge CNS.

In contrast, the SG 4 model (Eq. S2 in SM~\cite{sm}) exhibits an accidental-charge CNS, whose nonzero topological charge originates from accidental band crossings. As shown in Fig.~\ref{fig3}(e), the model exhibits a nodal surface on the C--Z--E plane. Unlike the SG 173 case, the WPs compensating the nodal-surface charge do not arise from symmetry-enforced degeneracies at high-symmetry momenta. Instead, they emerge from an accidental band inversion at the $Y$ point, which generates a pair of WPs ($W_1$ and $W_2$) with the same chirality along the $Y$--$C$ high-symmetry line [Fig.~\ref{fig3}(f)]. The band crossing is protected by the screw symmetry $\widetilde{C}_{2y}$. The total chirality of the two WPs is compensated by the nodal surface, which therefore carries a nonzero topological charge of $+2$. However, because the existence of these WPs relies on an accidental band inversion, this charge-generating mechanism is not guaranteed by the space-group symmetry alone. We thus identify this configuration as an accidental-charge CNS.

Multiple intersecting CNSs provide another class of topological configurations. For SG 94 (Eq. S52 in SM~\cite{sm}), the band structure exhibits two nodal surfaces on the $k_x=\pi$ and $k_y=\pi$ planes, as shown in Figs.~\ref{fig3}(i) and \ref{fig3}(j). These nodal surfaces are protected by the respective antiunitary symmetries $\widetilde{C}_{2x}\mathcal{T}$ and $\widetilde{C}_{2y}\mathcal{T}$, and intersect to form a connected nodal structure. In addition, a charge-2 WP is located at the $Z$ point. Our topological charge calculations confirm that the WP carries a nonzero Chern number with magnitude two. According to global topological charge neutrality, its chirality is compensated by the total topological charge of the connected nodal structure. Because the two nodal surfaces are connected, their topological charge must be characterized collectively, rather than by assigning independent Chern numbers to the individual planes. This model thus demonstrates that multiple symmetry-protected CNSs can intersect to form a connected nodal structure carrying a nonzero total topological charge.

The SG 96 model (Eq. S67 in SM~\cite{sm}) extends this scenario to three intersecting nodal surfaces. As shown in Figs.~\ref{fig3}(m) and \ref{fig3}(n), nodal surfaces emerge on the $k_x=\pi$, $k_y=\pi$, and $k_z=\pi$ planes, protected by the corresponding antiunitary symmetries $\widetilde{C}_{2x}\mathcal{T}$, $\widetilde{C}_{2y}\mathcal{T}$, and $\widetilde{C}_{2z}\mathcal{T}$. These mutually perpendicular surfaces intersect to form a connected three-dimensional nodal structure. A charge-2 WP is also found at the $\Gamma$ point, whose chirality is compensated by the total topological charge of the connected nodal structure. Together, the SG 94 and SG 96 models demonstrate that multiple CNSs can coexist and collectively carry a nonzero topological charge. Other symmetry-allowed configurations involving two or three accidental-charge CNSs are discussed in the SM~\cite{sm}.

The nonzero topological charges give rise to characteristic surface states in these models. Despite the different mechanisms underlying their topological charges, the single-CNS models of SGs 173 and 4 exhibit similar surface-state features: two Fermi arcs appear on the (100) surface, connecting the projected WPs to the projected nodal surface [Figs.~\ref{fig3}(c) and \ref{fig3}(g)]. A similar connection is observed in the SG 94 model, where two Fermi arcs on the (001) surface extend between the projected $Z$ point and the projected connected two-CNS structure [Fig.~\ref{fig3}(k)]. By contrast, no isolated Fermi arcs are resolved on the (001) surface of the SG 96 model [Fig.~\ref{fig3}(o)]. This is because the projection of the $k_z=\pi$ nodal surface covers the entire surface Brillouin zone, leaving no projected bulk band gap in which isolated surface states can be distinguished. Therefore, the absence of isolated surface arcs does not imply the absence of nontrivial bulk topology.

The Berry-curvature distributions provide a complementary view of the topology and geometry of these nodal configurations. In the single-CNS models, the Berry-curvature vectors are predominantly oriented normal to the nodal plane in its vicinity, forming an extended sheet-like distribution. Away from the nodal surface, the Berry curvature develops localized monopole-like patterns around the WPs [Figs.~\ref{fig3}(d) and \ref{fig3}(h)]. These distributions provide a momentum-space picture of the topological charge compensation between the extended nodal surface and the localized WPs. As the number of nodal surfaces increases, the Berry-curvature distribution becomes more intricate and reflects the connectivity of the nodal structures. In the two-CNS model, a fence-like pattern develops in the momentum-space region associated with the intersecting nodal surfaces [Fig.~\ref{fig3}(l)]. In the three-CNS model, the mutually perpendicular nodal planes give rise to a three-wall-like distribution, as illustrated by the $k_z=0$ and $k_x=0$ Brillouin-zone cross sections [Fig.~\ref{fig3}(p)]. These results illustrate how the geometry and connectivity of multiple CNSs are reflected in their surrounding Berry-curvature distributions.

\begin{figure}[b]
\includegraphics[width=8.5cm]{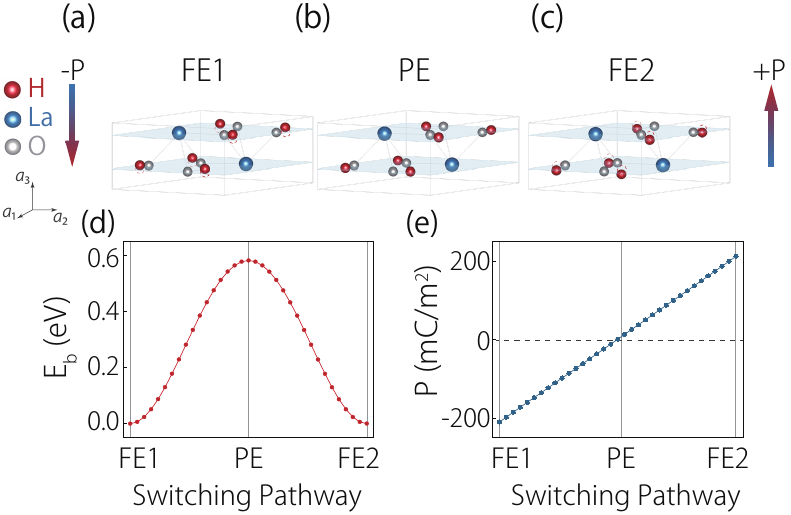}
\caption{Crystal structures and ferroelectric switching in La(OH)$_{3}$. (a)-(c) Crystal structures in the (a) FE1, (b) PE, and (c) FE2 states. (d) Calculated energy barrier and (e) polarization $\mathbf{P}$ along the ferroelectric switching pathway between FE1 and FE2.
\label{fig4}}
\end{figure}
\begin{figure*}[t]
\includegraphics[width=16.2cm]{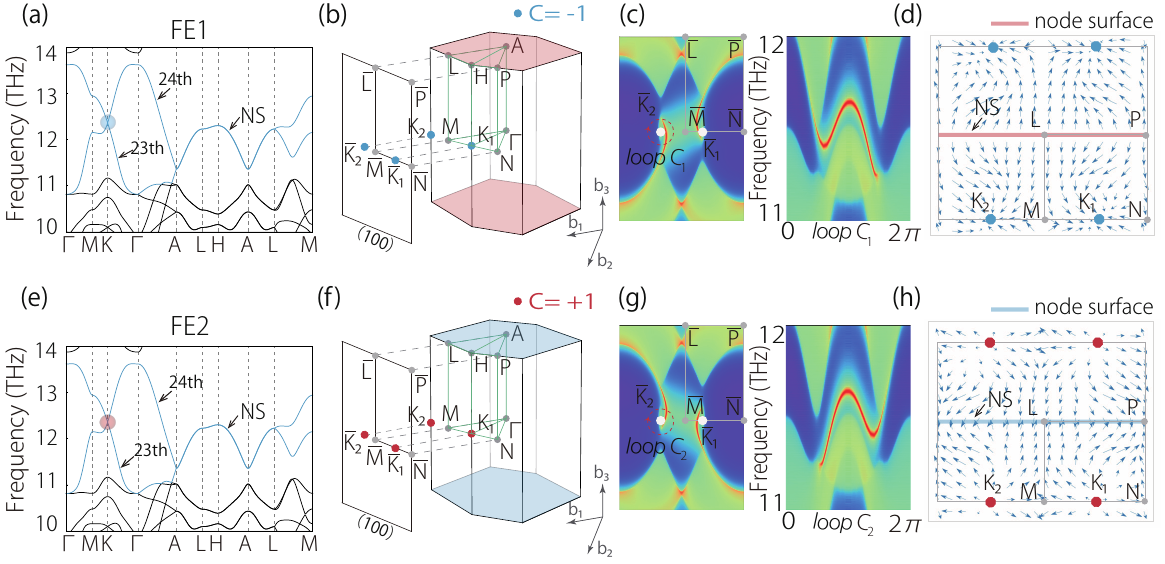}
\caption{Phonon spectra and topological properties of $\mathrm{La(OH)_3}$. (a)-(d) Results for the FE1 state: (a) calculated phonon dispersion along high-symmetry paths, where the branches forming the CNS are highlighted by blue curves; (b) bulk and surface BZs showing the CNS and WPs; (c) projected spectra on the (100) surface, showing surface Fermi arcs (left) and the corresponding surface band dispersion along the closed loop (right); and (d) Berry curvature distribution in the $k_x = \pi$ plane. (e)-(h) Same as (a)-(d), but for the FE2 state.
\label{fig5}}
\end{figure*}

\textit{\textcolor{blue}{Material realization.}} Symmetry analysis and tight-binding models establish a general framework for realizing ferroelectrically switchable CNSs. In electronic systems, however, the coexistence of ferroelectric polarization and topological metallic states near the Fermi level can be challenging, partly because free carriers screen the electrostatic interactions associated with ferroelectricity. Phonon bands offer an alternative platform for exploring this mechanism. In the absence of spin--orbit coupling, nonmagnetic electronic bands and phonon bands share the same spinless time-reversal symmetry, allowing the symmetry conditions derived above to be directly extended to phonon systems. This extension provides a route to realizing ferroelectrically switchable CNSs in the phonon spectra of insulating and semiconducting materials.

Symmetry-based screening, combined with available materials data and previous experimental studies, identifies La(OH)$_3$ and BaAl$_2$O$_4$ as two promising candidates. Both compounds have been experimentally synthesized~\cite{huang1994structural, PhysRevB.65.064105, PhysRevB.79.064111, PhysRevB.93.134108}, and their polar phases belong to space group $P6_3$ (No. 173), one of the candidate groups identified in our symmetry analysis. The phonon band structures of these compounds therefore provide suitable platforms for investigating charged nodal surfaces and their ferroelectric tunability. La(OH)$_3$ is selected as the primary example to illustrate the underlying mechanism, while the corresponding results for BaAl$_2$O$_4$ are provided in SM~\cite{sm}.

La(OH)$_3$ has been identified as a ferroelectric candidate in a first-principles database of ferroelectric materials~\cite{Smidt2020}, and its synthesis has also been experimentally reported~\cite{Hu2007}. However, its ferroelectricity has not yet been experimentally established. The predicted polar $P6_3$ structure is therefore of particular interest. Figs.~\ref{fig4}(a)--\ref{fig4}(c) show the two inversion-related polar configurations, denoted as FE1 and FE2, together with the centrosymmetric $P6_3/m$ paraelectric (PE) structure. In the PE phase, the H and O atoms lie within common layers perpendicular to the $z$ direction. 
The phonon dispersion of the PE phase reveals unstable optical modes, indicating its dynamical instability (see Fig.~S1 in the SM~\cite{sm}). In particular, lowest-energy unstable mode at the $\Gamma$ point involves cooperative out-of-plane displacements of H and O atoms in opposite directions, providing the primary polar distortion toward the FE phase. This distortion breaks both inversion symmetry $\mathcal{P}$ and the horizontal mirror symmetry $\mathcal{M}_z$, while preserving the screw symmetry $\widetilde{C}_{6z}$, resulting in the polar space group $P6_3$. The resulting FE structures exhibit no imaginary phonon frequencies, indicating their dynamical stability within the harmonic approximation.

The ferroelectric properties of the polar structures are characterized by the energy profile and out-of-plane polarization along the FE1--PE--FE2 switching pathway. As shown in Fig.~\ref{fig4}(d), the two FE configurations are energetically degenerate and correspond to minima along the calculated pathway, whereas the centrosymmetric PE structure lies at the energy maximum, yielding an energy barrier of approximately $0.6$ eV. Meanwhile, the polarization reverses continuously from approximately $-210$ mC/m$^2$ in FE1 to $+210$ mC/m$^2$ in FE2, passing through zero at the PE configuration [Fig.~\ref{fig4}(e)]. These results establish two dynamically stable, inversion-related polar configurations with opposite out-of-plane polarizations, providing the structural and ferroelectric basis for investigating the switching of phonon topological charges. The finite-temperature stability of the polar phase is further examined using molecular dynamics (MD) simulations, as shown in Fig.~S1(d) in the SM~\cite{sm}. The ferroelectric transition temperature is estimated to be approximately 110 K.

\textit{\textcolor{blue}{Tunable topological properties.}} The phonon band topology of the two inversion-related ferroelectric configurations of La(OH)$_3$ is examined in the frequency range of 10--14 THz, where the relevant band crossings occur. The corresponding computational details and full phonon spectra are provided in the SM~\cite{sm}. In the FE1 configuration, a WP, denoted by $K_1$, appears at the $K$ point due to the crossing of the 23rd and 24th phonon branches [Fig.~\ref{fig5}(a) and \ref{fig5}(b)]. An extended nodal surface is also formed on the H--A--L plane ($k_z=\pi$), protected by the antiunitary symmetry $\widetilde{C}_{2z}\mathcal{T}$. The degeneracy at $K$ is enforced by a two-dimensional irreducible representation of the little group at this high-symmetry point. Time-reversal symmetry requires a partner WP at $K'$ (denoted by $K_2$), carrying the same topological charge. Chern number calculations show that the two WPs carry charges of $-1$ each, while the nodal surface has a total charge of $+2$. The global charge-neutrality condition is therefore satisfied:
\begin{equation}
C_{\rm NS}+C_{K_1}+C_{K_2}=0.
\end{equation}
This realizes the inevitable-charge CNS discussed above, whose nonzero topological charge compensates for the total chirality of the symmetry-related WPs.

Ferroelectric switching reverses this topological charge configuration. Since FE1 and FE2 are related by spatial inversion, their phonon dispersions and the momentum-space locations of the band degeneracies remain essentially unchanged, whereas their topological charges change sign. As shown in Figs.~\ref{fig5}(e) and \ref{fig5}(f), the two WPs in FE2 carry charges of $+1$ each, while the nodal surface has a total charge of $-2$. Thus, reversal of the ferroelectric polarization switches the signs of both the Weyl-point and nodal-surface charges without appreciably altering their momentum-space configuration. This provides a direct means of controlling the bulk topological charges through ferroelectric switching.

The reversal of the bulk charges is also manifested in the surface phonon states. Surface phonon arcs appear on the (100) surface in both ferroelectric configurations, connecting the projected WPs to the projected nodal surface [Figs.~\ref{fig5}(c) and \ref{fig5}(g)]. The surface dispersions along a closed momentum-space loop further reveal a reversal of the winding structure upon polarization switching. In particular, the helicoidal surface dispersion in FE1 is reversed in FE2, consistent with the reversal of the bulk topological charges. These surface states thus provide a complementary signature of the ferroelectrically switchable bulk topology.

The Berry-curvature distributions provide a complementary view of this topological charge reversal. In FE1, the Berry curvature exhibits an extended sheet-like distribution in the vicinity of the nodal surface, together with localized monopole-like features around the WPs [Fig.~\ref{fig5}(d)]. Upon polarization reversal, the Berry-curvature distribution changes sign correspondingly [Fig.~\ref{fig5}(h)], consistent with the reversal of the Chern numbers associated with the nodal surface and WPs.

The same mechanism is also found in BaAl$_2$O$_4$, an experimentally synthesized compound with a well-studied improper ferroelectric phase transition~\cite{huang1994structural, PhysRevB.65.064105, PhysRevB.79.064111, PhysRevB.93.134108}. Its polar phase also belongs to space group $P6_3$ (No. 173), satisfying the symmetry requirements for hosting ferroelectrically switchable CNSs. The calculated phonon band topology exhibits a similar reversal of the topological charges between the two inversion-related polar configurations. This second material example demonstrates that the proposed mechanism is not restricted to La(OH)$_3$. Further structural and topological results for BaAl$_2$O$_4$ are provided in the Fig.~S2 of SM~\cite{sm}.

\begin{figure}[t]
\includegraphics[width=8.4cm]{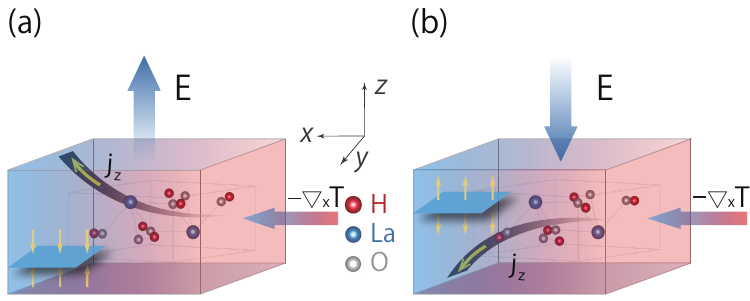}
\caption{SSchematic illustration of the second-order phonon Hall effect. (a), (b) Nonlinear thermal transport under a longitudinal temperature gradient and an external electric field applied along the (a) $+z$ and (b) $-z$ directions. Yellow arrows denote the Berry curvature around the CNS, while curved black arrows schematically illustrate the transverse deflection of the nonlinear thermal current.
\label{fig6}}
\end{figure}

\textit{\textcolor{blue}{Discussions and Conclusions.}} The ferroelectric control of Berry curvature demonstrated above may also provide a pathway for manipulating phonon-mediated nonlinear thermal transport. In particular, the second-order phonon Hall effect, in which a temperature gradient induces a transverse thermal current described by $j_a^Q = \chi_{adb}(\nabla_d T)(\nabla_b T)$, offers a potential probe of Berry-curvature-related transport phenomena~\cite{PhysRevB.107.L241107,im2022ferroelectricity}. For the polar phases of La(OH)$_3$ and BaAl$_2$O$_4$, which belong to the point group $C_6$, symmetry permits two independent nonzero tensor components, $\chi_{zxx}$ and $\chi_{xyz}$ (see details in the SM~\cite{sm}). In particular, $\chi_{zxx}$ describes a thermal current along the polar axis induced by an in-plane temperature gradient. As schematically illustrated in Figs.~\ref{fig6}(a) and \ref{fig6}(b), reversing the ferroelectric polarization reverses the Berry-curvature distribution associated with the CNS, potentially enabling electrical control of the nonlinear phonon Hall response.

In summary, we have established a general symmetry framework for identifying three-dimensional charged nodal surfaces (CNSs) and proposed a ferroelectricity-based scheme for controlling their topological charges. Our analysis identifies 22 spinless space groups that can host charged CNSs, six of which allow for ferroelectric switching of their topological charges. The feasibility of realizing charged CNSs in these groups is further illustrated by explicit tight-binding models, which demonstrate the distinct mechanisms for generating charged CNSs and their connected configurations. Regarding material realization, we identify the experimentally synthesized La(OH)$_3$ and BaAl$_2$O$_4$ as promising platforms for realizing ferroelectrically switchable phonon CNSs. First-principles calculations demonstrate that reversing the ferroelectric polarization reverses the topological charges of the CNSs and associated WPs, providing a route toward electrically controlled topological states. Notably, while the largest reported topological charge of an isolated WP in a crystalline solid is four~\cite{yu2022encyclopedia}, CNSs can theoretically carry unbounded topological charges~\cite{PhysRevB.105.115118}, highlighting their potential for realizing and controlling high-Chern-number topological states.


\textit{\textcolor{blue}{Acknowledgment.}} 
This work is supported by the National Natural Science Foundation of China (Grants No. 12304017, No. 12304086, and No. 12204330). 
The numerical computations were also performed at the Hefei Advanced Computing Center.

\bibliography{ref}

\begin{thebibliography}{72}%
\makeatletter
\providecommand \@ifxundefined [1]{%
 \@ifx{#1\undefined}
}%
\providecommand \@ifnum [1]{%
 \ifnum #1\expandafter \@firstoftwo
 \else \expandafter \@secondoftwo
 \fi
}%
\providecommand \@ifx [1]{%
 \ifx #1\expandafter \@firstoftwo
 \else \expandafter \@secondoftwo
 \fi
}%
\providecommand \natexlab [1]{#1}%
\providecommand \enquote  [1]{``#1''}%
\providecommand \bibnamefont  [1]{#1}%
\providecommand \bibfnamefont [1]{#1}%
\providecommand \citenamefont [1]{#1}%
\providecommand \href@noop [0]{\@secondoftwo}%
\providecommand \href [0]{\begingroup \@sanitize@url \@href}%
\providecommand \@href[1]{\@@startlink{#1}\@@href}%
\providecommand \@@href[1]{\endgroup#1\@@endlink}%
\providecommand \@sanitize@url [0]{\catcode `\\12\catcode `\$12\catcode
  `\&12\catcode `\#12\catcode `\^12\catcode `\_12\catcode `\%12\relax}%
\providecommand \@@startlink[1]{}%
\providecommand \@@endlink[0]{}%
\providecommand \url  [0]{\begingroup\@sanitize@url \@url }%
\providecommand \@url [1]{\endgroup\@href {#1}{\urlprefix }}%
\providecommand \urlprefix  [0]{URL }%
\providecommand \Eprint [0]{\href }%
\providecommand \doibase [0]{https://doi.org/}%
\providecommand \selectlanguage [0]{\@gobble}%
\providecommand \bibinfo  [0]{\@secondoftwo}%
\providecommand \bibfield  [0]{\@secondoftwo}%
\providecommand \translation [1]{[#1]}%
\providecommand \BibitemOpen [0]{}%
\providecommand \bibitemStop [0]{}%
\providecommand \bibitemNoStop [0]{.\EOS\space}%
\providecommand \EOS [0]{\spacefactor3000\relax}%
\providecommand \BibitemShut  [1]{\csname bibitem#1\endcsname}%
\let\auto@bib@innerbib\@empty
\bibitem [{\citenamefont {Chiu}\ \emph {et~al.}(2016)\citenamefont {Chiu},
  \citenamefont {Teo}, \citenamefont {Schnyder},\ and\ \citenamefont
  {Ryu}}]{RevModPhys.88.035005}%
  \BibitemOpen
  \bibfield  {author} {\bibinfo {author} {\bibfnamefont {C.-K.}\ \bibnamefont
  {Chiu}}, \bibinfo {author} {\bibfnamefont {J.~C.~Y.}\ \bibnamefont {Teo}},
  \bibinfo {author} {\bibfnamefont {A.~P.}\ \bibnamefont {Schnyder}},\ and\
  \bibinfo {author} {\bibfnamefont {S.}~\bibnamefont {Ryu}},\ }\bibfield
  {title} {\bibinfo {title} {{Classification of topological quantum matter with
  symmetries}},\ }\href {https://doi.org/10.1103/RevModPhys.88.035005}
  {\bibfield  {journal} {\bibinfo  {journal} {Rev. Mod. Phys.}\ }\textbf
  {\bibinfo {volume} {88}},\ \bibinfo {pages} {035005} (\bibinfo {year}
  {2016})}\BibitemShut {NoStop}%
\bibitem [{\citenamefont {Xiao}\ \emph {et~al.}(2010)\citenamefont {Xiao},
  \citenamefont {Chang},\ and\ \citenamefont {Niu}}]{RevModPhys.82.1959}%
  \BibitemOpen
  \bibfield  {author} {\bibinfo {author} {\bibfnamefont {D.}~\bibnamefont
  {Xiao}}, \bibinfo {author} {\bibfnamefont {M.-C.}\ \bibnamefont {Chang}},\
  and\ \bibinfo {author} {\bibfnamefont {Q.}~\bibnamefont {Niu}},\ }\bibfield
  {title} {\bibinfo {title} {{Berry phase effects on electronic properties}},\
  }\href {https://doi.org/10.1103/RevModPhys.82.1959} {\bibfield  {journal}
  {\bibinfo  {journal} {Rev. Mod. Phys.}\ }\textbf {\bibinfo {volume} {82}},\
  \bibinfo {pages} {1959} (\bibinfo {year} {2010})}\BibitemShut {NoStop}%
\bibitem [{\citenamefont {Volovik}(2003)}]{volovik2003universe}%
  \BibitemOpen
  \bibfield  {author} {\bibinfo {author} {\bibfnamefont {G.~E.}\ \bibnamefont
  {Volovik}},\ }\href
  {https://doi.org/10.1093/acprof:oso/9780199564842.001.0001} {\emph {\bibinfo
  {title} {{Universe in a Helium Droplet}}}}\ (\bibinfo  {publisher} {Oxford
  University Press, Oxford},\ \bibinfo {year} {2003})\BibitemShut {NoStop}%
\bibitem [{\citenamefont {Murakami}(2007)}]{murakami2007phase}%
  \BibitemOpen
  \bibfield  {author} {\bibinfo {author} {\bibfnamefont {S.}~\bibnamefont
  {Murakami}},\ }\bibfield  {title} {\bibinfo {title} {{Phase transition
  between the quantum spin Hall and insulator phases in 3D: emergence of a
  topological gapless phase}},\ }\href
  {https://doi.org/10.1088/1367-2630/9/9/356} {\bibfield  {journal} {\bibinfo
  {journal} {New J. Phys.}\ }\textbf {\bibinfo {volume} {9}},\ \bibinfo {pages}
  {356} (\bibinfo {year} {2007})}\BibitemShut {NoStop}%
\bibitem [{\citenamefont {Young}\ \emph {et~al.}(2012)\citenamefont {Young},
  \citenamefont {Zaheer}, \citenamefont {Teo}, \citenamefont {Kane},
  \citenamefont {Mele},\ and\ \citenamefont {Rappe}}]{PhysRevLett.108.140405}%
  \BibitemOpen
  \bibfield  {author} {\bibinfo {author} {\bibfnamefont {S.~M.}\ \bibnamefont
  {Young}}, \bibinfo {author} {\bibfnamefont {S.}~\bibnamefont {Zaheer}},
  \bibinfo {author} {\bibfnamefont {J.~C.~Y.}\ \bibnamefont {Teo}}, \bibinfo
  {author} {\bibfnamefont {C.~L.}\ \bibnamefont {Kane}}, \bibinfo {author}
  {\bibfnamefont {E.~J.}\ \bibnamefont {Mele}},\ and\ \bibinfo {author}
  {\bibfnamefont {A.~M.}\ \bibnamefont {Rappe}},\ }\bibfield  {title} {\bibinfo
  {title} {{Dirac Semimetal in Three Dimensions}},\ }\href
  {https://doi.org/10.1103/PhysRevLett.108.140405} {\bibfield  {journal}
  {\bibinfo  {journal} {Phys. Rev. Lett.}\ }\textbf {\bibinfo {volume} {108}},\
  \bibinfo {pages} {140405} (\bibinfo {year} {2012})}\BibitemShut {NoStop}%
\bibitem [{\citenamefont {Wang}\ \emph {et~al.}(2012)\citenamefont {Wang},
  \citenamefont {Sun}, \citenamefont {Chen}, \citenamefont {Franchini},
  \citenamefont {Xu}, \citenamefont {Weng}, \citenamefont {Dai},\ and\
  \citenamefont {Fang}}]{PhysRevB.85.195320}%
  \BibitemOpen
  \bibfield  {author} {\bibinfo {author} {\bibfnamefont {Z.}~\bibnamefont
  {Wang}}, \bibinfo {author} {\bibfnamefont {Y.}~\bibnamefont {Sun}}, \bibinfo
  {author} {\bibfnamefont {X.-Q.}\ \bibnamefont {Chen}}, \bibinfo {author}
  {\bibfnamefont {C.}~\bibnamefont {Franchini}}, \bibinfo {author}
  {\bibfnamefont {G.}~\bibnamefont {Xu}}, \bibinfo {author} {\bibfnamefont
  {H.}~\bibnamefont {Weng}}, \bibinfo {author} {\bibfnamefont {X.}~\bibnamefont
  {Dai}},\ and\ \bibinfo {author} {\bibfnamefont {Z.}~\bibnamefont {Fang}},\
  }\bibfield  {title} {\bibinfo {title} {{Dirac semimetal and topological phase
  transitions in ${A}_{3}$Bi ($A=\text{Na}$, K, Rb)}},\ }\href
  {https://doi.org/10.1103/PhysRevB.85.195320} {\bibfield  {journal} {\bibinfo
  {journal} {Phys. Rev. B}\ }\textbf {\bibinfo {volume} {85}},\ \bibinfo
  {pages} {195320} (\bibinfo {year} {2012})}\BibitemShut {NoStop}%
\bibitem [{\citenamefont {Wang}\ \emph {et~al.}(2013)\citenamefont {Wang},
  \citenamefont {Weng}, \citenamefont {Wu}, \citenamefont {Dai},\ and\
  \citenamefont {Fang}}]{PhysRevB.88.125427}%
  \BibitemOpen
  \bibfield  {author} {\bibinfo {author} {\bibfnamefont {Z.}~\bibnamefont
  {Wang}}, \bibinfo {author} {\bibfnamefont {H.}~\bibnamefont {Weng}}, \bibinfo
  {author} {\bibfnamefont {Q.}~\bibnamefont {Wu}}, \bibinfo {author}
  {\bibfnamefont {X.}~\bibnamefont {Dai}},\ and\ \bibinfo {author}
  {\bibfnamefont {Z.}~\bibnamefont {Fang}},\ }\bibfield  {title} {\bibinfo
  {title} {{Three-dimensional Dirac semimetal and quantum transport in
  Cd${}_{3}$As${}_{2}$}},\ }\href {https://doi.org/10.1103/PhysRevB.88.125427}
  {\bibfield  {journal} {\bibinfo  {journal} {Phys. Rev. B}\ }\textbf {\bibinfo
  {volume} {88}},\ \bibinfo {pages} {125427} (\bibinfo {year}
  {2013})}\BibitemShut {NoStop}%
\bibitem [{\citenamefont {Weng}\ \emph
  {et~al.}(2015{\natexlab{a}})\citenamefont {Weng}, \citenamefont {Fang},
  \citenamefont {Fang}, \citenamefont {Bernevig},\ and\ \citenamefont
  {Dai}}]{PhysRevX.5.011029}%
  \BibitemOpen
  \bibfield  {author} {\bibinfo {author} {\bibfnamefont {H.}~\bibnamefont
  {Weng}}, \bibinfo {author} {\bibfnamefont {C.}~\bibnamefont {Fang}}, \bibinfo
  {author} {\bibfnamefont {Z.}~\bibnamefont {Fang}}, \bibinfo {author}
  {\bibfnamefont {B.~A.}\ \bibnamefont {Bernevig}},\ and\ \bibinfo {author}
  {\bibfnamefont {X.}~\bibnamefont {Dai}},\ }\bibfield  {title} {\bibinfo
  {title} {{Weyl Semimetal Phase in Noncentrosymmetric Transition-Metal
  Monophosphides}},\ }\href {https://doi.org/10.1103/PhysRevX.5.011029}
  {\bibfield  {journal} {\bibinfo  {journal} {Phys. Rev. X}\ }\textbf {\bibinfo
  {volume} {5}},\ \bibinfo {pages} {011029} (\bibinfo {year}
  {2015}{\natexlab{a}})}\BibitemShut {NoStop}%
\bibitem [{\citenamefont {Meng}\ \emph {et~al.}(2020)\citenamefont {Meng},
  \citenamefont {Zhang}, \citenamefont {He}, \citenamefont {Jin}, \citenamefont
  {Dai}, \citenamefont {Liu},\ and\ \citenamefont {Liu}}]{meng2020ternary}%
  \BibitemOpen
  \bibfield  {author} {\bibinfo {author} {\bibfnamefont {W.}~\bibnamefont
  {Meng}}, \bibinfo {author} {\bibfnamefont {X.}~\bibnamefont {Zhang}},
  \bibinfo {author} {\bibfnamefont {T.}~\bibnamefont {He}}, \bibinfo {author}
  {\bibfnamefont {L.}~\bibnamefont {Jin}}, \bibinfo {author} {\bibfnamefont
  {X.}~\bibnamefont {Dai}}, \bibinfo {author} {\bibfnamefont {Y.}~\bibnamefont
  {Liu}},\ and\ \bibinfo {author} {\bibfnamefont {G.}~\bibnamefont {Liu}},\
  }\bibfield  {title} {\bibinfo {title} {{Ternary compound HfCuP: An excellent
  Weyl semimetal with the coexistence of type-I and type-II Weyl nodes}},\
  }\href {https://doi.org/10.1016/j.jare.2020.05.026} {\bibfield  {journal}
  {\bibinfo  {journal} {J. Adv. Res.}\ }\textbf {\bibinfo {volume} {24}},\
  \bibinfo {pages} {523} (\bibinfo {year} {2020})}\BibitemShut {NoStop}%
\bibitem [{\citenamefont {Li}\ \emph {et~al.}(2021)\citenamefont {Li},
  \citenamefont {Deng}, \citenamefont {Fu}, \citenamefont {Li}, \citenamefont
  {Ma}, \citenamefont {Han}, \citenamefont {Zhou}, \citenamefont {Zhou},\ and\
  \citenamefont {Yao}}]{PhysRevB.103.L081402}%
  \BibitemOpen
  \bibfield  {author} {\bibinfo {author} {\bibfnamefont {X.-P.}\ \bibnamefont
  {Li}}, \bibinfo {author} {\bibfnamefont {K.}~\bibnamefont {Deng}}, \bibinfo
  {author} {\bibfnamefont {B.}~\bibnamefont {Fu}}, \bibinfo {author}
  {\bibfnamefont {Y.}~\bibnamefont {Li}}, \bibinfo {author} {\bibfnamefont
  {D.-S.}\ \bibnamefont {Ma}}, \bibinfo {author} {\bibfnamefont
  {J.}~\bibnamefont {Han}}, \bibinfo {author} {\bibfnamefont {J.}~\bibnamefont
  {Zhou}}, \bibinfo {author} {\bibfnamefont {S.}~\bibnamefont {Zhou}},\ and\
  \bibinfo {author} {\bibfnamefont {Y.}~\bibnamefont {Yao}},\ }\bibfield
  {title} {\bibinfo {title} {{Type-III Weyl semimetals:
  ${({\mathrm{TaSe}}_{4})}_{2}\mathrm{I}$}},\ }\href
  {https://doi.org/10.1103/PhysRevB.103.L081402} {\bibfield  {journal}
  {\bibinfo  {journal} {Phys. Rev. B}\ }\textbf {\bibinfo {volume} {103}},\
  \bibinfo {pages} {L081402} (\bibinfo {year} {2021})}\BibitemShut {NoStop}%
\bibitem [{\citenamefont {Bradlyn}\ \emph {et~al.}(2016)\citenamefont
  {Bradlyn}, \citenamefont {Cano}, \citenamefont {Wang}, \citenamefont
  {Vergniory}, \citenamefont {Felser}, \citenamefont {Cava},\ and\
  \citenamefont {Bernevig}}]{bradlyn2016beyond}%
  \BibitemOpen
  \bibfield  {author} {\bibinfo {author} {\bibfnamefont {B.}~\bibnamefont
  {Bradlyn}}, \bibinfo {author} {\bibfnamefont {J.}~\bibnamefont {Cano}},
  \bibinfo {author} {\bibfnamefont {Z.}~\bibnamefont {Wang}}, \bibinfo {author}
  {\bibfnamefont {M.}~\bibnamefont {Vergniory}}, \bibinfo {author}
  {\bibfnamefont {C.}~\bibnamefont {Felser}}, \bibinfo {author} {\bibfnamefont
  {R.~J.}\ \bibnamefont {Cava}},\ and\ \bibinfo {author} {\bibfnamefont
  {B.~A.}\ \bibnamefont {Bernevig}},\ }\bibfield  {title} {\bibinfo {title}
  {{Beyond Dirac and Weyl fermions: Unconventional quasiparticles in
  conventional crystals}},\ }\href {https://doi.org/10.1126/science.aaf5037}
  {\bibfield  {journal} {\bibinfo  {journal} {Science}\ }\textbf {\bibinfo
  {volume} {353}},\ \bibinfo {pages} {aaf5037} (\bibinfo {year}
  {2016})}\BibitemShut {NoStop}%
\bibitem [{\citenamefont {Burkov}\ \emph {et~al.}(2011)\citenamefont {Burkov},
  \citenamefont {Hook},\ and\ \citenamefont {Balents}}]{PhysRevB.84.235126}%
  \BibitemOpen
  \bibfield  {author} {\bibinfo {author} {\bibfnamefont {A.~A.}\ \bibnamefont
  {Burkov}}, \bibinfo {author} {\bibfnamefont {M.~D.}\ \bibnamefont {Hook}},\
  and\ \bibinfo {author} {\bibfnamefont {L.}~\bibnamefont {Balents}},\
  }\bibfield  {title} {\bibinfo {title} {{Topological nodal semimetals}},\
  }\href {https://doi.org/10.1103/PhysRevB.84.235126} {\bibfield  {journal}
  {\bibinfo  {journal} {Phys. Rev. B}\ }\textbf {\bibinfo {volume} {84}},\
  \bibinfo {pages} {235126} (\bibinfo {year} {2011})}\BibitemShut {NoStop}%
\bibitem [{\citenamefont {Kim}\ \emph {et~al.}(2015)\citenamefont {Kim},
  \citenamefont {Wieder}, \citenamefont {Kane},\ and\ \citenamefont
  {Rappe}}]{PhysRevLett.115.036806}%
  \BibitemOpen
  \bibfield  {author} {\bibinfo {author} {\bibfnamefont {Y.}~\bibnamefont
  {Kim}}, \bibinfo {author} {\bibfnamefont {B.~J.}\ \bibnamefont {Wieder}},
  \bibinfo {author} {\bibfnamefont {C.~L.}\ \bibnamefont {Kane}},\ and\
  \bibinfo {author} {\bibfnamefont {A.~M.}\ \bibnamefont {Rappe}},\ }\bibfield
  {title} {\bibinfo {title} {{Dirac Line Nodes in Inversion-Symmetric
  Crystals}},\ }\href {https://doi.org/10.1103/PhysRevLett.115.036806}
  {\bibfield  {journal} {\bibinfo  {journal} {Phys. Rev. Lett.}\ }\textbf
  {\bibinfo {volume} {115}},\ \bibinfo {pages} {036806} (\bibinfo {year}
  {2015})}\BibitemShut {NoStop}%
\bibitem [{\citenamefont {Weng}\ \emph
  {et~al.}(2015{\natexlab{b}})\citenamefont {Weng}, \citenamefont {Liang},
  \citenamefont {Xu}, \citenamefont {Yu}, \citenamefont {Fang}, \citenamefont
  {Dai},\ and\ \citenamefont {Kawazoe}}]{PhysRevB.92.045108}%
  \BibitemOpen
  \bibfield  {author} {\bibinfo {author} {\bibfnamefont {H.}~\bibnamefont
  {Weng}}, \bibinfo {author} {\bibfnamefont {Y.}~\bibnamefont {Liang}},
  \bibinfo {author} {\bibfnamefont {Q.}~\bibnamefont {Xu}}, \bibinfo {author}
  {\bibfnamefont {R.}~\bibnamefont {Yu}}, \bibinfo {author} {\bibfnamefont
  {Z.}~\bibnamefont {Fang}}, \bibinfo {author} {\bibfnamefont {X.}~\bibnamefont
  {Dai}},\ and\ \bibinfo {author} {\bibfnamefont {Y.}~\bibnamefont {Kawazoe}},\
  }\bibfield  {title} {\bibinfo {title} {{Topological node-line semimetal in
  three-dimensional graphene networks}},\ }\href
  {https://doi.org/10.1103/PhysRevB.92.045108} {\bibfield  {journal} {\bibinfo
  {journal} {Phys. Rev. B}\ }\textbf {\bibinfo {volume} {92}},\ \bibinfo
  {pages} {045108} (\bibinfo {year} {2015}{\natexlab{b}})}\BibitemShut
  {NoStop}%
\bibitem [{\citenamefont {Fang}\ \emph {et~al.}(2016)\citenamefont {Fang},
  \citenamefont {Weng}, \citenamefont {Dai},\ and\ \citenamefont
  {Fang}}]{fang2016topological}%
  \BibitemOpen
  \bibfield  {author} {\bibinfo {author} {\bibfnamefont {C.}~\bibnamefont
  {Fang}}, \bibinfo {author} {\bibfnamefont {H.}~\bibnamefont {Weng}}, \bibinfo
  {author} {\bibfnamefont {X.}~\bibnamefont {Dai}},\ and\ \bibinfo {author}
  {\bibfnamefont {Z.}~\bibnamefont {Fang}},\ }\bibfield  {title} {\bibinfo
  {title} {{Topological nodal line semimetals}},\ }\href
  {https://doi.org/10.1088/1674-1056/25/11/117106} {\bibfield  {journal}
  {\bibinfo  {journal} {Chin. Phys. B}\ }\textbf {\bibinfo {volume} {25}},\
  \bibinfo {pages} {117106} (\bibinfo {year} {2016})}\BibitemShut {NoStop}%
\bibitem [{\citenamefont {Li}\ \emph {et~al.}(2016)\citenamefont {Li},
  \citenamefont {Ma}, \citenamefont {Cheng}, \citenamefont {Wang},
  \citenamefont {Li}, \citenamefont {Zhang}, \citenamefont {Li},\ and\
  \citenamefont {Chen}}]{PhysRevLett.117.096401}%
  \BibitemOpen
  \bibfield  {author} {\bibinfo {author} {\bibfnamefont {R.}~\bibnamefont
  {Li}}, \bibinfo {author} {\bibfnamefont {H.}~\bibnamefont {Ma}}, \bibinfo
  {author} {\bibfnamefont {X.}~\bibnamefont {Cheng}}, \bibinfo {author}
  {\bibfnamefont {S.}~\bibnamefont {Wang}}, \bibinfo {author} {\bibfnamefont
  {D.}~\bibnamefont {Li}}, \bibinfo {author} {\bibfnamefont {Z.}~\bibnamefont
  {Zhang}}, \bibinfo {author} {\bibfnamefont {Y.}~\bibnamefont {Li}},\ and\
  \bibinfo {author} {\bibfnamefont {X.-Q.}\ \bibnamefont {Chen}},\ }\bibfield
  {title} {\bibinfo {title} {{Dirac Node Lines in Pure Alkali Earth Metals}},\
  }\href {https://doi.org/10.1103/PhysRevLett.117.096401} {\bibfield  {journal}
  {\bibinfo  {journal} {Phys. Rev. Lett.}\ }\textbf {\bibinfo {volume} {117}},\
  \bibinfo {pages} {096401} (\bibinfo {year} {2016})}\BibitemShut {NoStop}%
\bibitem [{\citenamefont {Du}\ \emph {et~al.}(2026)\citenamefont {Du},
  \citenamefont {Li}, \citenamefont {Chen}, \citenamefont {Mao}, \citenamefont
  {Wang},\ and\ \citenamefont {Li}}]{c7s8-bh4d}%
  \BibitemOpen
  \bibfield  {author} {\bibinfo {author} {\bibfnamefont {L.}~\bibnamefont
  {Du}}, \bibinfo {author} {\bibfnamefont {Z.}~\bibnamefont {Li}}, \bibinfo
  {author} {\bibfnamefont {J.}~\bibnamefont {Chen}}, \bibinfo {author}
  {\bibfnamefont {D.}~\bibnamefont {Mao}}, \bibinfo {author} {\bibfnamefont
  {L.}~\bibnamefont {Wang}},\ and\ \bibinfo {author} {\bibfnamefont {X.-P.}\
  \bibnamefont {Li}},\ }\bibfield  {title} {\bibinfo {title} {{Weyl-Dirac
  nodal-line phonons with type-selective surface states}},\ }\href
  {https://doi.org/10.1103/c7s8-bh4d} {\bibfield  {journal} {\bibinfo
  {journal} {Phys. Rev. B}\ }\textbf {\bibinfo {volume} {114}},\ \bibinfo
  {pages} {134309} (\bibinfo {year} {2026})}\BibitemShut {NoStop}%
\bibitem [{\citenamefont {Yu}\ \emph {et~al.}(2019{\natexlab{a}})\citenamefont
  {Yu}, \citenamefont {Wu}, \citenamefont {Sheng}, \citenamefont {Zhao},\ and\
  \citenamefont {Yang}}]{PhysRevB.99.121106}%
  \BibitemOpen
  \bibfield  {author} {\bibinfo {author} {\bibfnamefont {Z.-M.}\ \bibnamefont
  {Yu}}, \bibinfo {author} {\bibfnamefont {W.}~\bibnamefont {Wu}}, \bibinfo
  {author} {\bibfnamefont {X.-L.}\ \bibnamefont {Sheng}}, \bibinfo {author}
  {\bibfnamefont {Y.~X.}\ \bibnamefont {Zhao}},\ and\ \bibinfo {author}
  {\bibfnamefont {S.~A.}\ \bibnamefont {Yang}},\ }\bibfield  {title} {\bibinfo
  {title} {{Quadratic and cubic nodal lines stabilized by crystalline
  symmetry}},\ }\href {https://doi.org/10.1103/physrevb.99.121106} {\bibfield
  {journal} {\bibinfo  {journal} {Phys. Rev. B}\ }\textbf {\bibinfo {volume}
  {99}},\ \bibinfo {pages} {121106(R)} (\bibinfo {year}
  {2019}{\natexlab{a}})}\BibitemShut {NoStop}%
\bibitem [{\citenamefont {Niu}\ \emph {et~al.}(2017)\citenamefont {Niu},
  \citenamefont {Buhl}, \citenamefont {Bihlmayer}, \citenamefont {Wortmann},
  \citenamefont {Dai}, \citenamefont {Bl\"ugel},\ and\ \citenamefont
  {Mokrousov}}]{PhysRevB.95.235138}%
  \BibitemOpen
  \bibfield  {author} {\bibinfo {author} {\bibfnamefont {C.}~\bibnamefont
  {Niu}}, \bibinfo {author} {\bibfnamefont {P.~M.}\ \bibnamefont {Buhl}},
  \bibinfo {author} {\bibfnamefont {G.}~\bibnamefont {Bihlmayer}}, \bibinfo
  {author} {\bibfnamefont {D.}~\bibnamefont {Wortmann}}, \bibinfo {author}
  {\bibfnamefont {Y.}~\bibnamefont {Dai}}, \bibinfo {author} {\bibfnamefont
  {S.}~\bibnamefont {Bl\"ugel}},\ and\ \bibinfo {author} {\bibfnamefont
  {Y.}~\bibnamefont {Mokrousov}},\ }\bibfield  {title} {\bibinfo {title}
  {{Two-dimensional topological nodal line semimetal in layered ${X}_{2}Y$
  ($X\phantom{\rule{0.28em}{0ex}}=\phantom{\rule{0.28em}{0ex}}\mathrm{Ca}$, Sr,
  and Ba;
  $Y\phantom{\rule{0.28em}{0ex}}=\phantom{\rule{0.28em}{0ex}}\mathrm{As}$, Sb,
  and Bi)}},\ }\href {https://doi.org/10.1103/PhysRevB.95.235138} {\bibfield
  {journal} {\bibinfo  {journal} {Phys. Rev. B}\ }\textbf {\bibinfo {volume}
  {95}},\ \bibinfo {pages} {235138} (\bibinfo {year} {2017})}\BibitemShut
  {NoStop}%
\bibitem [{\citenamefont {Li}\ \emph {et~al.}(2024)\citenamefont {Li},
  \citenamefont {Cui}, \citenamefont {Wang}, \citenamefont {Wu}, \citenamefont
  {Zhang}, \citenamefont {Yu},\ and\ \citenamefont
  {Yao}}]{PhysRevB.110.235163}%
  \BibitemOpen
  \bibfield  {author} {\bibinfo {author} {\bibfnamefont {X.-P.}\ \bibnamefont
  {Li}}, \bibinfo {author} {\bibfnamefont {C.}~\bibnamefont {Cui}}, \bibinfo
  {author} {\bibfnamefont {L.}~\bibnamefont {Wang}}, \bibinfo {author}
  {\bibfnamefont {W.}~\bibnamefont {Wu}}, \bibinfo {author} {\bibfnamefont
  {Z.}~\bibnamefont {Zhang}}, \bibinfo {author} {\bibfnamefont {Z.-M.}\
  \bibnamefont {Yu}},\ and\ \bibinfo {author} {\bibfnamefont {Y.}~\bibnamefont
  {Yao}},\ }\bibfield  {title} {\bibinfo {title} {{Essentially degenerate
  hidden nodal lines in two-dimensional magnetic layer groups}},\ }\href
  {https://doi.org/10.1103/physrevb.110.235163} {\bibfield  {journal} {\bibinfo
   {journal} {Phys. Rev. B}\ }\textbf {\bibinfo {volume} {110}},\ \bibinfo
  {pages} {235163} (\bibinfo {year} {2024})}\BibitemShut {NoStop}%
\bibitem [{\citenamefont {Feng}\ \emph {et~al.}(2017)\citenamefont {Feng},
  \citenamefont {Fu}, \citenamefont {Kasamatsu}, \citenamefont {Ito},
  \citenamefont {Cheng}, \citenamefont {Liu}, \citenamefont {Feng},
  \citenamefont {Wu}, \citenamefont {Mahatha}, \citenamefont {Sheverdyaeva}
  \emph {et~al.}}]{feng2017experimental}%
  \BibitemOpen
  \bibfield  {author} {\bibinfo {author} {\bibfnamefont {B.}~\bibnamefont
  {Feng}}, \bibinfo {author} {\bibfnamefont {B.}~\bibnamefont {Fu}}, \bibinfo
  {author} {\bibfnamefont {S.}~\bibnamefont {Kasamatsu}}, \bibinfo {author}
  {\bibfnamefont {S.}~\bibnamefont {Ito}}, \bibinfo {author} {\bibfnamefont
  {P.}~\bibnamefont {Cheng}}, \bibinfo {author} {\bibfnamefont {C.-C.}\
  \bibnamefont {Liu}}, \bibinfo {author} {\bibfnamefont {Y.}~\bibnamefont
  {Feng}}, \bibinfo {author} {\bibfnamefont {S.}~\bibnamefont {Wu}}, \bibinfo
  {author} {\bibfnamefont {S.~K.}\ \bibnamefont {Mahatha}}, \bibinfo {author}
  {\bibfnamefont {P.}~\bibnamefont {Sheverdyaeva}}, \emph {et~al.},\ }\bibfield
   {title} {\bibinfo {title} {{Experimental realization of two-dimensional
  Dirac nodal line fermions in monolayer ${\mathrm{Cu}}_{2}$Si}},\ }\href
  {https://doi.org/10.1038/s41467-017-01108-z} {\bibfield  {journal} {\bibinfo
  {journal} {Nat. Commun.}\ }\textbf {\bibinfo {volume} {8}},\ \bibinfo {pages}
  {1007} (\bibinfo {year} {2017})}\BibitemShut {NoStop}%
\bibitem [{\citenamefont {Zhong}\ \emph {et~al.}(2016)\citenamefont {Zhong},
  \citenamefont {Chen}, \citenamefont {Xie}, \citenamefont {Yang},
  \citenamefont {Cohen},\ and\ \citenamefont {Zhang}}]{zhong2016towards}%
  \BibitemOpen
  \bibfield  {author} {\bibinfo {author} {\bibfnamefont {C.}~\bibnamefont
  {Zhong}}, \bibinfo {author} {\bibfnamefont {Y.}~\bibnamefont {Chen}},
  \bibinfo {author} {\bibfnamefont {Y.}~\bibnamefont {Xie}}, \bibinfo {author}
  {\bibfnamefont {S.~A.}\ \bibnamefont {Yang}}, \bibinfo {author}
  {\bibfnamefont {M.~L.}\ \bibnamefont {Cohen}},\ and\ \bibinfo {author}
  {\bibfnamefont {S.}~\bibnamefont {Zhang}},\ }\bibfield  {title} {\bibinfo
  {title} {{Towards three-dimensional Weyl-surface semimetals in graphene
  networks}},\ }\href {https://doi.org/10.1039/c6nr00882h} {\bibfield
  {journal} {\bibinfo  {journal} {Nanoscale}\ }\textbf {\bibinfo {volume}
  {8}},\ \bibinfo {pages} {7232} (\bibinfo {year} {2016})}\BibitemShut
  {NoStop}%
\bibitem [{\citenamefont {Liang}\ \emph {et~al.}(2016)\citenamefont {Liang},
  \citenamefont {Zhou}, \citenamefont {Yu}, \citenamefont {Wang},\ and\
  \citenamefont {Weng}}]{liang2016node}%
  \BibitemOpen
  \bibfield  {author} {\bibinfo {author} {\bibfnamefont {Q.-F.}\ \bibnamefont
  {Liang}}, \bibinfo {author} {\bibfnamefont {J.}~\bibnamefont {Zhou}},
  \bibinfo {author} {\bibfnamefont {R.}~\bibnamefont {Yu}}, \bibinfo {author}
  {\bibfnamefont {Z.}~\bibnamefont {Wang}},\ and\ \bibinfo {author}
  {\bibfnamefont {H.}~\bibnamefont {Weng}},\ }\bibfield  {title} {\bibinfo
  {title} {{Node-surface and node-line fermions from nonsymmorphic lattice
  symmetries}},\ }\href {https://doi.org/10.1103/physrevb.93.085427} {\bibfield
   {journal} {\bibinfo  {journal} {Phys. Rev. B}\ }\textbf {\bibinfo {volume}
  {93}},\ \bibinfo {pages} {085427} (\bibinfo {year} {2016})}\BibitemShut
  {NoStop}%
\bibitem [{\citenamefont {Wu}\ \emph {et~al.}(2018{\natexlab{a}})\citenamefont
  {Wu}, \citenamefont {Liu}, \citenamefont {Li}, \citenamefont {Zhong},
  \citenamefont {Yu}, \citenamefont {Sheng}, \citenamefont {Zhao},\ and\
  \citenamefont {Yang}}]{wu2018nodal}%
  \BibitemOpen
  \bibfield  {author} {\bibinfo {author} {\bibfnamefont {W.}~\bibnamefont
  {Wu}}, \bibinfo {author} {\bibfnamefont {Y.}~\bibnamefont {Liu}}, \bibinfo
  {author} {\bibfnamefont {S.}~\bibnamefont {Li}}, \bibinfo {author}
  {\bibfnamefont {C.}~\bibnamefont {Zhong}}, \bibinfo {author} {\bibfnamefont
  {Z.-M.}\ \bibnamefont {Yu}}, \bibinfo {author} {\bibfnamefont {X.-L.}\
  \bibnamefont {Sheng}}, \bibinfo {author} {\bibfnamefont {Y.~X.}\ \bibnamefont
  {Zhao}},\ and\ \bibinfo {author} {\bibfnamefont {S.~A.}\ \bibnamefont
  {Yang}},\ }\bibfield  {title} {\bibinfo {title} {{Nodal surface semimetals:
  Theory and material realization}},\ }\href
  {https://doi.org/10.1103/physrevb.97.115125} {\bibfield  {journal} {\bibinfo
  {journal} {Phys. Rev. B}\ }\textbf {\bibinfo {volume} {97}},\ \bibinfo
  {pages} {115125} (\bibinfo {year} {2018}{\natexlab{a}})}\BibitemShut
  {NoStop}%
\bibitem [{\citenamefont {Zhang}\ \emph {et~al.}(2018)\citenamefont {Zhang},
  \citenamefont {Yu}, \citenamefont {Zhu}, \citenamefont {Wu}, \citenamefont
  {Wang}, \citenamefont {Sheng},\ and\ \citenamefont {Yang}}]{zhang2018nodal}%
  \BibitemOpen
  \bibfield  {author} {\bibinfo {author} {\bibfnamefont {X.}~\bibnamefont
  {Zhang}}, \bibinfo {author} {\bibfnamefont {Z.-M.}\ \bibnamefont {Yu}},
  \bibinfo {author} {\bibfnamefont {Z.}~\bibnamefont {Zhu}}, \bibinfo {author}
  {\bibfnamefont {W.}~\bibnamefont {Wu}}, \bibinfo {author} {\bibfnamefont
  {S.-S.}\ \bibnamefont {Wang}}, \bibinfo {author} {\bibfnamefont {X.-L.}\
  \bibnamefont {Sheng}},\ and\ \bibinfo {author} {\bibfnamefont {S.~A.}\
  \bibnamefont {Yang}},\ }\bibfield  {title} {\bibinfo {title} {{Nodal loop and
  nodal surface states in the Ti$_3$Al family of materials}},\ }\href
  {https://doi.org/10.1103/PhysRevB.97.235150} {\bibfield  {journal} {\bibinfo
  {journal} {Phys. Rev. B}\ }\textbf {\bibinfo {volume} {97}},\ \bibinfo
  {pages} {235150} (\bibinfo {year} {2018})}\BibitemShut {NoStop}%
\bibitem [{\citenamefont {Armitage}\ \emph {et~al.}(2018)\citenamefont
  {Armitage}, \citenamefont {Mele},\ and\ \citenamefont
  {Vishwanath}}]{RevModPhys.90.015001}%
  \BibitemOpen
  \bibfield  {author} {\bibinfo {author} {\bibfnamefont {N.~P.}\ \bibnamefont
  {Armitage}}, \bibinfo {author} {\bibfnamefont {E.~J.}\ \bibnamefont {Mele}},\
  and\ \bibinfo {author} {\bibfnamefont {A.}~\bibnamefont {Vishwanath}},\
  }\bibfield  {title} {\bibinfo {title} {{Weyl and Dirac semimetals in
  three-dimensional solids}},\ }\href
  {https://doi.org/10.1103/revmodphys.90.015001} {\bibfield  {journal}
  {\bibinfo  {journal} {Rev. Mod. Phys.}\ }\textbf {\bibinfo {volume} {90}},\
  \bibinfo {pages} {015001} (\bibinfo {year} {2018})}\BibitemShut {NoStop}%
\bibitem [{\citenamefont {Wan}\ \emph {et~al.}(2011)\citenamefont {Wan},
  \citenamefont {Turner}, \citenamefont {Vishwanath},\ and\ \citenamefont
  {Savrasov}}]{PhysRevB.83.205101}%
  \BibitemOpen
  \bibfield  {author} {\bibinfo {author} {\bibfnamefont {X.}~\bibnamefont
  {Wan}}, \bibinfo {author} {\bibfnamefont {A.~M.}\ \bibnamefont {Turner}},
  \bibinfo {author} {\bibfnamefont {A.}~\bibnamefont {Vishwanath}},\ and\
  \bibinfo {author} {\bibfnamefont {S.~Y.}\ \bibnamefont {Savrasov}},\
  }\bibfield  {title} {\bibinfo {title} {{Topological semimetal and Fermi-arc
  surface states in the electronic structure of pyrochlore iridates}},\ }\href
  {https://doi.org/10.1103/PhysRevB.83.205101} {\bibfield  {journal} {\bibinfo
  {journal} {Phys. Rev. B}\ }\textbf {\bibinfo {volume} {83}},\ \bibinfo
  {pages} {205101} (\bibinfo {year} {2011})}\BibitemShut {NoStop}%
\bibitem [{\citenamefont {Nagaosa}\ \emph {et~al.}(2020)\citenamefont
  {Nagaosa}, \citenamefont {Morimoto},\ and\ \citenamefont
  {Tokura}}]{nagaosa2020transport}%
  \BibitemOpen
  \bibfield  {author} {\bibinfo {author} {\bibfnamefont {N.}~\bibnamefont
  {Nagaosa}}, \bibinfo {author} {\bibfnamefont {T.}~\bibnamefont {Morimoto}},\
  and\ \bibinfo {author} {\bibfnamefont {Y.}~\bibnamefont {Tokura}},\
  }\bibfield  {title} {\bibinfo {title} {{Transport, magnetic and optical
  properties of Weyl materials}},\ }\href
  {https://doi.org/10.1038/s41578-020-0208-y} {\bibfield  {journal} {\bibinfo
  {journal} {Nat. Rev. Mater.}\ }\textbf {\bibinfo {volume} {5}},\ \bibinfo
  {pages} {621} (\bibinfo {year} {2020})}\BibitemShut {NoStop}%
\bibitem [{\citenamefont {Burkov}(2015)}]{burkov2015chiral}%
  \BibitemOpen
  \bibfield  {author} {\bibinfo {author} {\bibfnamefont {A.}~\bibnamefont
  {Burkov}},\ }\bibfield  {title} {\bibinfo {title} {{Chiral anomaly and
  transport in Weyl metals}},\ }\href
  {https://doi.org/10.1088/0953-8984/27/11/113201} {\bibfield  {journal}
  {\bibinfo  {journal} {J. Phys.: Condens. Matter}\ }\textbf {\bibinfo {volume}
  {27}},\ \bibinfo {pages} {113201} (\bibinfo {year} {2015})}\BibitemShut
  {NoStop}%
\bibitem [{\citenamefont {Yu}\ \emph {et~al.}(2016)\citenamefont {Yu},
  \citenamefont {Yao},\ and\ \citenamefont {Yang}}]{yu2016predicted}%
  \BibitemOpen
  \bibfield  {author} {\bibinfo {author} {\bibfnamefont {Z.-M.}\ \bibnamefont
  {Yu}}, \bibinfo {author} {\bibfnamefont {Y.}~\bibnamefont {Yao}},\ and\
  \bibinfo {author} {\bibfnamefont {S.~A.}\ \bibnamefont {Yang}},\ }\bibfield
  {title} {\bibinfo {title} {{Predicted unusual magnetoresponse in Type-II Weyl
  semimetals}},\ }\href {https://doi.org/10.1103/physrevlett.117.077202}
  {\bibfield  {journal} {\bibinfo  {journal} {Phys. Rev. Lett.}\ }\textbf
  {\bibinfo {volume} {117}},\ \bibinfo {pages} {077202} (\bibinfo {year}
  {2016})}\BibitemShut {NoStop}%
\bibitem [{\citenamefont {de~Juan}\ \emph {et~al.}(2017)\citenamefont
  {de~Juan}, \citenamefont {Grushin}, \citenamefont {Morimoto},\ and\
  \citenamefont {Moore}}]{de2017quantized}%
  \BibitemOpen
  \bibfield  {author} {\bibinfo {author} {\bibfnamefont {F.}~\bibnamefont
  {de~Juan}}, \bibinfo {author} {\bibfnamefont {A.~G.}\ \bibnamefont
  {Grushin}}, \bibinfo {author} {\bibfnamefont {T.}~\bibnamefont {Morimoto}},\
  and\ \bibinfo {author} {\bibfnamefont {J.~E.}\ \bibnamefont {Moore}},\
  }\bibfield  {title} {\bibinfo {title} {{Quantized circular photogalvanic
  effect in Weyl semimetals}},\ }\href {https://doi.org/10.1038/ncomms15995}
  {\bibfield  {journal} {\bibinfo  {journal} {Nat. Commun.}\ }\textbf {\bibinfo
  {volume} {8}},\ \bibinfo {pages} {1} (\bibinfo {year} {2017})}\BibitemShut
  {NoStop}%
\bibitem [{\citenamefont {Hwang}\ and\ \citenamefont
  {Das~Sarma}(2007)}]{PhysRevB.75.205418}%
  \BibitemOpen
  \bibfield  {author} {\bibinfo {author} {\bibfnamefont {E.~H.}\ \bibnamefont
  {Hwang}}\ and\ \bibinfo {author} {\bibfnamefont {S.}~\bibnamefont
  {Das~Sarma}},\ }\bibfield  {title} {\bibinfo {title} {{Dielectric function,
  screening, and plasmons in two-dimensional graphene}},\ }\href
  {https://doi.org/10.1103/physrevb.75.205418} {\bibfield  {journal} {\bibinfo
  {journal} {Phys. Rev. B}\ }\textbf {\bibinfo {volume} {75}},\ \bibinfo
  {pages} {205418} (\bibinfo {year} {2007})}\BibitemShut {NoStop}%
\bibitem [{\citenamefont {Zhou}\ \emph {et~al.}(2015)\citenamefont {Zhou},
  \citenamefont {Chang},\ and\ \citenamefont {Xiao}}]{PhysRevB.91.035114}%
  \BibitemOpen
  \bibfield  {author} {\bibinfo {author} {\bibfnamefont {J.}~\bibnamefont
  {Zhou}}, \bibinfo {author} {\bibfnamefont {H.-R.}\ \bibnamefont {Chang}},\
  and\ \bibinfo {author} {\bibfnamefont {D.}~\bibnamefont {Xiao}},\ }\bibfield
  {title} {\bibinfo {title} {{Plasmon mode as a detection of the chiral anomaly
  in Weyl semimetals}},\ }\href {https://doi.org/10.1103/PhysRevB.91.035114}
  {\bibfield  {journal} {\bibinfo  {journal} {Phys. Rev. B}\ }\textbf {\bibinfo
  {volume} {91}},\ \bibinfo {pages} {035114} (\bibinfo {year}
  {2015})}\BibitemShut {NoStop}%
\bibitem [{\citenamefont {Liu}\ \emph {et~al.}(2020)\citenamefont {Liu},
  \citenamefont {Yu}, \citenamefont {Xiao},\ and\ \citenamefont
  {Yang}}]{PhysRevLett.125.076801}%
  \BibitemOpen
  \bibfield  {author} {\bibinfo {author} {\bibfnamefont {Y.}~\bibnamefont
  {Liu}}, \bibinfo {author} {\bibfnamefont {Z.-M.}\ \bibnamefont {Yu}},
  \bibinfo {author} {\bibfnamefont {C.}~\bibnamefont {Xiao}},\ and\ \bibinfo
  {author} {\bibfnamefont {S.~A.}\ \bibnamefont {Yang}},\ }\bibfield  {title}
  {\bibinfo {title} {{Quantized Circulation of Anomalous Shift in Interface
  Reflection}},\ }\href {https://doi.org/10.1103/PhysRevLett.125.076801}
  {\bibfield  {journal} {\bibinfo  {journal} {Phys. Rev. Lett.}\ }\textbf
  {\bibinfo {volume} {125}},\ \bibinfo {pages} {076801} (\bibinfo {year}
  {2020})}\BibitemShut {NoStop}%
\bibitem [{\citenamefont {Xiao}\ and\ \citenamefont {Fan}(2017)}]{xiao2017}%
  \BibitemOpen
  \bibfield  {author} {\bibinfo {author} {\bibfnamefont {M.}~\bibnamefont
  {Xiao}}\ and\ \bibinfo {author} {\bibfnamefont {S.}~\bibnamefont {Fan}},\
  }\bibfield  {title} {\bibinfo {title} {{Topologically Charged Nodal
  Surface}},\ }\bibfield  {journal} {\bibinfo  {journal} {arXiv:1709.02363}\
  }\href {https://doi.org/10.48550/arXiv.1709.02363}
  {10.48550/arXiv.1709.02363} (\bibinfo {year} {2017})\BibitemShut {NoStop}%
\bibitem [{\citenamefont {Yang}\ \emph {et~al.}(2019)\citenamefont {Yang},
  \citenamefont {Xia}, \citenamefont {Sun}, \citenamefont {Ge}, \citenamefont
  {Jia}, \citenamefont {Yuan}, \citenamefont {Yang}, \citenamefont {Chong},\
  and\ \citenamefont {Zhang}}]{yang2019observation}%
  \BibitemOpen
  \bibfield  {author} {\bibinfo {author} {\bibfnamefont {Y.}~\bibnamefont
  {Yang}}, \bibinfo {author} {\bibfnamefont {J.-p.}\ \bibnamefont {Xia}},
  \bibinfo {author} {\bibfnamefont {H.-x.}\ \bibnamefont {Sun}}, \bibinfo
  {author} {\bibfnamefont {Y.}~\bibnamefont {Ge}}, \bibinfo {author}
  {\bibfnamefont {D.}~\bibnamefont {Jia}}, \bibinfo {author} {\bibfnamefont
  {S.-q.}\ \bibnamefont {Yuan}}, \bibinfo {author} {\bibfnamefont {S.~A.}\
  \bibnamefont {Yang}}, \bibinfo {author} {\bibfnamefont {Y.}~\bibnamefont
  {Chong}},\ and\ \bibinfo {author} {\bibfnamefont {B.}~\bibnamefont {Zhang}},\
  }\bibfield  {title} {\bibinfo {title} {{Observation of a topological nodal
  surface and its surface-state arcs in an artificial acoustic crystal}},\
  }\href {https://doi.org/10.1038/s41467-019-13258-3} {\bibfield  {journal}
  {\bibinfo  {journal} {Nat. Commun.}\ }\textbf {\bibinfo {volume} {10}},\
  \bibinfo {pages} {5185} (\bibinfo {year} {2019})}\BibitemShut {NoStop}%
\bibitem [{\citenamefont {Xiao}\ \emph {et~al.}(2020)\citenamefont {Xiao},
  \citenamefont {Ye}, \citenamefont {Qiu}, \citenamefont {He}, \citenamefont
  {Liu},\ and\ \citenamefont {Fan}}]{xiao2020experimental}%
  \BibitemOpen
  \bibfield  {author} {\bibinfo {author} {\bibfnamefont {M.}~\bibnamefont
  {Xiao}}, \bibinfo {author} {\bibfnamefont {L.}~\bibnamefont {Ye}}, \bibinfo
  {author} {\bibfnamefont {C.}~\bibnamefont {Qiu}}, \bibinfo {author}
  {\bibfnamefont {H.}~\bibnamefont {He}}, \bibinfo {author} {\bibfnamefont
  {Z.}~\bibnamefont {Liu}},\ and\ \bibinfo {author} {\bibfnamefont
  {S.}~\bibnamefont {Fan}},\ }\bibfield  {title} {\bibinfo {title}
  {{Experimental demonstration of acoustic semimetal with topologically charged
  nodal surface}},\ }\href {https://doi.org/10.1126/sciadv.aav2360} {\bibfield
  {journal} {\bibinfo  {journal} {Sci. Adv.}\ }\textbf {\bibinfo {volume}
  {6}},\ \bibinfo {pages} {eaav2360} (\bibinfo {year} {2020})}\BibitemShut
  {NoStop}%
\bibitem [{\citenamefont {Chang}\ \emph {et~al.}(2018)\citenamefont {Chang},
  \citenamefont {Wieder}, \citenamefont {Schindler}, \citenamefont {Sanchez},
  \citenamefont {Belopolski}, \citenamefont {Huang}, \citenamefont {Singh},
  \citenamefont {Wu}, \citenamefont {Chang}, \citenamefont {Neupert} \emph
  {et~al.}}]{chang2018}%
  \BibitemOpen
  \bibfield  {author} {\bibinfo {author} {\bibfnamefont {G.}~\bibnamefont
  {Chang}}, \bibinfo {author} {\bibfnamefont {B.~J.}\ \bibnamefont {Wieder}},
  \bibinfo {author} {\bibfnamefont {F.}~\bibnamefont {Schindler}}, \bibinfo
  {author} {\bibfnamefont {D.~S.}\ \bibnamefont {Sanchez}}, \bibinfo {author}
  {\bibfnamefont {I.}~\bibnamefont {Belopolski}}, \bibinfo {author}
  {\bibfnamefont {S.-M.}\ \bibnamefont {Huang}}, \bibinfo {author}
  {\bibfnamefont {B.}~\bibnamefont {Singh}}, \bibinfo {author} {\bibfnamefont
  {D.}~\bibnamefont {Wu}}, \bibinfo {author} {\bibfnamefont {T.-R.}\
  \bibnamefont {Chang}}, \bibinfo {author} {\bibfnamefont {T.}~\bibnamefont
  {Neupert}}, \emph {et~al.},\ }\bibfield  {title} {\bibinfo {title}
  {{Topological quantum properties of chiral crystals}},\ }\href
  {https://doi.org/10.1038/s41563-018-0169-3} {\bibfield  {journal} {\bibinfo
  {journal} {Nat. Mater.}\ }\textbf {\bibinfo {volume} {17}},\ \bibinfo {pages}
  {978} (\bibinfo {year} {2018})}\BibitemShut {NoStop}%
\bibitem [{\citenamefont {Yu}\ \emph {et~al.}(2019{\natexlab{b}})\citenamefont
  {Yu}, \citenamefont {Wu}, \citenamefont {Zhao},\ and\ \citenamefont
  {Yang}}]{PhysRevB.100.041118}%
  \BibitemOpen
  \bibfield  {author} {\bibinfo {author} {\bibfnamefont {Z.-M.}\ \bibnamefont
  {Yu}}, \bibinfo {author} {\bibfnamefont {W.}~\bibnamefont {Wu}}, \bibinfo
  {author} {\bibfnamefont {Y.~X.}\ \bibnamefont {Zhao}},\ and\ \bibinfo
  {author} {\bibfnamefont {S.~A.}\ \bibnamefont {Yang}},\ }\bibfield  {title}
  {\bibinfo {title} {{Circumventing the no-go theorem: A single Weyl point
  without surface Fermi arcs}},\ }\href
  {https://doi.org/10.1103/PhysRevB.100.041118} {\bibfield  {journal} {\bibinfo
   {journal} {Phys. Rev. B}\ }\textbf {\bibinfo {volume} {100}},\ \bibinfo
  {pages} {041118(R)} (\bibinfo {year} {2019}{\natexlab{b}})}\BibitemShut
  {NoStop}%
\bibitem [{\citenamefont {Wilde}\ \emph {et~al.}(2021)\citenamefont {Wilde},
  \citenamefont {Dodenh{\"o}ft}, \citenamefont {Niedermayr}, \citenamefont
  {Bauer}, \citenamefont {Hirschmann}, \citenamefont {Alpin}, \citenamefont
  {Schnyder},\ and\ \citenamefont {Pfleiderer}}]{wilde2021symmetry}%
  \BibitemOpen
  \bibfield  {author} {\bibinfo {author} {\bibfnamefont {M.~A.}\ \bibnamefont
  {Wilde}}, \bibinfo {author} {\bibfnamefont {M.}~\bibnamefont
  {Dodenh{\"o}ft}}, \bibinfo {author} {\bibfnamefont {A.}~\bibnamefont
  {Niedermayr}}, \bibinfo {author} {\bibfnamefont {A.}~\bibnamefont {Bauer}},
  \bibinfo {author} {\bibfnamefont {M.~M.}\ \bibnamefont {Hirschmann}},
  \bibinfo {author} {\bibfnamefont {K.}~\bibnamefont {Alpin}}, \bibinfo
  {author} {\bibfnamefont {A.~P.}\ \bibnamefont {Schnyder}},\ and\ \bibinfo
  {author} {\bibfnamefont {C.}~\bibnamefont {Pfleiderer}},\ }\bibfield  {title}
  {\bibinfo {title} {{Symmetry-enforced topological nodal planes at the Fermi
  surface of a chiral magnet}},\ }\href
  {https://doi.org/10.1038/s41586-021-03543-x} {\bibfield  {journal} {\bibinfo
  {journal} {Nature}\ }\textbf {\bibinfo {volume} {594}},\ \bibinfo {pages}
  {374} (\bibinfo {year} {2021})}\BibitemShut {NoStop}%
\bibitem [{\citenamefont {Ma}\ \emph {et~al.}(2021)\citenamefont {Ma},
  \citenamefont {Wu}, \citenamefont {Song}, \citenamefont {Zhang},
  \citenamefont {Guedes}, \citenamefont {Ekahana}, \citenamefont {Krivenkov},
  \citenamefont {Yao}, \citenamefont {Gao}, \citenamefont {Fan} \emph
  {et~al.}}]{ma2021observation}%
  \BibitemOpen
  \bibfield  {author} {\bibinfo {author} {\bibfnamefont {J.-Z.}\ \bibnamefont
  {Ma}}, \bibinfo {author} {\bibfnamefont {Q.-S.}\ \bibnamefont {Wu}}, \bibinfo
  {author} {\bibfnamefont {M.}~\bibnamefont {Song}}, \bibinfo {author}
  {\bibfnamefont {S.-N.}\ \bibnamefont {Zhang}}, \bibinfo {author}
  {\bibfnamefont {E.}~\bibnamefont {Guedes}}, \bibinfo {author} {\bibfnamefont
  {S.}~\bibnamefont {Ekahana}}, \bibinfo {author} {\bibfnamefont
  {M.}~\bibnamefont {Krivenkov}}, \bibinfo {author} {\bibfnamefont
  {M.}~\bibnamefont {Yao}}, \bibinfo {author} {\bibfnamefont {S.-Y.}\
  \bibnamefont {Gao}}, \bibinfo {author} {\bibfnamefont {W.-H.}\ \bibnamefont
  {Fan}}, \emph {et~al.},\ }\bibfield  {title} {\bibinfo {title} {{Observation
  of a singular Weyl point surrounded by charged nodal walls in PtGa}},\ }\href
  {https://doi.org/10.1038/s41467-021-24289-0} {\bibfield  {journal} {\bibinfo
  {journal} {Nat. Commun.}\ }\textbf {\bibinfo {volume} {12}},\ \bibinfo
  {pages} {3994} (\bibinfo {year} {2021})}\BibitemShut {NoStop}%
\bibitem [{\citenamefont {Huber}\ \emph {et~al.}(2022)\citenamefont {Huber},
  \citenamefont {Alpin}, \citenamefont {Causer}, \citenamefont {Worch},
  \citenamefont {Bauer}, \citenamefont {Benka}, \citenamefont {Hirschmann},
  \citenamefont {Schnyder}, \citenamefont {Pfleiderer},\ and\ \citenamefont
  {Wilde}}]{PhysRevLett.129.026401}%
  \BibitemOpen
  \bibfield  {author} {\bibinfo {author} {\bibfnamefont {N.}~\bibnamefont
  {Huber}}, \bibinfo {author} {\bibfnamefont {K.}~\bibnamefont {Alpin}},
  \bibinfo {author} {\bibfnamefont {G.~L.}\ \bibnamefont {Causer}}, \bibinfo
  {author} {\bibfnamefont {L.}~\bibnamefont {Worch}}, \bibinfo {author}
  {\bibfnamefont {A.}~\bibnamefont {Bauer}}, \bibinfo {author} {\bibfnamefont
  {G.}~\bibnamefont {Benka}}, \bibinfo {author} {\bibfnamefont {M.~M.}\
  \bibnamefont {Hirschmann}}, \bibinfo {author} {\bibfnamefont {A.~P.}\
  \bibnamefont {Schnyder}}, \bibinfo {author} {\bibfnamefont {C.}~\bibnamefont
  {Pfleiderer}},\ and\ \bibinfo {author} {\bibfnamefont {M.~A.}\ \bibnamefont
  {Wilde}},\ }\bibfield  {title} {\bibinfo {title} {{Network of Topological
  Nodal Planes, Multifold Degeneracies, and Weyl Points in CoSi}},\ }\href
  {https://doi.org/10.1103/PhysRevLett.129.026401} {\bibfield  {journal}
  {\bibinfo  {journal} {Phys. Rev. Lett.}\ }\textbf {\bibinfo {volume} {129}},\
  \bibinfo {pages} {026401} (\bibinfo {year} {2022})}\BibitemShut {NoStop}%
\bibitem [{\citenamefont {Ma}\ \emph {et~al.}(2022)\citenamefont {Ma},
  \citenamefont {Zhang}, \citenamefont {Song}, \citenamefont {Wu},
  \citenamefont {Ekahana}, \citenamefont {Naamneh}, \citenamefont {Radovic},
  \citenamefont {Strocov}, \citenamefont {Gao}, \citenamefont {Qian},
  \citenamefont {Ding}, \citenamefont {He}, \citenamefont {Manna},
  \citenamefont {Felser}, \citenamefont {Plumb}, \citenamefont {Yazyev},
  \citenamefont {Xiong},\ and\ \citenamefont {Shi}}]{PhysRevB.105.115118}%
  \BibitemOpen
  \bibfield  {author} {\bibinfo {author} {\bibfnamefont {J.-Z.}\ \bibnamefont
  {Ma}}, \bibinfo {author} {\bibfnamefont {S.-N.}\ \bibnamefont {Zhang}},
  \bibinfo {author} {\bibfnamefont {J.~P.}\ \bibnamefont {Song}}, \bibinfo
  {author} {\bibfnamefont {Q.-S.}\ \bibnamefont {Wu}}, \bibinfo {author}
  {\bibfnamefont {S.~A.}\ \bibnamefont {Ekahana}}, \bibinfo {author}
  {\bibfnamefont {M.}~\bibnamefont {Naamneh}}, \bibinfo {author} {\bibfnamefont
  {M.}~\bibnamefont {Radovic}}, \bibinfo {author} {\bibfnamefont {V.~N.}\
  \bibnamefont {Strocov}}, \bibinfo {author} {\bibfnamefont {S.-Y.}\
  \bibnamefont {Gao}}, \bibinfo {author} {\bibfnamefont {T.}~\bibnamefont
  {Qian}}, \bibinfo {author} {\bibfnamefont {H.}~\bibnamefont {Ding}}, \bibinfo
  {author} {\bibfnamefont {K.}~\bibnamefont {He}}, \bibinfo {author}
  {\bibfnamefont {K.}~\bibnamefont {Manna}}, \bibinfo {author} {\bibfnamefont
  {C.}~\bibnamefont {Felser}}, \bibinfo {author} {\bibfnamefont {N.~C.}\
  \bibnamefont {Plumb}}, \bibinfo {author} {\bibfnamefont {O.~V.}\ \bibnamefont
  {Yazyev}}, \bibinfo {author} {\bibfnamefont {Y.-M.}\ \bibnamefont {Xiong}},\
  and\ \bibinfo {author} {\bibfnamefont {M.}~\bibnamefont {Shi}},\ }\bibfield
  {title} {\bibinfo {title} {{Giant Chern number of a Weyl nodal surface
  without upper limit}},\ }\href {https://doi.org/10.1103/PhysRevB.105.115118}
  {\bibfield  {journal} {\bibinfo  {journal} {Phys. Rev. B}\ }\textbf {\bibinfo
  {volume} {105}},\ \bibinfo {pages} {115118} (\bibinfo {year}
  {2022})}\BibitemShut {NoStop}%
\bibitem [{\citenamefont {Dawber}\ \emph {et~al.}(2005)\citenamefont {Dawber},
  \citenamefont {Rabe},\ and\ \citenamefont {Scott}}]{RevModPhys.77.1083}%
  \BibitemOpen
  \bibfield  {author} {\bibinfo {author} {\bibfnamefont {M.}~\bibnamefont
  {Dawber}}, \bibinfo {author} {\bibfnamefont {K.~M.}\ \bibnamefont {Rabe}},\
  and\ \bibinfo {author} {\bibfnamefont {J.~F.}\ \bibnamefont {Scott}},\
  }\bibfield  {title} {\bibinfo {title} {{Physics of thin-film ferroelectric
  oxides}},\ }\href {https://doi.org/10.1103/RevModPhys.77.1083} {\bibfield
  {journal} {\bibinfo  {journal} {Rev. Mod. Phys.}\ }\textbf {\bibinfo {volume}
  {77}},\ \bibinfo {pages} {1083} (\bibinfo {year} {2005})}\BibitemShut
  {NoStop}%
\bibitem [{\citenamefont {Scott}(2007)}]{scott2007applications}%
  \BibitemOpen
  \bibfield  {author} {\bibinfo {author} {\bibfnamefont {J.~F.}\ \bibnamefont
  {Scott}},\ }\bibfield  {title} {\bibinfo {title} {{Applications of modern
  ferroelectrics}},\ }\href {https://doi.org/10.1126/science.1129564}
  {\bibfield  {journal} {\bibinfo  {journal} {Science}\ }\textbf {\bibinfo
  {volume} {315}},\ \bibinfo {pages} {954} (\bibinfo {year}
  {2007})}\BibitemShut {NoStop}%
\bibitem [{\citenamefont {Li}\ \emph {et~al.}(2025{\natexlab{a}})\citenamefont
  {Li}, \citenamefont {Wu},\ and\ \citenamefont {Weng}}]{li2025ferroelectric}%
  \BibitemOpen
  \bibfield  {author} {\bibinfo {author} {\bibfnamefont {J.}~\bibnamefont
  {Li}}, \bibinfo {author} {\bibfnamefont {Q.}~\bibnamefont {Wu}},\ and\
  \bibinfo {author} {\bibfnamefont {H.}~\bibnamefont {Weng}},\ }\bibfield
  {title} {\bibinfo {title} {{Ferroelectric switching of quantum anomalous Hall
  effects in MnBi2Te4 films}},\ }\href
  {https://doi.org/10.1038/s41535-025-00800-4} {\bibfield  {journal} {\bibinfo
  {journal} {npj Quantum Mater.}\ }\textbf {\bibinfo {volume} {10}},\ \bibinfo
  {pages} {89} (\bibinfo {year} {2025}{\natexlab{a}})}\BibitemShut {NoStop}%
\bibitem [{\citenamefont {Chen}\ \emph {et~al.}(2024)\citenamefont {Chen},
  \citenamefont {Xie}, \citenamefont {Cheng}, \citenamefont {Yang},
  \citenamefont {Li}, \citenamefont {Chen}, \citenamefont {Li}, \citenamefont
  {Xie}, \citenamefont {Watanabe}, \citenamefont {Taniguchi} \emph
  {et~al.}}]{chen2024selective}%
  \BibitemOpen
  \bibfield  {author} {\bibinfo {author} {\bibfnamefont {M.}~\bibnamefont
  {Chen}}, \bibinfo {author} {\bibfnamefont {Y.}~\bibnamefont {Xie}}, \bibinfo
  {author} {\bibfnamefont {B.}~\bibnamefont {Cheng}}, \bibinfo {author}
  {\bibfnamefont {Z.}~\bibnamefont {Yang}}, \bibinfo {author} {\bibfnamefont
  {X.-Z.}\ \bibnamefont {Li}}, \bibinfo {author} {\bibfnamefont
  {F.}~\bibnamefont {Chen}}, \bibinfo {author} {\bibfnamefont {Q.}~\bibnamefont
  {Li}}, \bibinfo {author} {\bibfnamefont {J.}~\bibnamefont {Xie}}, \bibinfo
  {author} {\bibfnamefont {K.}~\bibnamefont {Watanabe}}, \bibinfo {author}
  {\bibfnamefont {T.}~\bibnamefont {Taniguchi}}, \emph {et~al.},\ }\bibfield
  {title} {\bibinfo {title} {{Selective and quasi-continuous switching of
  ferroelectric Chern insulator devices for neuromorphic computing}},\ }\href
  {https://doi.org/10.1038/s41565-024-01698-y} {\bibfield  {journal} {\bibinfo
  {journal} {Nat. Nanotechnol.}\ }\textbf {\bibinfo {volume} {19}},\ \bibinfo
  {pages} {962} (\bibinfo {year} {2024})}\BibitemShut {NoStop}%
\bibitem [{\citenamefont {Narayan}(2015)}]{PhysRevB.92.220101}%
  \BibitemOpen
  \bibfield  {author} {\bibinfo {author} {\bibfnamefont {A.}~\bibnamefont
  {Narayan}},\ }\bibfield  {title} {\bibinfo {title} {{Class of Rashba
  ferroelectrics in hexagonal semiconductors}},\ }\href
  {https://doi.org/10.1103/PhysRevB.92.220101} {\bibfield  {journal} {\bibinfo
  {journal} {Phys. Rev. B}\ }\textbf {\bibinfo {volume} {92}},\ \bibinfo
  {pages} {220101(R)} (\bibinfo {year} {2015})}\BibitemShut {NoStop}%
\bibitem [{\citenamefont {Wang}\ \emph {et~al.}(2023)\citenamefont {Wang},
  \citenamefont {Li}, \citenamefont {Tian}, \citenamefont {Sang}, \citenamefont
  {Zhou}, \citenamefont {Chen}, \citenamefont {Zhao}, \citenamefont {Wu},
  \citenamefont {Zhang}, \citenamefont {Bellaiche}, \citenamefont {Liu},\ and\
  \citenamefont {Yang}}]{PhysRevB.108.045114}%
  \BibitemOpen
  \bibfield  {author} {\bibinfo {author} {\bibfnamefont {X.}~\bibnamefont
  {Wang}}, \bibinfo {author} {\bibfnamefont {X.}~\bibnamefont {Li}}, \bibinfo
  {author} {\bibfnamefont {H.}~\bibnamefont {Tian}}, \bibinfo {author}
  {\bibfnamefont {H.}~\bibnamefont {Sang}}, \bibinfo {author} {\bibfnamefont
  {J.}~\bibnamefont {Zhou}}, \bibinfo {author} {\bibfnamefont {L.}~\bibnamefont
  {Chen}}, \bibinfo {author} {\bibfnamefont {H.~J.}\ \bibnamefont {Zhao}},
  \bibinfo {author} {\bibfnamefont {D.}~\bibnamefont {Wu}}, \bibinfo {author}
  {\bibfnamefont {H.}~\bibnamefont {Zhang}}, \bibinfo {author} {\bibfnamefont
  {L.}~\bibnamefont {Bellaiche}}, \bibinfo {author} {\bibfnamefont {J.-M.}\
  \bibnamefont {Liu}},\ and\ \bibinfo {author} {\bibfnamefont {Y.}~\bibnamefont
  {Yang}},\ }\bibfield  {title} {\bibinfo {title} {{Electric field induced
  large Rashba effect and topological phase transition in halide perovskite
  superlattices}},\ }\href {https://doi.org/10.1103/PhysRevB.108.045114}
  {\bibfield  {journal} {\bibinfo  {journal} {Phys. Rev. B}\ }\textbf {\bibinfo
  {volume} {108}},\ \bibinfo {pages} {045114} (\bibinfo {year}
  {2023})}\BibitemShut {NoStop}%
\bibitem [{\citenamefont {Liu}\ \emph {et~al.}(2016)\citenamefont {Liu},
  \citenamefont {Kim}, \citenamefont {Tan},\ and\ \citenamefont
  {Rappe}}]{liu2016strain}%
  \BibitemOpen
  \bibfield  {author} {\bibinfo {author} {\bibfnamefont {S.}~\bibnamefont
  {Liu}}, \bibinfo {author} {\bibfnamefont {Y.}~\bibnamefont {Kim}}, \bibinfo
  {author} {\bibfnamefont {L.~Z.}\ \bibnamefont {Tan}},\ and\ \bibinfo {author}
  {\bibfnamefont {A.~M.}\ \bibnamefont {Rappe}},\ }\bibfield  {title} {\bibinfo
  {title} {{Strain-induced ferroelectric topological insulator}},\ }\href
  {https://doi.org/10.1021/acs.nanolett.5b04545} {\bibfield  {journal}
  {\bibinfo  {journal} {Nano Lett.}\ }\textbf {\bibinfo {volume} {16}},\
  \bibinfo {pages} {1663} (\bibinfo {year} {2016})}\BibitemShut {NoStop}%
\bibitem [{\citenamefont {Di~Sante}\ \emph {et~al.}(2016)\citenamefont
  {Di~Sante}, \citenamefont {Barone}, \citenamefont {Stroppa}, \citenamefont
  {Garrity}, \citenamefont {Vanderbilt},\ and\ \citenamefont
  {Picozzi}}]{PhysRevLett.117.076401}%
  \BibitemOpen
  \bibfield  {author} {\bibinfo {author} {\bibfnamefont {D.}~\bibnamefont
  {Di~Sante}}, \bibinfo {author} {\bibfnamefont {P.}~\bibnamefont {Barone}},
  \bibinfo {author} {\bibfnamefont {A.}~\bibnamefont {Stroppa}}, \bibinfo
  {author} {\bibfnamefont {K.~F.}\ \bibnamefont {Garrity}}, \bibinfo {author}
  {\bibfnamefont {D.}~\bibnamefont {Vanderbilt}},\ and\ \bibinfo {author}
  {\bibfnamefont {S.}~\bibnamefont {Picozzi}},\ }\bibfield  {title} {\bibinfo
  {title} {{Intertwined Rashba, Dirac, and Weyl Fermions in Hexagonal
  Hyperferroelectrics}},\ }\href
  {https://doi.org/10.1103/PhysRevLett.117.076401} {\bibfield  {journal}
  {\bibinfo  {journal} {Phys. Rev. Lett.}\ }\textbf {\bibinfo {volume} {117}},\
  \bibinfo {pages} {076401} (\bibinfo {year} {2016})}\BibitemShut {NoStop}%
\bibitem [{\citenamefont {Mao}\ \emph {et~al.}(2023)\citenamefont {Mao},
  \citenamefont {Li}, \citenamefont {Zou}, \citenamefont {Dai}, \citenamefont
  {Huang},\ and\ \citenamefont {Niu}}]{PhysRevB.107.045125}%
  \BibitemOpen
  \bibfield  {author} {\bibinfo {author} {\bibfnamefont {N.}~\bibnamefont
  {Mao}}, \bibinfo {author} {\bibfnamefont {R.}~\bibnamefont {Li}}, \bibinfo
  {author} {\bibfnamefont {X.}~\bibnamefont {Zou}}, \bibinfo {author}
  {\bibfnamefont {Y.}~\bibnamefont {Dai}}, \bibinfo {author} {\bibfnamefont
  {B.}~\bibnamefont {Huang}},\ and\ \bibinfo {author} {\bibfnamefont
  {C.}~\bibnamefont {Niu}},\ }\bibfield  {title} {\bibinfo {title}
  {{Ferroelectric higher-order topological insulator in two dimensions}},\
  }\href {https://doi.org/10.1103/PhysRevB.107.045125} {\bibfield  {journal}
  {\bibinfo  {journal} {Phys. Rev. B}\ }\textbf {\bibinfo {volume} {107}},\
  \bibinfo {pages} {045125} (\bibinfo {year} {2023})}\BibitemShut {NoStop}%
\bibitem [{\citenamefont {Bai}\ \emph {et~al.}(2023)\citenamefont {Bai},
  \citenamefont {Mao}, \citenamefont {Li}, \citenamefont {Dai}, \citenamefont
  {Huang},\ and\ \citenamefont {Niu}}]{bai2023engineering}%
  \BibitemOpen
  \bibfield  {author} {\bibinfo {author} {\bibfnamefont {Y.}~\bibnamefont
  {Bai}}, \bibinfo {author} {\bibfnamefont {N.}~\bibnamefont {Mao}}, \bibinfo
  {author} {\bibfnamefont {R.}~\bibnamefont {Li}}, \bibinfo {author}
  {\bibfnamefont {Y.}~\bibnamefont {Dai}}, \bibinfo {author} {\bibfnamefont
  {B.}~\bibnamefont {Huang}},\ and\ \bibinfo {author} {\bibfnamefont
  {C.}~\bibnamefont {Niu}},\ }\bibfield  {title} {\bibinfo {title}
  {{Engineering second-order corner states in 2D multiferroics}},\ }\href
  {https://doi.org/10.1002/smll.202206574} {\bibfield  {journal} {\bibinfo
  {journal} {Small}\ }\textbf {\bibinfo {volume} {19}},\ \bibinfo {pages}
  {2206574} (\bibinfo {year} {2023})}\BibitemShut {NoStop}%
\bibitem [{\citenamefont {Li}\ \emph {et~al.}(2025{\natexlab{b}})\citenamefont
  {Li}, \citenamefont {Liu}, \citenamefont {Du}, \citenamefont {Li},
  \citenamefont {Liu}, \citenamefont {Li}, \citenamefont {Wang}, \citenamefont
  {Fu},\ and\ \citenamefont {Li}}]{mrls-4v3d}%
  \BibitemOpen
  \bibfield  {author} {\bibinfo {author} {\bibfnamefont {Z.}~\bibnamefont
  {Li}}, \bibinfo {author} {\bibfnamefont {Y.}~\bibnamefont {Liu}}, \bibinfo
  {author} {\bibfnamefont {L.}~\bibnamefont {Du}}, \bibinfo {author}
  {\bibfnamefont {F.}~\bibnamefont {Li}}, \bibinfo {author} {\bibfnamefont
  {Z.}~\bibnamefont {Liu}}, \bibinfo {author} {\bibfnamefont {L.}~\bibnamefont
  {Li}}, \bibinfo {author} {\bibfnamefont {L.}~\bibnamefont {Wang}}, \bibinfo
  {author} {\bibfnamefont {B.}~\bibnamefont {Fu}},\ and\ \bibinfo {author}
  {\bibfnamefont {X.-P.}\ \bibnamefont {Li}},\ }\bibfield  {title} {\bibinfo
  {title} {{Ferroelectrically controlled chirality switching of Weyl
  quasiparticles}},\ }\href {https://doi.org/10.1103/mrls-4v3d} {\bibfield
  {journal} {\bibinfo  {journal} {Phys. Rev. B}\ }\textbf {\bibinfo {volume}
  {112}},\ \bibinfo {pages} {L180305} (\bibinfo {year}
  {2025}{\natexlab{b}})}\BibitemShut {NoStop}%
\bibitem [{sm()}]{sm}%
  \BibitemOpen
  \href@noop {} {\bibinfo  {journal} {See Supplemental Material for a more
  detailed table of candidate space groups and corresponding tight-binding
  models for charged nodal surfaces, the lattice dynamics of the paraelectric
  phase and thermal stability of the polar phase of $\mathrm{La(OH)_3}$, as
  well as the structural and topological properties of $\mathrm{BaAl_2O_4}$.
  These discussions include Refs.~\cite{PRB54.11169, PRL77.3865,3,4,6,
  JCP113.9901, phonon_calc, CPC224.405, PhysRevB.107.L241107}}\ }\BibitemShut
  {NoStop}%
\bibitem [{\citenamefont {Huang}\ \emph {et~al.}(1994)\citenamefont {Huang},
  \citenamefont {Von Der~M{\"u}hll}, \citenamefont {Ravez},\ and\ \citenamefont
  {Hagenmuller}}]{huang1994structural}%
  \BibitemOpen
\bibfield  {journal} {  }\bibfield  {author} {\bibinfo {author} {\bibfnamefont
  {S.-Y.}\ \bibnamefont {Huang}}, \bibinfo {author} {\bibfnamefont
  {R.}~\bibnamefont {Von Der~M{\"u}hll}}, \bibinfo {author} {\bibfnamefont
  {J.}~\bibnamefont {Ravez}},\ and\ \bibinfo {author} {\bibfnamefont
  {P.}~\bibnamefont {Hagenmuller}},\ }\bibfield  {title} {\bibinfo {title}
  {{Structural, ferroelectric and pyroelectric properties of nonstoichiometric
  ceramics based on BaAl2O4}},\ }\href
  {https://doi.org/10.1016/0022-3697(94)90192-9} {\bibfield  {journal}
  {\bibinfo  {journal} {J. Phys. Chem. Solids}\ }\textbf {\bibinfo {volume}
  {55}},\ \bibinfo {pages} {119} (\bibinfo {year} {1994})}\BibitemShut
  {NoStop}%
\bibitem [{\citenamefont {Stokes}\ \emph {et~al.}(2002)\citenamefont {Stokes},
  \citenamefont {Sadate}, \citenamefont {Hatch}, \citenamefont {Boyer},\ and\
  \citenamefont {Mehl}}]{PhysRevB.65.064105}%
  \BibitemOpen
  \bibfield  {author} {\bibinfo {author} {\bibfnamefont {H.~T.}\ \bibnamefont
  {Stokes}}, \bibinfo {author} {\bibfnamefont {C.}~\bibnamefont {Sadate}},
  \bibinfo {author} {\bibfnamefont {D.~M.}\ \bibnamefont {Hatch}}, \bibinfo
  {author} {\bibfnamefont {L.~L.}\ \bibnamefont {Boyer}},\ and\ \bibinfo
  {author} {\bibfnamefont {M.~J.}\ \bibnamefont {Mehl}},\ }\bibfield  {title}
  {\bibinfo {title} {{Analysis of the ferroelectric phase transition in
  ${\mathrm{BaAl}}_{2}{\mathrm{O}}_{4}$ by group theoretical methods and
  first-principles calculations}},\ }\href
  {https://doi.org/10.1103/PhysRevB.65.064105} {\bibfield  {journal} {\bibinfo
  {journal} {Phys. Rev. B}\ }\textbf {\bibinfo {volume} {65}},\ \bibinfo
  {pages} {064105} (\bibinfo {year} {2002})}\BibitemShut {NoStop}%
\bibitem [{\citenamefont {Perez-Mato}\ \emph {et~al.}(2009)\citenamefont
  {Perez-Mato}, \citenamefont {Withers}, \citenamefont {Larsson}, \citenamefont
  {Orobengoa},\ and\ \citenamefont {Liu}}]{PhysRevB.79.064111}%
  \BibitemOpen
  \bibfield  {author} {\bibinfo {author} {\bibfnamefont {J.~M.}\ \bibnamefont
  {Perez-Mato}}, \bibinfo {author} {\bibfnamefont {R.~L.}\ \bibnamefont
  {Withers}}, \bibinfo {author} {\bibfnamefont {A.-K.}\ \bibnamefont
  {Larsson}}, \bibinfo {author} {\bibfnamefont {D.}~\bibnamefont {Orobengoa}},\
  and\ \bibinfo {author} {\bibfnamefont {Y.}~\bibnamefont {Liu}},\ }\bibfield
  {title} {\bibinfo {title} {{Distortion modes and related ferroic properties
  of the stuffed tridymite-type compounds ${\text{SrAl}}_{2}{\text{O}}_{4}$ and
  ${\text{BaAl}}_{2}{\text{O}}_{4}$}},\ }\href
  {https://doi.org/10.1103/PhysRevB.79.064111} {\bibfield  {journal} {\bibinfo
  {journal} {Phys. Rev. B}\ }\textbf {\bibinfo {volume} {79}},\ \bibinfo
  {pages} {064111} (\bibinfo {year} {2009})}\BibitemShut {NoStop}%
\bibitem [{\citenamefont {Ishii}\ \emph {et~al.}(2016)\citenamefont {Ishii},
  \citenamefont {Mori}, \citenamefont {Nakahira}, \citenamefont {Moriyoshi},
  \citenamefont {Park}, \citenamefont {Kim}, \citenamefont {Moriwake},
  \citenamefont {Taniguchi},\ and\ \citenamefont
  {Kuroiwa}}]{PhysRevB.93.134108}%
  \BibitemOpen
  \bibfield  {author} {\bibinfo {author} {\bibfnamefont {Y.}~\bibnamefont
  {Ishii}}, \bibinfo {author} {\bibfnamefont {S.}~\bibnamefont {Mori}},
  \bibinfo {author} {\bibfnamefont {Y.}~\bibnamefont {Nakahira}}, \bibinfo
  {author} {\bibfnamefont {C.}~\bibnamefont {Moriyoshi}}, \bibinfo {author}
  {\bibfnamefont {J.}~\bibnamefont {Park}}, \bibinfo {author} {\bibfnamefont
  {B.~G.}\ \bibnamefont {Kim}}, \bibinfo {author} {\bibfnamefont
  {H.}~\bibnamefont {Moriwake}}, \bibinfo {author} {\bibfnamefont
  {H.}~\bibnamefont {Taniguchi}},\ and\ \bibinfo {author} {\bibfnamefont
  {Y.}~\bibnamefont {Kuroiwa}},\ }\bibfield  {title} {\bibinfo {title} {{Two
  competing soft modes and an unusual phase transition in the stuffed
  tridymite-type oxide ${\mathrm{BaAl}}_{2}{\mathrm{O}}_{4}$}},\ }\href
  {https://doi.org/10.1103/PhysRevB.93.134108} {\bibfield  {journal} {\bibinfo
  {journal} {Phys. Rev. B}\ }\textbf {\bibinfo {volume} {93}},\ \bibinfo
  {pages} {134108} (\bibinfo {year} {2016})}\BibitemShut {NoStop}%
\bibitem [{\citenamefont {Smidt}\ \emph {et~al.}(2020)\citenamefont {Smidt},
  \citenamefont {Mack}, \citenamefont {Reyes-Lillo}, \citenamefont {Jain},\
  and\ \citenamefont {Neaton}}]{Smidt2020}%
  \BibitemOpen
  \bibfield  {author} {\bibinfo {author} {\bibfnamefont {T.~E.}\ \bibnamefont
  {Smidt}}, \bibinfo {author} {\bibfnamefont {S.~A.}\ \bibnamefont {Mack}},
  \bibinfo {author} {\bibfnamefont {S.~E.}\ \bibnamefont {Reyes-Lillo}},
  \bibinfo {author} {\bibfnamefont {A.}~\bibnamefont {Jain}},\ and\ \bibinfo
  {author} {\bibfnamefont {J.~B.}\ \bibnamefont {Neaton}},\ }\bibfield  {title}
  {\bibinfo {title} {{An automatically curated first-principles database of
  ferroelectrics}},\ }\href {https://doi.org/10.1038/s41597-020-0407-9}
  {\bibfield  {journal} {\bibinfo  {journal} {Sci. Data}\ }\textbf {\bibinfo
  {volume} {7}},\ \bibinfo {pages} {72} (\bibinfo {year} {2020})}\BibitemShut
  {NoStop}%
\bibitem [{\citenamefont {Hu}\ \emph {et~al.}(2007)\citenamefont {Hu},
  \citenamefont {Liu}, \citenamefont {Dong}, \citenamefont {Zhang},
  \citenamefont {Bao}, \citenamefont {Lao},\ and\ \citenamefont
  {Wang}}]{Hu2007}%
  \BibitemOpen
  \bibfield  {author} {\bibinfo {author} {\bibfnamefont {C.~G.}\ \bibnamefont
  {Hu}}, \bibinfo {author} {\bibfnamefont {H.}~\bibnamefont {Liu}}, \bibinfo
  {author} {\bibfnamefont {W.~T.}\ \bibnamefont {Dong}}, \bibinfo {author}
  {\bibfnamefont {Y.~Y.}\ \bibnamefont {Zhang}}, \bibinfo {author}
  {\bibfnamefont {G.}~\bibnamefont {Bao}}, \bibinfo {author} {\bibfnamefont
  {C.~S.}\ \bibnamefont {Lao}},\ and\ \bibinfo {author} {\bibfnamefont {Z.~L.}\
  \bibnamefont {Wang}},\ }\bibfield  {title} {\bibinfo {title} {{La(OH)$_3$ and
  La$_2$O$_3$ Nanobelts-Synthesis and Physical Properties}},\ }\href
  {https://doi.org/10.1002/adma.200601300} {\bibfield  {journal} {\bibinfo
  {journal} {Adv. Mater.}\ }\textbf {\bibinfo {volume} {19}},\ \bibinfo {pages}
  {470} (\bibinfo {year} {2007})}\BibitemShut {NoStop}%
\bibitem [{\citenamefont {Luo}\ \emph {et~al.}(2023)\citenamefont {Luo},
  \citenamefont {Ji}, \citenamefont {Chen}, \citenamefont {Xu}, \citenamefont
  {Zhang}, \citenamefont {Xiang},\ and\ \citenamefont
  {Bellaiche}}]{PhysRevB.107.L241107}%
  \BibitemOpen
  \bibfield  {author} {\bibinfo {author} {\bibfnamefont {W.}~\bibnamefont
  {Luo}}, \bibinfo {author} {\bibfnamefont {J.}~\bibnamefont {Ji}}, \bibinfo
  {author} {\bibfnamefont {P.}~\bibnamefont {Chen}}, \bibinfo {author}
  {\bibfnamefont {Y.}~\bibnamefont {Xu}}, \bibinfo {author} {\bibfnamefont
  {L.}~\bibnamefont {Zhang}}, \bibinfo {author} {\bibfnamefont
  {H.}~\bibnamefont {Xiang}},\ and\ \bibinfo {author} {\bibfnamefont
  {L.}~\bibnamefont {Bellaiche}},\ }\bibfield  {title} {\bibinfo {title}
  {{Nonlinear phonon Hall effects in ferroelectrics: Existence and nonvolatile
  electrical control}},\ }\href {https://doi.org/10.1103/PhysRevB.107.L241107}
  {\bibfield  {journal} {\bibinfo  {journal} {Phys. Rev. B}\ }\textbf {\bibinfo
  {volume} {107}},\ \bibinfo {pages} {L241107} (\bibinfo {year}
  {2023})}\BibitemShut {NoStop}%
\bibitem [{\citenamefont {Im}\ \emph {et~al.}(2022)\citenamefont {Im},
  \citenamefont {Kim},\ and\ \citenamefont {Jin}}]{im2022ferroelectricity}%
  \BibitemOpen
  \bibfield  {author} {\bibinfo {author} {\bibfnamefont {J.}~\bibnamefont
  {Im}}, \bibinfo {author} {\bibfnamefont {C.~H.}\ \bibnamefont {Kim}},\ and\
  \bibinfo {author} {\bibfnamefont {H.}~\bibnamefont {Jin}},\ }\bibfield
  {title} {\bibinfo {title} {{Ferroelectricity-driven phonon Berry curvature
  and nonlinear phonon Hall transports}},\ }\href
  {https://doi.org/10.1021/acs.nanolett.2c03095} {\bibfield  {journal}
  {\bibinfo  {journal} {Nano Lett.}\ }\textbf {\bibinfo {volume} {22}},\
  \bibinfo {pages} {8281} (\bibinfo {year} {2022})}\BibitemShut {NoStop}%
\bibitem [{\citenamefont {Yu}\ \emph {et~al.}(2022)\citenamefont {Yu},
  \citenamefont {Zhang}, \citenamefont {Liu}, \citenamefont {Wu}, \citenamefont
  {Li}, \citenamefont {Zhang}, \citenamefont {Yang},\ and\ \citenamefont
  {Yao}}]{yu2022encyclopedia}%
  \BibitemOpen
  \bibfield  {author} {\bibinfo {author} {\bibfnamefont {Z.-M.}\ \bibnamefont
  {Yu}}, \bibinfo {author} {\bibfnamefont {Z.}~\bibnamefont {Zhang}}, \bibinfo
  {author} {\bibfnamefont {G.-B.}\ \bibnamefont {Liu}}, \bibinfo {author}
  {\bibfnamefont {W.}~\bibnamefont {Wu}}, \bibinfo {author} {\bibfnamefont
  {X.-P.}\ \bibnamefont {Li}}, \bibinfo {author} {\bibfnamefont {R.-W.}\
  \bibnamefont {Zhang}}, \bibinfo {author} {\bibfnamefont {S.~A.}\ \bibnamefont
  {Yang}},\ and\ \bibinfo {author} {\bibfnamefont {Y.}~\bibnamefont {Yao}},\
  }\bibfield  {title} {\bibinfo {title} {{Encyclopedia of emergent particles in
  three-dimensional crystals}},\ }\href
  {https://doi.org/10.1016/j.scib.2021.10.023} {\bibfield  {journal} {\bibinfo
  {journal} {Sci. Bull.}\ }\textbf {\bibinfo {volume} {67}},\ \bibinfo {pages}
  {375} (\bibinfo {year} {2022})}\BibitemShut {NoStop}%
\bibitem [{\citenamefont {Kresse}\ and\ \citenamefont
  {Furthm\"uller}(1996)}]{PRB54.11169}%
  \BibitemOpen
  \bibfield  {author} {\bibinfo {author} {\bibfnamefont {G.}~\bibnamefont
  {Kresse}}\ and\ \bibinfo {author} {\bibfnamefont {J.}~\bibnamefont
  {Furthm\"uller}},\ }\bibfield  {title} {\bibinfo {title} {{Efficient
  iterative schemes for ab initio total-energy calculations using a plane-wave
  basis set}},\ }\href {https://doi.org/10.1103/physrevb.54.11169} {\bibfield
  {journal} {\bibinfo  {journal} {Phys. Rev. B}\ }\textbf {\bibinfo {volume}
  {54}},\ \bibinfo {pages} {11169} (\bibinfo {year} {1996})}\BibitemShut
  {NoStop}%
\bibitem [{\citenamefont {Perdew}\ \emph {et~al.}(1996)\citenamefont {Perdew},
  \citenamefont {Burke},\ and\ \citenamefont {Ernzerhof}}]{PRL77.3865}%
  \BibitemOpen
  \bibfield  {author} {\bibinfo {author} {\bibfnamefont {J.~P.}\ \bibnamefont
  {Perdew}}, \bibinfo {author} {\bibfnamefont {K.}~\bibnamefont {Burke}},\ and\
  \bibinfo {author} {\bibfnamefont {M.}~\bibnamefont {Ernzerhof}},\ }\bibfield
  {title} {\bibinfo {title} {{Generalized gradient approximation made
  simple}},\ }\href {https://doi.org/10.1103/PhysRevLett.77.3865} {\bibfield
  {journal} {\bibinfo  {journal} {Phys. Rev. Lett.}\ }\textbf {\bibinfo
  {volume} {77}},\ \bibinfo {pages} {3865} (\bibinfo {year}
  {1996})}\BibitemShut {NoStop}%
\bibitem [{\citenamefont {Perdew}\ \emph {et~al.}(2008)\citenamefont {Perdew},
  \citenamefont {Ruzsinszky}, \citenamefont {Csonka}, \citenamefont {Vydrov},
  \citenamefont {Scuseria}, \citenamefont {Constantin}, \citenamefont {Zhou},\
  and\ \citenamefont {Burke}}]{3}%
  \BibitemOpen
  \bibfield  {author} {\bibinfo {author} {\bibfnamefont {J.~P.}\ \bibnamefont
  {Perdew}}, \bibinfo {author} {\bibfnamefont {A.}~\bibnamefont {Ruzsinszky}},
  \bibinfo {author} {\bibfnamefont {G.~I.}\ \bibnamefont {Csonka}}, \bibinfo
  {author} {\bibfnamefont {O.~A.}\ \bibnamefont {Vydrov}}, \bibinfo {author}
  {\bibfnamefont {G.~E.}\ \bibnamefont {Scuseria}}, \bibinfo {author}
  {\bibfnamefont {L.~A.}\ \bibnamefont {Constantin}}, \bibinfo {author}
  {\bibfnamefont {X.}~\bibnamefont {Zhou}},\ and\ \bibinfo {author}
  {\bibfnamefont {K.}~\bibnamefont {Burke}},\ }\bibfield  {title} {\bibinfo
  {title} {{Restoring the Density-Gradient Expansion for Exchange in Solids and
  Surfaces}},\ }\href {https://doi.org/10.1103/PhysRevLett.100.136406}
  {\bibfield  {journal} {\bibinfo  {journal} {Phys. Rev. Lett.}\ }\textbf
  {\bibinfo {volume} {100}},\ \bibinfo {pages} {136406} (\bibinfo {year}
  {2008})}\BibitemShut {NoStop}%
\bibitem [{\citenamefont {Grimme}\ \emph {et~al.}(2011)\citenamefont {Grimme},
  \citenamefont {Ehrlich},\ and\ \citenamefont {Goerigk}}]{4}%
  \BibitemOpen
  \bibfield  {author} {\bibinfo {author} {\bibfnamefont {S.}~\bibnamefont
  {Grimme}}, \bibinfo {author} {\bibfnamefont {S.}~\bibnamefont {Ehrlich}},\
  and\ \bibinfo {author} {\bibfnamefont {L.}~\bibnamefont {Goerigk}},\
  }\bibfield  {title} {\bibinfo {title} {{Effect of the damping function in
  dispersion corrected density functional theory}},\ }\href
  {https://doi.org/10.1002/jcc.21759} {\bibfield  {journal} {\bibinfo
  {journal} {J. Comput. Chem.}\ }\textbf {\bibinfo {volume} {32}},\ \bibinfo
  {pages} {1456} (\bibinfo {year} {2011})}\BibitemShut {NoStop}%
\bibitem [{\citenamefont {King-Smith}\ and\ \citenamefont
  {Vanderbilt}(1993)}]{6}%
  \BibitemOpen
  \bibfield  {author} {\bibinfo {author} {\bibfnamefont {R.~D.}\ \bibnamefont
  {King-Smith}}\ and\ \bibinfo {author} {\bibfnamefont {D.}~\bibnamefont
  {Vanderbilt}},\ }\bibfield  {title} {\bibinfo {title} {{Theory of
  polarization of crystalline solids}},\ }\href
  {https://doi.org/10.1103/PhysRevB.47.1651} {\bibfield  {journal} {\bibinfo
  {journal} {Phys. Rev. B}\ }\textbf {\bibinfo {volume} {47}},\ \bibinfo
  {pages} {1651(R)} (\bibinfo {year} {1993})}\BibitemShut {NoStop}%
\bibitem [{\citenamefont {Henkelman}\ \emph {et~al.}(2000)\citenamefont
  {Henkelman}, \citenamefont {Uberuaga},\ and\ \citenamefont
  {J{\'o}nsson}}]{JCP113.9901}%
  \BibitemOpen
  \bibfield  {author} {\bibinfo {author} {\bibfnamefont {G.}~\bibnamefont
  {Henkelman}}, \bibinfo {author} {\bibfnamefont {B.~P.}\ \bibnamefont
  {Uberuaga}},\ and\ \bibinfo {author} {\bibfnamefont {H.}~\bibnamefont
  {J{\'o}nsson}},\ }\bibfield  {title} {\bibinfo {title} {{A climbing image
  nudged elastic band method for finding saddle points and minimum energy
  paths}},\ }\href {https://doi.org/10.1063/1.1329672} {\bibfield  {journal}
  {\bibinfo  {journal} {J. Chem. Phys.}\ }\textbf {\bibinfo {volume} {113}},\
  \bibinfo {pages} {9901} (\bibinfo {year} {2000})}\BibitemShut {NoStop}%
\bibitem [{\citenamefont {Togo}\ and\ \citenamefont
  {Tanaka}(2015)}]{phonon_calc}%
  \BibitemOpen
  \bibfield  {author} {\bibinfo {author} {\bibfnamefont {A.}~\bibnamefont
  {Togo}}\ and\ \bibinfo {author} {\bibfnamefont {I.}~\bibnamefont {Tanaka}},\
  }\bibfield  {title} {\bibinfo {title} {{First principles phonon calculations
  in materials science}},\ }\href
  {https://doi.org/10.1016/j.scriptamat.2015.07.021} {\bibfield  {journal}
  {\bibinfo  {journal} {Scr. Mater.}\ }\textbf {\bibinfo {volume} {108}},\
  \bibinfo {pages} {1} (\bibinfo {year} {2015})}\BibitemShut {NoStop}%
\bibitem [{\citenamefont {Wu}\ \emph {et~al.}(2018{\natexlab{b}})\citenamefont
  {Wu}, \citenamefont {Zhang}, \citenamefont {Song}, \citenamefont {Troyer},\
  and\ \citenamefont {Soluyanov}}]{CPC224.405}%
  \BibitemOpen
  \bibfield  {author} {\bibinfo {author} {\bibfnamefont {Q.}~\bibnamefont
  {Wu}}, \bibinfo {author} {\bibfnamefont {S.}~\bibnamefont {Zhang}}, \bibinfo
  {author} {\bibfnamefont {H.-F.}\ \bibnamefont {Song}}, \bibinfo {author}
  {\bibfnamefont {M.}~\bibnamefont {Troyer}},\ and\ \bibinfo {author}
  {\bibfnamefont {A.~A.}\ \bibnamefont {Soluyanov}},\ }\bibfield  {title}
  {\bibinfo {title} {{WannierTools: An open-source software package for novel
  topological materials}},\ }\href {https://doi.org/10.1016/j.cpc.2017.09.033}
  {\bibfield  {journal} {\bibinfo  {journal} {Comput. Phys. Commun.}\ }\textbf
  {\bibinfo {volume} {224}},\ \bibinfo {pages} {405} (\bibinfo {year}
  {2018}{\natexlab{b}})}\BibitemShut {NoStop}%
\end{thebibliography}%


\begin{thebibliography}{13}%
\makeatletter
\providecommand \@ifxundefined [1]{%
 \@ifx{#1\undefined}
}%
\providecommand \@ifnum [1]{%
 \ifnum #1\expandafter \@firstoftwo
 \else \expandafter \@secondoftwo
 \fi
}%
\providecommand \@ifx [1]{%
 \ifx #1\expandafter \@firstoftwo
 \else \expandafter \@secondoftwo
 \fi
}%
\providecommand \natexlab [1]{#1}%
\providecommand \enquote  [1]{``#1''}%
\providecommand \bibnamefont  [1]{#1}%
\providecommand \bibfnamefont [1]{#1}%
\providecommand \citenamefont [1]{#1}%
\providecommand \href@noop [0]{\@secondoftwo}%
\providecommand \href [0]{\begingroup \@sanitize@url \@href}%
\providecommand \@href[1]{\@@startlink{#1}\@@href}%
\providecommand \@@href[1]{\endgroup#1\@@endlink}%
\providecommand \@sanitize@url [0]{\catcode `\\12\catcode `\$12\catcode
  `\&12\catcode `\#12\catcode `\^12\catcode `\_12\catcode `\%12\relax}%
\providecommand \@@startlink[1]{}%
\providecommand \@@endlink[0]{}%
\providecommand \url  [0]{\begingroup\@sanitize@url \@url }%
\providecommand \@url [1]{\endgroup\@href {#1}{\urlprefix }}%
\providecommand \urlprefix  [0]{URL }%
\providecommand \Eprint [0]{\href }%
\providecommand \doibase [0]{https://doi.org/}%
\providecommand \selectlanguage [0]{\@gobble}%
\providecommand \bibinfo  [0]{\@secondoftwo}%
\providecommand \bibfield  [0]{\@secondoftwo}%
\providecommand \translation [1]{[#1]}%
\providecommand \BibitemOpen [0]{}%
\providecommand \bibitemStop [0]{}%
\providecommand \bibitemNoStop [0]{.\EOS\space}%
\providecommand \EOS [0]{\spacefactor3000\relax}%
\providecommand \BibitemShut  [1]{\csname bibitem#1\endcsname}%
\let\auto@bib@innerbib\@empty
\bibitem [{\citenamefont {Kresse}\ and\ \citenamefont
  {Furthm\"uller}(1996)}]{1}%
  \BibitemOpen
  \bibfield  {author} {\bibinfo {author} {\bibfnamefont {G.}~\bibnamefont
  {Kresse}}\ and\ \bibinfo {author} {\bibfnamefont {J.}~\bibnamefont
  {Furthm\"uller}},\ }\bibfield  {title} {\bibinfo {title} {{Efficient
  iterative schemes for ab initio total-energy calculations using a plane-wave
  basis set}},\ }\href {https://doi.org/10.1103/PhysRevB.54.11169} {\bibfield
  {journal} {\bibinfo  {journal} {Phys. Rev. B}\ }\textbf {\bibinfo {volume}
  {54}},\ \bibinfo {pages} {11169} (\bibinfo {year} {1996})}\BibitemShut
  {NoStop}%
\bibitem [{\citenamefont {Perdew}\ \emph {et~al.}(1996)\citenamefont {Perdew},
  \citenamefont {Burke},\ and\ \citenamefont {Ernzerhof}}]{PRL77.3865}%
  \BibitemOpen
  \bibfield  {author} {\bibinfo {author} {\bibfnamefont {J.~P.}\ \bibnamefont
  {Perdew}}, \bibinfo {author} {\bibfnamefont {K.}~\bibnamefont {Burke}},\ and\
  \bibinfo {author} {\bibfnamefont {M.}~\bibnamefont {Ernzerhof}},\ }\bibfield
  {title} {\bibinfo {title} {{Generalized gradient approximation made
  simple}},\ }\href {https://doi.org/10.1103/PhysRevLett.77.3865} {\bibfield
  {journal} {\bibinfo  {journal} {Phys. Rev. Lett.}\ }\textbf {\bibinfo
  {volume} {77}},\ \bibinfo {pages} {3865} (\bibinfo {year}
  {1996})}\BibitemShut {NoStop}%
\bibitem [{\citenamefont {Perdew}\ \emph {et~al.}(2008)\citenamefont {Perdew},
  \citenamefont {Ruzsinszky}, \citenamefont {Csonka}, \citenamefont {Vydrov},
  \citenamefont {Scuseria}, \citenamefont {Constantin}, \citenamefont {Zhou},\
  and\ \citenamefont {Burke}}]{2}%
  \BibitemOpen
  \bibfield  {author} {\bibinfo {author} {\bibfnamefont {J.~P.}\ \bibnamefont
  {Perdew}}, \bibinfo {author} {\bibfnamefont {A.}~\bibnamefont {Ruzsinszky}},
  \bibinfo {author} {\bibfnamefont {G.~I.}\ \bibnamefont {Csonka}}, \bibinfo
  {author} {\bibfnamefont {O.~A.}\ \bibnamefont {Vydrov}}, \bibinfo {author}
  {\bibfnamefont {G.~E.}\ \bibnamefont {Scuseria}}, \bibinfo {author}
  {\bibfnamefont {L.~A.}\ \bibnamefont {Constantin}}, \bibinfo {author}
  {\bibfnamefont {X.}~\bibnamefont {Zhou}},\ and\ \bibinfo {author}
  {\bibfnamefont {K.}~\bibnamefont {Burke}},\ }\bibfield  {title} {\bibinfo
  {title} {{Restoring the Density-Gradient Expansion for Exchange in Solids and
  Surfaces}},\ }\href {https://doi.org/10.1103/PhysRevLett.100.136406}
  {\bibfield  {journal} {\bibinfo  {journal} {Phys. Rev. Lett.}\ }\textbf
  {\bibinfo {volume} {100}},\ \bibinfo {pages} {136406} (\bibinfo {year}
  {2008})}\BibitemShut {NoStop}%
\bibitem [{\citenamefont {Grimme}\ \emph {et~al.}(2011)\citenamefont {Grimme},
  \citenamefont {Ehrlich},\ and\ \citenamefont {Goerigk}}]{grimme2011effect}%
  \BibitemOpen
  \bibfield  {author} {\bibinfo {author} {\bibfnamefont {S.}~\bibnamefont
  {Grimme}}, \bibinfo {author} {\bibfnamefont {S.}~\bibnamefont {Ehrlich}},\
  and\ \bibinfo {author} {\bibfnamefont {L.}~\bibnamefont {Goerigk}},\
  }\bibfield  {title} {\bibinfo {title} {Effect of the damping function in
  dispersion corrected density functional theory},\ }\href
  {https://doi.org/10.1002/jcc.21759} {\bibfield  {journal} {\bibinfo
  {journal} {J. Comput. Chem.}\ }\textbf {\bibinfo {volume} {32}},\ \bibinfo
  {pages} {1456} (\bibinfo {year} {2011})}\BibitemShut {NoStop}%
\bibitem [{\citenamefont {Henkelman}\ \emph {et~al.}(2000)\citenamefont
  {Henkelman}, \citenamefont {Uberuaga},\ and\ \citenamefont
  {J{\'o}nsson}}]{3}%
  \BibitemOpen
  \bibfield  {author} {\bibinfo {author} {\bibfnamefont {G.}~\bibnamefont
  {Henkelman}}, \bibinfo {author} {\bibfnamefont {B.~P.}\ \bibnamefont
  {Uberuaga}},\ and\ \bibinfo {author} {\bibfnamefont {H.}~\bibnamefont
  {J{\'o}nsson}},\ }\bibfield  {title} {\bibinfo {title} {{A climbing image
  nudged elastic band method for finding saddle points and minimum energy
  paths}},\ }\href {https://doi.org/10.1063/1.1329672} {\bibfield  {journal}
  {\bibinfo  {journal} {J. Chem. Phys.}\ }\textbf {\bibinfo {volume} {113}},\
  \bibinfo {pages} {9901} (\bibinfo {year} {2000})}\BibitemShut {NoStop}%
\bibitem [{\citenamefont {King-Smith}\ and\ \citenamefont
  {Vanderbilt}(1993)}]{PhysRevB.47.1651}%
  \BibitemOpen
  \bibfield  {author} {\bibinfo {author} {\bibfnamefont {R.~D.}\ \bibnamefont
  {King-Smith}}\ and\ \bibinfo {author} {\bibfnamefont {D.}~\bibnamefont
  {Vanderbilt}},\ }\bibfield  {title} {\bibinfo {title} {{Theory of
  polarization of crystalline solids}},\ }\href
  {https://doi.org/10.1103/PhysRevB.47.1651} {\bibfield  {journal} {\bibinfo
  {journal} {Phys. Rev. B}\ }\textbf {\bibinfo {volume} {47}},\ \bibinfo
  {pages} {1651(R)} (\bibinfo {year} {1993})}\BibitemShut {NoStop}%
\bibitem [{\citenamefont {Togo}\ and\ \citenamefont {Tanaka}(2015)}]{4}%
  \BibitemOpen
  \bibfield  {author} {\bibinfo {author} {\bibfnamefont {A.}~\bibnamefont
  {Togo}}\ and\ \bibinfo {author} {\bibfnamefont {I.}~\bibnamefont {Tanaka}},\
  }\bibfield  {title} {\bibinfo {title} {{First principles phonon calculations
  in materials science}},\ }\href
  {https://doi.org/10.1016/j.scriptamat.2015.07.021} {\bibfield  {journal}
  {\bibinfo  {journal} {Scr. Mater.}\ }\textbf {\bibinfo {volume} {108}},\
  \bibinfo {pages} {1} (\bibinfo {year} {2015})}\BibitemShut {NoStop}%
\bibitem [{\citenamefont {Wu}\ \emph {et~al.}(2018)\citenamefont {Wu},
  \citenamefont {Zhang}, \citenamefont {Song}, \citenamefont {Troyer},\ and\
  \citenamefont {Soluyanov}}]{5}%
  \BibitemOpen
  \bibfield  {author} {\bibinfo {author} {\bibfnamefont {Q.}~\bibnamefont
  {Wu}}, \bibinfo {author} {\bibfnamefont {S.}~\bibnamefont {Zhang}}, \bibinfo
  {author} {\bibfnamefont {H.-F.}\ \bibnamefont {Song}}, \bibinfo {author}
  {\bibfnamefont {M.}~\bibnamefont {Troyer}},\ and\ \bibinfo {author}
  {\bibfnamefont {A.~A.}\ \bibnamefont {Soluyanov}},\ }\bibfield  {title}
  {\bibinfo {title} {{WannierTools: An open-source software package for novel
  topological materials}},\ }\href {https://doi.org/10.1016/j.cpc.2017.09.033}
  {\bibfield  {journal} {\bibinfo  {journal} {Comput. Phys. Commun.}\ }\textbf
  {\bibinfo {volume} {224}},\ \bibinfo {pages} {405} (\bibinfo {year}
  {2018})}\BibitemShut {NoStop}%
\bibitem [{\citenamefont {Huang}\ \emph {et~al.}(1994)\citenamefont {Huang},
  \citenamefont {Von Der~M{\"u}hll}, \citenamefont {Ravez},\ and\ \citenamefont
  {Hagenmuller}}]{huang1994structural}%
  \BibitemOpen
  \bibfield  {author} {\bibinfo {author} {\bibfnamefont {S.-Y.}\ \bibnamefont
  {Huang}}, \bibinfo {author} {\bibfnamefont {R.}~\bibnamefont {Von
  Der~M{\"u}hll}}, \bibinfo {author} {\bibfnamefont {J.}~\bibnamefont
  {Ravez}},\ and\ \bibinfo {author} {\bibfnamefont {P.}~\bibnamefont
  {Hagenmuller}},\ }\bibfield  {title} {\bibinfo {title} {{Structural,
  ferroelectric and pyroelectric properties of nonstoichiometric ceramics based
  on BaAl2O4}},\ }\href {https://doi.org/10.1016/0022-3697(94)90192-9}
  {\bibfield  {journal} {\bibinfo  {journal} {J. Phys. Chem. Solids}\ }\textbf
  {\bibinfo {volume} {55}},\ \bibinfo {pages} {119} (\bibinfo {year}
  {1994})}\BibitemShut {NoStop}%
\bibitem [{\citenamefont {Stokes}\ \emph {et~al.}(2002)\citenamefont {Stokes},
  \citenamefont {Sadate}, \citenamefont {Hatch}, \citenamefont {Boyer},\ and\
  \citenamefont {Mehl}}]{PhysRevB.65.064105}%
  \BibitemOpen
  \bibfield  {author} {\bibinfo {author} {\bibfnamefont {H.~T.}\ \bibnamefont
  {Stokes}}, \bibinfo {author} {\bibfnamefont {C.}~\bibnamefont {Sadate}},
  \bibinfo {author} {\bibfnamefont {D.~M.}\ \bibnamefont {Hatch}}, \bibinfo
  {author} {\bibfnamefont {L.~L.}\ \bibnamefont {Boyer}},\ and\ \bibinfo
  {author} {\bibfnamefont {M.~J.}\ \bibnamefont {Mehl}},\ }\bibfield  {title}
  {\bibinfo {title} {{Analysis of the ferroelectric phase transition in
  ${\mathrm{BaAl}}_{2}{\mathrm{O}}_{4}$ by group theoretical methods and
  first-principles calculations}},\ }\href
  {https://doi.org/10.1103/PhysRevB.65.064105} {\bibfield  {journal} {\bibinfo
  {journal} {Phys. Rev. B}\ }\textbf {\bibinfo {volume} {65}},\ \bibinfo
  {pages} {064105} (\bibinfo {year} {2002})}\BibitemShut {NoStop}%
\bibitem [{\citenamefont {Perez-Mato}\ \emph {et~al.}(2009)\citenamefont
  {Perez-Mato}, \citenamefont {Withers}, \citenamefont {Larsson}, \citenamefont
  {Orobengoa},\ and\ \citenamefont {Liu}}]{PhysRevB.79.064111}%
  \BibitemOpen
  \bibfield  {author} {\bibinfo {author} {\bibfnamefont {J.~M.}\ \bibnamefont
  {Perez-Mato}}, \bibinfo {author} {\bibfnamefont {R.~L.}\ \bibnamefont
  {Withers}}, \bibinfo {author} {\bibfnamefont {A.-K.}\ \bibnamefont
  {Larsson}}, \bibinfo {author} {\bibfnamefont {D.}~\bibnamefont {Orobengoa}},\
  and\ \bibinfo {author} {\bibfnamefont {Y.}~\bibnamefont {Liu}},\ }\bibfield
  {title} {\bibinfo {title} {{Distortion modes and related ferroic properties
  of the stuffed tridymite-type compounds ${\text{SrAl}}_{2}{\text{O}}_{4}$ and
  ${\text{BaAl}}_{2}{\text{O}}_{4}$}},\ }\href
  {https://doi.org/10.1103/PhysRevB.79.064111} {\bibfield  {journal} {\bibinfo
  {journal} {Phys. Rev. B}\ }\textbf {\bibinfo {volume} {79}},\ \bibinfo
  {pages} {064111} (\bibinfo {year} {2009})}\BibitemShut {NoStop}%
\bibitem [{\citenamefont {Ishii}\ \emph {et~al.}(2016)\citenamefont {Ishii},
  \citenamefont {Mori}, \citenamefont {Nakahira}, \citenamefont {Moriyoshi},
  \citenamefont {Park}, \citenamefont {Kim}, \citenamefont {Moriwake},
  \citenamefont {Taniguchi},\ and\ \citenamefont
  {Kuroiwa}}]{PhysRevB.93.134108}%
  \BibitemOpen
  \bibfield  {author} {\bibinfo {author} {\bibfnamefont {Y.}~\bibnamefont
  {Ishii}}, \bibinfo {author} {\bibfnamefont {S.}~\bibnamefont {Mori}},
  \bibinfo {author} {\bibfnamefont {Y.}~\bibnamefont {Nakahira}}, \bibinfo
  {author} {\bibfnamefont {C.}~\bibnamefont {Moriyoshi}}, \bibinfo {author}
  {\bibfnamefont {J.}~\bibnamefont {Park}}, \bibinfo {author} {\bibfnamefont
  {B.~G.}\ \bibnamefont {Kim}}, \bibinfo {author} {\bibfnamefont
  {H.}~\bibnamefont {Moriwake}}, \bibinfo {author} {\bibfnamefont
  {H.}~\bibnamefont {Taniguchi}},\ and\ \bibinfo {author} {\bibfnamefont
  {Y.}~\bibnamefont {Kuroiwa}},\ }\bibfield  {title} {\bibinfo {title} {{Two
  competing soft modes and an unusual phase transition in the stuffed
  tridymite-type oxide ${\mathrm{BaAl}}_{2}{\mathrm{O}}_{4}$}},\ }\href
  {https://doi.org/10.1103/PhysRevB.93.134108} {\bibfield  {journal} {\bibinfo
  {journal} {Phys. Rev. B}\ }\textbf {\bibinfo {volume} {93}},\ \bibinfo
  {pages} {134108} (\bibinfo {year} {2016})}\BibitemShut {NoStop}%
\bibitem [{\citenamefont {Luo}\ \emph {et~al.}(2023)\citenamefont {Luo},
  \citenamefont {Ji}, \citenamefont {Chen}, \citenamefont {Xu}, \citenamefont
  {Zhang}, \citenamefont {Xiang},\ and\ \citenamefont
  {Bellaiche}}]{PhysRevB.107.L241107}%
  \BibitemOpen
  \bibfield  {author} {\bibinfo {author} {\bibfnamefont {W.}~\bibnamefont
  {Luo}}, \bibinfo {author} {\bibfnamefont {J.}~\bibnamefont {Ji}}, \bibinfo
  {author} {\bibfnamefont {P.}~\bibnamefont {Chen}}, \bibinfo {author}
  {\bibfnamefont {Y.}~\bibnamefont {Xu}}, \bibinfo {author} {\bibfnamefont
  {L.}~\bibnamefont {Zhang}}, \bibinfo {author} {\bibfnamefont
  {H.}~\bibnamefont {Xiang}},\ and\ \bibinfo {author} {\bibfnamefont
  {L.}~\bibnamefont {Bellaiche}},\ }\bibfield  {title} {\bibinfo {title}
  {{Nonlinear phonon Hall effects in ferroelectrics: Existence and nonvolatile
  electrical control}},\ }\href {https://doi.org/10.1103/PhysRevB.107.L241107}
  {\bibfield  {journal} {\bibinfo  {journal} {Phys. Rev. B}\ }\textbf {\bibinfo
  {volume} {107}},\ \bibinfo {pages} {L241107} (\bibinfo {year}
  {2023})}\BibitemShut {NoStop}%
\end{thebibliography}%
\end{document}


\title{Supplementary materials
	 for $``$Ferroelectric control of topological charges in charged nodal surfaces$"$}
\author{Zeling Li}
\altaffiliation{These authors contributed equally to this work.}
\address{Research Center for Quantum Physics and Technologies, School of Physical Science and Technology, Inner Mongolia University, Hohhot 010021, China}
\address{Key Laboratory of Semiconductor Photovoltaic Technology and Energy Materials at Universities of Inner Mongolia Autonomous Region, Inner Mongolia University, Hohhot 010021, China}

\author{Yu Liu}
\altaffiliation{These authors contributed equally to this work.}
\address{School of Information Engineering, Ordos Institute of Technology, Ordos, Inner Mongolia 017000, China}

\author{Dongliang Mao}
\address{Research Center for Quantum Physics and Technologies, School of Physical Science and Technology, Inner Mongolia University, Hohhot 010021, China}
\address{Key Laboratory of Semiconductor Photovoltaic Technology and Energy Materials at Universities of Inner Mongolia Autonomous Region, Inner Mongolia University, Hohhot 010021, China}

\author{Lei Wang}
\address{Research Center for Quantum Physics and Technologies, School of Physical Science and Technology, Inner Mongolia University, Hohhot 010021, China}
\address{Inner Mongolia Key Laboratory of Microscale Physics and Atom Innovation, Inner Mongolia University, Hohhot 010021, China}

\author{Botao Fu}
\email{fubotao2008@gmail.com}
\address{College of Physics and Electronic Engineering, Center for Computational Sciences, Sichuan Normal University, Chengdu 610068, China}

\author{Xiao-Ping Li}
\email{xpli@imu.edu.cn}
\address{Research Center for Quantum Physics and Technologies, School of Physical Science and Technology, Inner Mongolia University, Hohhot 010021, China}
\address{Key Laboratory of Semiconductor Photovoltaic Technology and Energy Materials at Universities of Inner Mongolia Autonomous Region, Inner Mongolia University, Hohhot 010021, China}

\maketitle

\section{Candidate space groups and tight-binding models}
In this section, we provide a more detailed and comprehensive explanation of the 22 candidate space groups (SGs) presented in Table I of the main text. The supplementary information includes the topological charge type of the charged nodal surfaces (Type), the candidate space groups (SG), the generators of each candidate space group (Generators), the types of symmetry-protected Weyl points (Weyl point), their locations in the Brillouin zone (Weyl location), and the elementary band representations (EBRs) used to construct the tight-binding models. Additionally, it details whether the topological charge of the charged nodal surface can be switched by ferroelectric polarization (Ferroelectric Switch). To characterize these charged nodal surfaces, we construct the corresponding tight-binding models for all candidate space groups and summarize the resulting properties in Table~\ref{tabs1}. Below we present the explicit construction procedure for the Hamiltonian of each space group.

\begin{table}[htp]
	\caption{Candidate space groups (SGs) for charged nodal surfaces in spinless systems. Type: charge type of the nodal surface; SG: space group number; Generators: group generators; NS: nodal surface location in the Brillouin zone (BZ); Weyl Point: type of Weyl point (C-1, C-2, and C-3 WP denote charge-one, -two, and -three WPs, respectively); Weyl Location: BZ location of the Weyl points; EBRs: elementary band representations; Ferroelectric Switch: indicates whether the topological charge is tunable by ferroelectric polarization; $H$: lattice Hamiltonian.}
	\renewcommand{\arraystretch}{1.5}
	\resizebox{\textwidth}{!}{%
		\begin{tabular}{llllllllll}
			\hline\hline
			Type & SG & BZ & Generators  & NS & Weyl Point &Weyl Location & EBRs & Ferroelectric Switch & H    \\
			\hline
			Inevitable  & 76 & $\Gamma_q$   & $\{C_{4z}^+ \vert 00\tfrac{1}{4}\},\ \{C_{2z} \vert 00\tfrac{1}{2}\}$ & $k_z$=$\pi$ & C-2 WP & $\mathit{\Gamma}$, $M$ & \textit{A}@4a & Y & $H_{76}$ \\ \cline{2-10}
			Charge & 78 & $\Gamma_q$   & $\{C_{4z}^+ \vert 00\tfrac{3}{4}\},\ \{C_{2z} \vert 00\tfrac{1}{2}\}$ & $k_z$=$\pi$ & C-2 WP & $M$ & \textit{A}@4a &  Y & $H_{78}$ \\ \cline{2-10}
			& 90 & $\Gamma_q$   & $\{C_{2z} \vert 000\},\ \{C_{2y} \vert \tfrac{1}{2}\tfrac{1}{2}0\},\ \{C_{4z}^+ \vert \tfrac{1}{2}\tfrac{1}{2}0\}$ & $k_x$=$\pi$,$k_y$=$\pi$ & C-2 WP & $\Gamma$, $M$ & $^{1}\textit{E}^{2}\textit{E}$@2c &N &  $H_{90}$ \\ \cline{2-10}
			& 91 & $\Gamma_q$   & $\{C_{2z} \vert 00\tfrac{1}{2}\},\ \{C_{4z}^+ \vert 00\tfrac{1}{4}\},\ \{C_{2y} \vert 000\}$ & $k_z$=$\pi$ & C-2 WP & $\mathit{\Gamma}$, $M$ & \textit{A}@4b &N &  $H_{91}$ \\ \cline{2-10}
			& 92 & $\Gamma_q$   & $\{C_{2z} \vert 00\tfrac{1}{2}\},\ \{C_{4z}^+ \vert \tfrac{1}{2}\tfrac{1}{2}\tfrac{1}{4}\},\ \{C_{2y} \vert \tfrac{1}{2}\tfrac{1}{2}\tfrac{1}{4}\}$ & $k_x$=$\pi$,$k_y$=$\pi$,$k_z$=$\pi$ & C-2 WP &$\mathit{\Gamma}$& \textit{A}@4a &N &  $H_{92}$ \\ \cline{2-10}
			& 94 & $\Gamma_q$   & $\{C_{2z} \vert 00\tfrac{1}{2}\},\ \{C_{4z}^+ \vert \tfrac{1}{2}\tfrac{1}{2}\tfrac{1}{2}\},\ \{C_{2y} \vert \tfrac{1}{2}\tfrac{1}{2}\tfrac{1}{2}\}$ & $k_x$=$\pi$,$k_y$=$\pi$ & C-2 WP &$\mathit{\Gamma}$& $\textit{B}_1$@2b &N &  $H_{94}^{\Gamma}$ \\ 
			&  & $\Gamma_q$   & $\{C_{2z} \vert 00\tfrac{1}{2}\},\ \{C_{4z}^+ \vert \tfrac{1}{2}\tfrac{1}{2}\tfrac{1}{2}\},\ \{C_{2y} \vert \tfrac{1}{2}\tfrac{1}{2}\tfrac{1}{2}\}$ & $k_x$=$\pi$,$k_y$=$\pi$ & C-2 WP &$Z$& $\textit{B}_1$@2a &N & $H_{94}$ \\ \cline{2-10}
			& 95 & $\Gamma_q$   & $\{C_{2z} \vert 00\tfrac{1}{2}\},\ \{C_{4z}^+ \vert 00\tfrac{3}{4}\},\ \{C_{2y} \vert 000\}$ & $k_z$=$\pi$ & C-2 WP & $\mathit{\Gamma}$, $M$ & \textit{A}@4a &N &  $H_{95}$ \\ \cline{2-10}
			& 96 & $\Gamma_q$   & $\{C_{2z} \vert 00\tfrac{1}{2}\},\ \{C_{4z}^+ \vert \tfrac{1}{2}\tfrac{1}{2}\tfrac{3}{4}\},\ \{C_{2y} \vert \tfrac{1}{2}\tfrac{1}{2}\tfrac{3}{4}\}$ & $k_x$=$\pi$,$k_y$=$\pi$,$k_z$=$\pi$ & C-2 WP &$\mathit{\Gamma}$& \textit{A}@4a &N &  $H_{96}$ \\ \cline{2-10}
			& 169 & $\Gamma_h$  & $\{C_{3z}^+ \vert 00\tfrac{1}{3}\},\ \{C_{2z} \vert 00\tfrac{1}{2}\}$ & $k_z$=$\pi$ & C-1 WP & $K$ & \textit{A}@6a & Y &  $H_{169}^{K}$ \\ 
			&  & $\Gamma_h$  & $\{C_{3z}^+ \vert 00\tfrac{1}{3}\},\ \{C_{2z} \vert 00\tfrac{1}{2}\}$ & $k_z$=$\pi$ & C-2 WP &$\mathit{\Gamma}$& \textit{A}@6a &N &  $H_{169}$ \\ \cline{2-10}
			& 170 & $\Gamma_h$  & $\{C_{3z}^+ \vert 00\tfrac{2}{3}\},\ \{C_{2z} \vert 00\tfrac{1}{2}\}$ & $k_z$=$\pi$ & C-1 WP &$K$ & \textit{A}@6a &  Y &   $H_{170}$ \\ 
			&  & $\Gamma_h$  & $\{C_{3z}^+ \vert 00\tfrac{2}{3}\},\ \{C_{2z} \vert 00\tfrac{1}{2}\}$ & $k_z$=$\pi$ & C-2 WP &$\mathit{\Gamma}$& \textit{A}@6a &N & \\ \cline{2-10}
			& 173 & $\Gamma_h$  & $\{C_{3z}^+ \vert 000\},\ \{C_{2z} \vert 00\tfrac{1}{2}\}$ & $k_z$=$\pi$ & C-1 WP & $K$& $\textit{A}_1$@2b & Y &  $H_{173}^{K}$ \\ 
			&  & $\Gamma_h$  & $\{C_{3z}^+ \vert 000\},\ \{C_{2z} \vert 00\tfrac{1}{2}\}$ & $k_z$=$\pi$ & C-2 WP &$\mathit{\Gamma}$& $^{1}\textit{E}^{2}\textit{E}$@2b &N &  $H_{173}^{\Gamma}$ \\ \cline{2-10}
			& 178 & $\Gamma_h$   & $\{C_{3z}^+ \vert 00\tfrac{1}{3}\},\ \{C_{2z}\vert 00\tfrac{1}{2}\},\ \{C_{2[110]} \vert 00\tfrac{1}{3}\}$ & $k_z$=$\pi$ & C-1 WP & $K$ & \textit{A}@6a & N& $H_{178}$ \\ 
			&  & $\Gamma_h$   & $\{C_{3z}^+ \vert 00\tfrac{1}{3}\},\ \{C_{2z}\vert 00\tfrac{1}{2}\},\ \{C_{2[110]} \vert 00\tfrac{1}{3}\}$ & $k_z$=$\pi$ & C-2 WP &$\mathit{\Gamma}$& \textit{A}@6a &N &  \\ \cline{2-10}
			& 179 & $\Gamma_h$   & $\{C_{3z}^+ \vert 00\tfrac{2}{3}\},\ \{C_{2z}\vert 00\tfrac{1}{2}\},\ \{C_{2[110]} \vert 00\tfrac{2}{3}\}$ & $k_z$=$\pi$ & C-1 WP & $K$ & \textit{A}@6a & N& $H_{179}$ \\ 
			&  & $\Gamma_h$   & $\{C_{3z}^+ \vert 00\tfrac{2}{3}\},\ \{C_{2z}\vert 00\tfrac{1}{2}\},\ \{C_{2[110]} \vert 00\tfrac{2}{3}\}$ & $k_z$=$\pi$ & C-2 WP &$\mathit{\Gamma}$& \textit{A}@6a &N &  \\ \cline{2-10}
			& 182 & $\Gamma_h$   & $\{C_{3z}^+ \vert 000\},\ \{C_{2z}\vert 00\tfrac{1}{2}\},\ \{C_{2[110]} \vert 000\}$ & $k_z$=$\pi$ & C-1 WP & $K$& $\textit{A}_2$@2c &N & $H_{182}^{K}$ \\ 
			&  & $\Gamma_h$   & $\{C_{3z}^+ \vert 000\},\ \{C_{2z}\vert 00\tfrac{1}{2}\},\ \{C_{2[110]} \vert 000\}$ & $k_z$=$\pi$ & C-2 WP &$\mathit{\Gamma}$& \textit{E}@2c &N & $H_{182}^{\Gamma}$ \\ \cline{2-10}
			\hline
			Accidental  & 4  & $\Gamma_m$   & $\{C_{2y} \vert 0\tfrac{1}{2}0\}$ & $k_z$=$\pi$ & C-1 WP & $YC$,$BD$,$AE$,$\mathit{\Gamma}Z$ & \textit{A}@2a & Y & $H_{4}$ \\ \cline{2-10}
			Charge & 17 & $\Gamma_o$   & $\{C_{2z} \vert 00\tfrac{1}{2}\},\ \{C_{2y} \vert 00\tfrac{1}{2}\}$ & $k_z$=$\pi$ & C-1 WP & ${\mathit{\Gamma}Z}$,$YT$,$SR$,$XU$,$\mathit{\Gamma}Y$,$XS$,$YS$,$\mathit{\Gamma}X$& \textit{A}@2c &N &  $H_{17}$ \\ \cline{2-10}
			& 18 & $\Gamma_o$   & $\{C_{2z} \vert 000\},\ \{C_{2y} \vert \tfrac{1}{2}\tfrac{1}{2}0\}$ & $k_x$=$\pi$,$k_y$=$\pi$ & C-1 WP &$\mathit{\Gamma}Y$,${\mathit{\Gamma}X}$,$ZT$,$ZU$,$\mathit{\Gamma}Z$ & \textit{B}@2a &N & $H_{18}$ \\ \cline{2-10}
			& 19 & $\Gamma_o$   & $\{C_{2z} \vert \tfrac{1}{2}0\tfrac{1}{2}\},\ \{C_{2y} \vert 0\tfrac{1}{2}\tfrac{1}{2}\}$ & $k_x$=$\pi$,$k_y$=$\pi$,$k_z$=$\pi$ & C-1 WP & $\mathit{\Gamma}Y$,$\mathit{\Gamma}Z$,${\mathit{\Gamma}X}$ & \textit{A}@4a &N & $H_{19}$ \\ \cline{2-10}
			& 20 & $\Gamma_o^b$ & $\{C_{2z} \vert 00\tfrac{1}{2}\},\ \{C_{2y} \vert 00\tfrac{1}{2}\},\ \{1 \vert \tfrac{1}{2}\tfrac{1}{2}0\}$ & $k_z$=$\pi$ & C-1 WP & ${\mathit{\Gamma}Z}$,$YT$,$SR$,${\mathit{\Gamma}Y}$ & \textit{A}@4a &N & $H_{20}$ \\ \cline{2-10}
			& 76 & $\Gamma_q$   & $\{C_{4z}^+ \vert 00\tfrac{1}{4}\},\ \{C_{2z} \vert 00\tfrac{1}{2}\}$ & $k_z$=$\pi$ & C-1 WP &$\mathit{\Gamma}Z$,$MA$,$XR$& \textit{A}@4a & N & $H_{76}$ \\ \cline{2-10}
			& 78 & $\Gamma_q$   & $\{C_{4z}^+ \vert 00\tfrac{3}{4}\},\ \{C_{2z} \vert 00\tfrac{1}{2}\}$ & $k_z$=$\pi$ & C-1 WP &$\mathit{\Gamma}Z$,$MA$,$XR$& \textit{A}@4a & N & $H_{78}$ \\ \cline{2-10}
			& 90 & $\Gamma_q$   & $\{C_{2z} \vert 000\},\ \{C_{2y} \vert \tfrac{1}{2}\tfrac{1}{2}0\},\ \{C_{4z}^+ \vert \tfrac{1}{2}\tfrac{1}{2}0\}$ & $k_x$=$\pi$,$k_y$=$\pi$ & C-1 WP &$\mathit{\Gamma}X$,$ZR$,$ZA$,$\mathit{\Gamma}M$,$\mathit{\Gamma}Z$& $\textit{B}_1$@2b &N &  $H_{90}^{ZR}$ \\ \cline{2-10}
			& 91 & $\Gamma_q$   & $\{C_{2z} \vert 00\tfrac{1}{2}\},\ \{C_{4z}^+ \vert 00\tfrac{1}{4}\},\ \{C_{2y} \vert 000\}$ & $k_z$=$\pi$ & C-1 WP & $\mathit{\Gamma}X$,$MA$,$XM$,$XR$,${\mathit{\Gamma}Z}$,$\mathit{\Gamma}M$& \textit{A}@4b &N & $H_{91}$ \\ \cline{2-10}
			& 92 & $\Gamma_q$   & $\{C_{2z} \vert 00\tfrac{1}{2}\},\ \{C_{4z}^+ \vert \tfrac{1}{2}\tfrac{1}{2}\tfrac{1}{4}\},\ \{C_{2y} \vert \tfrac{1}{2}\tfrac{1}{2}\tfrac{1}{4}\}$ & $k_x$=$\pi$,$k_y$=$\pi$,$k_z$=$\pi$ & C-1 WP &$\mathit{\Gamma}X$,${\mathit{\Gamma}Z}$,$\mathit{\Gamma}M$& \textit{A}@4a & N& $H_{92}$ \\ \cline{2-10}
			& 94 & $\Gamma_q$   & $\{C_{2z} \vert 00\tfrac{1}{2}\},\ \{C_{4z}^+ \vert \tfrac{1}{2}\tfrac{1}{2}\tfrac{1}{2}\},\ \{C_{2y} \vert \tfrac{1}{2}\tfrac{1}{2}\tfrac{1}{2}\}$ & $k_x$=$\pi$,$k_y$=$\pi$ & C-1 WP &${\mathit{\Gamma}X}$,$\mathit{\Gamma}Z$,$\mathit{\Gamma}M$,$ZR$,$ZA$& $\textit{B}_1$@2a &N & $H_{94}$ \\ \cline{2-10}
			& 95 & $\Gamma_q$   & $\{C_{2z} \vert 00\tfrac{1}{2}\},\ \{C_{4z}^+ \vert 00\tfrac{3}{4}\},\ \{C_{2y} \vert 000\}$ & $k_z$=$\pi$ & C-1 WP & $\mathit{\Gamma}X$,$MA$,$XM$,$XR$,${\mathit{\Gamma}Z}$,$\mathit{\Gamma}M$& \textit{A}@4a &N & $H_{95}$ \\ \cline{2-10}
			& 96 & $\Gamma_q$   & $\{C_{2z} \vert 00\tfrac{1}{2}\},\ \{C_{4z}^+ \vert \tfrac{1}{2}\tfrac{1}{2}\tfrac{3}{4}\},\ \{C_{2y} \vert \tfrac{1}{2}\tfrac{1}{2}\tfrac{3}{4}\}$ & $k_x$=$\pi$,$k_y$=$\pi$,$k_z$=$\pi$ & C-1 WP &${\mathit{\Gamma}X}$,$\mathit{\Gamma}Z$,$\mathit{\Gamma}M$& \textit{A}@4a &N & $H_{96}$ \\ \cline{2-10}
			& 169 & $\Gamma_h$  & $\{C_{3z}^+ \vert 00\tfrac{1}{3}\},\ \{C_{2z} \vert 00\tfrac{1}{2}\}$ & $k_z$=$\pi$ & C-1 WP &$\mathit{\Gamma}A$,$ML$,${\mathit{KH}}$& \textit{A}@6a &N & $H_{169}$ \\ \cline{2-10}
			& 170 & $\Gamma_h$  & $\{C_{3z}^+ \vert 00\tfrac{2}{3}\},\ \{C_{2z} \vert 00\tfrac{1}{2}\}$ & $k_z$=$\pi$ & C-1 WP &$\mathit{\Gamma}A$,${\mathit{LM}}$,$KH$& \textit{A}@6a &N & $H_{170}$ \\ \cline{2-10}
			& 173 & $\Gamma_h$  & $\{C_{3z}^+ \vert 000\},\ \{C_{2z} \vert 00\tfrac{1}{2}\}$ & $k_z$=$\pi$ & C-1 WP &$\mathit{\Gamma}A$,${\mathit{LM}}$,$KH$& $\textit{A}_1$@2a &N & $H_{173}^{LM}$ \\ \cline{2-10}
			& 178 & $\Gamma_h$   & $\{C_{3z}^+ \vert 00\tfrac{1}{3}\},\ \{C_{2z}\vert 00\tfrac{1}{2}\},\ \{C_{2[110]} \vert 00\tfrac{1}{3}\}$ & $k_z$=$\pi$ & C-1 WP &$\mathit{\Gamma}A$,$ML$,$KH$,$MK$,$\mathit{\Gamma}K$,${\mathit{\Gamma}M}$& \textit{A}@6a &N & $H_{178}$ \\ \cline{2-10}
			& 179 & $\Gamma_h$   & $\{C_{3z}^+ \vert 00\tfrac{2}{3}\},\ \{C_{2z}\vert 00\tfrac{1}{2}\},\ \{C_{2[110]} \vert 00\tfrac{2}{3}\}$ & $k_z$=$\pi$ & C-1 WP &$\mathit{\Gamma}A$,$ML$,$KH$,$MK$,$\mathit{\Gamma}K$,${\mathit{\Gamma}M}$& \textit{A}@6a &N & $H_{179}$ \\ \cline{2-10}
			& 182 & $\Gamma_h$   & $\{C_{3z}^+ \vert 000\},\ \{C_{2z}\vert 00\tfrac{1}{2}\},\ \{C_{2[110]} \vert 000\}$ & $k_z$=$\pi$ & C-1 WP &${\mathit{\Gamma}A}$,$ML$,$KH$,$MK$,$\mathit{\Gamma}K$,${\mathit{\Gamma}M}$& $\textit{A}_2$@2a &N & $H_{182}^{\Gamma M}$ \\ \cline{2-10}
			& 198 & $\Gamma_c$   & $\{C_{2z} \vert \tfrac{1}{2}0\tfrac{1}{2}\},\ \{C_{2y}\vert 0\tfrac{1}{2}\tfrac{1}{2}\},\ \{C_{3[111]}^+ \vert 000\}$ & $k_x$=$\pi$,$k_y$=$\pi$,$k_z$=$\pi$ & C-1 WP &${\mathit{\Gamma}X}$,$\mathit{\Gamma}R$& $\textit{A}_1$@4a &N & $H_{198}$ \\ \cline{2-10}
			& 212 & $\Gamma_c$   & $\{C_{2z} \vert \tfrac{1}{2}0\tfrac{1}{2}\},\ \{C_{2y} \vert 0\tfrac{1}{2}\tfrac{1}{2}\},\ \{C_{3[111]}^+ \vert 000\}$ & $k_x$=$\pi$,$k_y$=$\pi$,$k_z$=$\pi$ & C-1 WP &$\mathit{\Gamma}X$,$\mathit{\Gamma}M$,${\mathit{\Gamma}R}$& $\textit{A}_1$@4a &N & $H_{212}$ \\
			&    &             & $\{C_{2[110]} \vert \tfrac{1}{4}\tfrac{3}{4}\tfrac{3}{4}\}$ &  & & & & & \\ \cline{2-10}
			& 213 & $\Gamma_c$   & $\{C_{2z} \vert \tfrac{1}{2}0\tfrac{1}{2}\},\ \{C_{2y} \vert 0\tfrac{1}{2}\tfrac{1}{2}\},\ \{C_{3[111]}^+ \vert 000\}$  & $k_x$=$\pi$,$k_y$=$\pi$,$k_z$=$\pi$ & C-1 WP &$\mathit{\Gamma}X$,$\mathit{\Gamma}M$,${\mathit{\Gamma}R}$& $\textit{A}_1$@4a &N & $H_{213}$ \\
			&    &             & $\{C_{2[110]} \vert \tfrac{3}{4}\tfrac{1}{4}\tfrac{1}{4}\}$ &  & & & & & \\
			\hline\hline
		\end{tabular}%
	}
	\label{tabs1}
\end{table}

For the two-dimensional matrices, we define
\begin{align*}
	\sigma_0&=\begin{pmatrix}1&0\\0&1\end{pmatrix},
	&\sigma_x&=\begin{pmatrix}0&1\\1&0\end{pmatrix},\\
	\sigma_y&=\begin{pmatrix}0&-\mathrm i\\\mathrm i&0\end{pmatrix},
	&\sigma_z&=\begin{pmatrix}1&0\\0&-1\end{pmatrix}.
\end{align*}

For the three-dimensional matrices, we define
\begin{align*}
	\Lambda_0&=\sqrt{\frac{2}{3}}\begin{pmatrix}1&0&0\\0&1&0\\0&0&1\end{pmatrix},
	&\Lambda_1&=\begin{pmatrix}0&1&0\\1&0&0\\0&0&0\end{pmatrix},
	&\Lambda_2&=\begin{pmatrix}0&-\mathrm i&0\\\mathrm i&0&0\\0&0&0\end{pmatrix},\\
	\Lambda_3&=\begin{pmatrix}1&0&0\\0&-1&0\\0&0&0\end{pmatrix},
	&\Lambda_4&=\begin{pmatrix}0&0&1\\0&0&0\\1&0&0\end{pmatrix},
	&\Lambda_5&=\begin{pmatrix}0&0&-\mathrm i\\0&0&0\\\mathrm i&0&0\end{pmatrix},\\
	\Lambda_6&=\begin{pmatrix}0&0&0\\0&0&1\\0&1&0\end{pmatrix},
	&\Lambda_7&=\begin{pmatrix}0&0&0\\0&0&-\mathrm i\\0&\mathrm i&0\end{pmatrix},
	&\Lambda_8&=\frac{1}{\sqrt3}\begin{pmatrix}1&0&0\\0&1&0\\0&0&-2\end{pmatrix}.
\end{align*}

For the four-dimensional matrices, we define
\begin{equation*}
	\Gamma_{i,j}=\sigma_i\otimes\sigma_j,\;i,j=0,1,2,3,\;
	(\sigma_1,\sigma_2,\sigma_3)=(\sigma_x,\sigma_y,\sigma_z).
\end{equation*}

For the six-dimensional matrices, we define
\begin{equation*}
	\mathcal G_{\mu,A}=\sigma_\mu\otimes\Lambda_A,\;\mu=0,1,2,3,\;
	A=0,1,2,3,4,5,6,7,8,\;I_6=\sqrt{\frac{3}{2}}\mathcal G_{0,0}.
\end{equation*}

For space group No.\ 4 ($P2_1$), according to the relation between
real-space site-symmetry groups and elementary band representations
(EBRs), placing a $|p_x\rangle$ orbital on each of the two sites of the
$2a$ Wyckoff position $\{(x,y,z),(-x,y+\tfrac12,-z)\}$ (with
$x=\tfrac12$, $y=\tfrac13$, and $z=\tfrac34$) corresponds to the EBR
$A@2a$, which yields a two-band lattice model. The matrix representation
of generators can be expressed as
\begin{align}
	\mathrowstrut D\!\left(\{C_{2y}|0\tfrac120\}\right)&=-\sigma_x,\\
	\mathrowstrut D(\mathcal T)&=\sigma_0\mathcal K.
\end{align}
The symmetry-allowed Hamiltonian may be written as
\begin{align}
	\mathrowstrut H_4(\mathbf k)={}&
	[\varepsilon+2(t_5+t_6)\cos k_y\cos(k_x-k_z)]\sigma_0\notag\\
	\mathrowstrut &+2\cos\frac{k_y}{2}\Bigg\{
	\Big[\big(t_1+t_2+(t_7+t_8)(2\cos k_y-1)\big)\cos\frac{k_z}{2}\notag\\
	\mathrowstrut &+(t_3+t_4)\cos\left(k_x-\frac{k_z}{2}\right)\Big]\sigma_x\notag\\
	\mathrowstrut &+\Big[\big(t_1-t_2+(t_7-t_8)(2\cos k_y-1)\big)\sin\frac{k_z}{2}\notag\\
	\mathrowstrut &+(t_3-t_4)\sin\left(k_x-\frac{k_z}{2}\right)\Big]\sigma_y\Bigg\}\notag\\
	\mathrowstrut &+2(t_6-t_5)\sin k_y\sin(k_x-k_z)\sigma_z.
\end{align}
Here, $\varepsilon$ is the onsite energy, and $t_i$ ($i=1,2,3,4,5,6,7,8$)
denote hopping parameters. We set $t_1=0.44$, $t_2=0.06$,
$t_3=t_4=0.20$, $t_5=0.04$, $t_6=-0.03$, $t_7=0.14$, and $t_8=0.10$
(with $\varepsilon=0$). In this case, our calculations show that the
nodal surface in the $k_z=\pi$ plane carries a topological charge of $+2$.

For space group No.\ 17 ($P222_1$), according to the relation between
real-space site-symmetry groups and EBRs, placing a $|p_z\rangle$ orbital
on each of the two sites of the $2c$ Wyckoff position
$\{(0,y,\tfrac14),(0,-y,\tfrac34)\}$ (with $y=\tfrac{253}{1000}$)
corresponds to the EBR $A@2c$, which yields a two-band lattice model.
The matrix representation of generators can be expressed as
\begin{align}
	\mathrowstrut D\!\left(\{C_{2y}|00\tfrac12\}\right)&=-\sigma_0,\\
	\mathrowstrut D\!\left(\{C_{2z}|00\tfrac12\}\right)&=\sigma_x,\\
	\mathrowstrut D(\mathcal T)&=\sigma_0\mathcal K.
\end{align}
The symmetry-allowed Hamiltonian may be written as
\begin{align}
	\mathrowstrut H_{17}(\mathbf k)={}&
	\big[\varepsilon+2(t_3+t_4)\cos k_x\cos k_z\big]\sigma_0\notag\\
	\mathrowstrut &+2\left[t_1\cos\frac{k_z}{2}
	+t_2\cos\frac{3k_z}{2}\right]
	\cos\frac{k_y}{2}\sigma_x\notag\\
	\mathrowstrut &+2\left[t_1\cos\frac{k_z}{2}
	-t_2\cos\frac{3k_z}{2}\right]
	\sin\frac{k_y}{2}\sigma_y\notag\\
	\mathrowstrut &+2(t_4-t_3)\sin k_x\sin k_z\sigma_z.
\end{align}
Here, $\varepsilon$ is the onsite energy, and $t_i$ ($i=1,2,3,4$)
denote hopping parameters. We set $t_1=t_2=1$, $t_3=\tfrac12$, and
$t_4=-\tfrac12$ (with $\varepsilon=0$). In this case, our calculations show
that the nodal surface in the $k_z=\pi$ plane carries a topological charge
of $-2$.

For space group No.\ 18 ($P2_12_12$), according to the relation between
real-space site-symmetry groups and EBRs, placing a $|p_z\rangle$ orbital
on each of the two sites of the $2a$ Wyckoff position
$\{(0,0,z),(\tfrac12,\tfrac12,-z)\}$ (with $z=\tfrac34$) corresponds
to the EBR $B@2a$, which yields a two-band lattice model. The matrix
representation of generators can be expressed as
\begin{align}
	\mathrowstrut D\!\left(\{C_{2z}|000\}\right)&=\sigma_0,\\
	\mathrowstrut D\!\left(\{C_{2y}|\tfrac12\tfrac120\}\right)&=-\sigma_x,\\
	\mathrowstrut D(\mathcal T)&=\sigma_0\mathcal K.
\end{align}
The symmetry-allowed Hamiltonian may be written as
\begin{align}
	\mathrowstrut H_{18}(\mathbf k)={}&
	[\varepsilon+2(t_3+t_4)\cos k_x\cos k_y]\sigma_0\notag\\
	\mathrowstrut &+4\cos\frac{k_y}{2}\cos\frac{k_z}{2}
	\left[(t_1+t_2)\cos\frac{k_x}{2}
	+(t_5+t_6)\cos\frac{3k_x}{2}\right]\sigma_x\notag\\
	\mathrowstrut &+4\cos\frac{k_y}{2}\sin\frac{k_z}{2}
	\left[(t_2-t_1)\cos\frac{k_x}{2}
	+(t_6-t_5)\cos\frac{3k_x}{2}\right]\sigma_y\notag\\
	\mathrowstrut &+2(t_4-t_3)\sin k_x\sin k_y\sigma_z.
\end{align}
Here, $\varepsilon$ is the onsite energy, and $t_i$ ($i=1,2,3,4,5,6$)
denote hopping parameters. We set $t_1=t_6=\tfrac18$, $t_3=\tfrac14$,
and $t_4=-\tfrac14$ (with $\varepsilon=0$ and all other $t_i$ set to
zero). In this case, our calculations show that the nodal surfaces in
the $k_x=\pi$ and $k_y=\pi$ planes collectively carry a topological charge of $+2$.

\begin{sloppypar}
	For space group No.\ 19 ($P2_12_12_1$), according to the relation
	between real-space site-symmetry groups and EBRs, placing a
	$|p_z\rangle$ orbital on each of the four sites of the $4a$ Wyckoff
	position $\{(x,y,z),\allowbreak(x+\tfrac12,\tfrac12-y,-z),
	\allowbreak(-x,y+\tfrac12,\tfrac12-z),\allowbreak
	(\tfrac12-x,-y,z+\tfrac12)\}$
	(with $x=\tfrac14$, $y=\tfrac13$, and $z=\tfrac23$) corresponds to the
	EBR $A@4a$, which yields a four-band lattice model. The matrix
	representation of generators can be expressed as
\end{sloppypar}
{\allowdisplaybreaks[4]
	\begin{align}
		\mathrowstrut D\!\left(\{C_{2z}|\tfrac120\tfrac12\}\right)&=\Gamma_{1,1},\\
		\mathrowstrut D\!\left(\{C_{2y}|0\tfrac12\tfrac12\}\right)&=-\Gamma_{1,0},\\
		\mathrowstrut D(\mathcal T)&=\Gamma_{0,0}\mathcal K.
	\end{align}
}
The symmetry-allowed Hamiltonian may be written as
\begin{align}
	\mathrowstrut H_{19}(\mathbf k)={}&\varepsilon
	+2t_1\cos\frac{k_x}{2}
	\left(\cos\frac{k_z}{2}\Gamma_{0,1}
	+\sin\frac{k_z}{2}\Gamma_{3,2}\right)\notag\\
	\mathrowstrut &+2\cos\frac{k_y}{2}
	\left[(t_3+t_4)\cos\frac{k_x}{2}\Gamma_{1,0}
	+(t_3-t_4)\sin\frac{k_x}{2}\Gamma_{2,0}\right]\notag\\
	\mathrowstrut &+2t_2\cos\frac{k_z}{2}
	\left(\cos\frac{k_y}{2}\Gamma_{1,1}
	-\sin\frac{k_y}{2}\Gamma_{1,2}\right).
\end{align}
Here, $\varepsilon$ is the onsite energy, and $t_i$ ($i=1,2,3,4$)
denote hopping parameters. We set $t_1=\tfrac15$ and
$t_2=t_3=\tfrac14$ (with $\varepsilon=0$ and all other $t_i$ set to
zero). In this case, our calculations show that the nodal surfaces in
the $k_x=\pi$, $k_y=\pi$, and $k_z=\pi$ planes collectively carry a topological charge
of $+2$.

For space group No.\ 20 ($C222_1$), according to the relation between
real-space site-symmetry groups and EBRs, placing a $|p_z\rangle$ orbital
on each of the four sites per primitive cell of the $4a$ Wyckoff position
with primitive-cell coordinates
$\{(x,0,0),(0,1-x,0),(0,x,\tfrac12),(1-x,0,\tfrac12)\}$
(with $x=\tfrac{11}{20}$), corresponds to the EBR $A@4a$, which yields a
four-band lattice model. The matrix representation of generators can be
expressed as
\begin{align}
	\mathrowstrut D\!\left(\{C_{2z}|00\tfrac12\}\right)&=\Gamma_{1,1},\\
	\mathrowstrut D\!\left(\{C_{2y}|00\tfrac12\}\right)&=-\Gamma_{1,0},\\
	\mathrowstrut D(\mathcal T)&=\Gamma_{0,0}\mathcal K.
\end{align}
The symmetry-allowed Hamiltonian may be written as
\begin{align}
	\mathrowstrut H_{20}(\mathbf k)={}&\varepsilon+t_1\left(\cos\tfrac{k_x+k_y}{2}\Gamma_{0,1}-\sin\tfrac{k_x+k_y}{2}\Gamma_{0,2}\right)\notag\\
	\mathrowstrut &+2\cos\tfrac{k_z}{2}\Bigl[t_2\left(\cos\tfrac{k_x-k_y}{2}\Gamma_{1,1}+\sin\tfrac{k_x-k_y}{2}\Gamma_{2,1}\right)\notag\\
	\mathrowstrut &\hspace{12mm}+t_5\left(\cos\tfrac{k_x+k_y}{2}\Gamma_{1,1}-\sin\tfrac{k_x+k_y}{2}\Gamma_{1,2}\right)\Bigr]\notag\\
	\mathrowstrut &+(t_3+t_4)\cos\tfrac{k_z}{2}\Gamma_{1,0}+(t_4-t_3)\sin\tfrac{k_z}{2}\Gamma_{2,3}.
\end{align}
Here, $\varepsilon$ is the onsite energy, and $t_i$ ($i=1,2,3,4,5$)
denote hopping parameters. We set $t_1=\tfrac25$, $t_2=t_5=\tfrac7{80}$,
and $t_3=\tfrac12$ (with $\varepsilon=0$ and all other $t_i$ set to zero). In this case, our calculations show that the nodal
surface in the $k_z=\pi$ plane carries a topological charge of $+2$.

\enlargethispage{2\baselineskip}
For space group No.\ 76 ($P4_1$), according to the relation between
real-space site-symmetry groups and EBRs, placing a $|p_z\rangle$ orbital
on each of the four sites of the $4a$ Wyckoff position
$\{(x,y,z),(-x,-y,z+\tfrac12),(-y,x,z+\tfrac14),
(y,-x,z+\tfrac34)\}$ (with $x=\tfrac{11}{40}$, $y=\tfrac3{10}$,
and $z=\tfrac34$) corresponds to the EBR $A@4a$, which yields a
four-band lattice model. The matrix representation of generators can be
expressed as
\begin{align}
	\mathrowstrut D\!\left(\{C_{4z}^{+}|00\tfrac14\}\right)
	&=\tfrac12(\Gamma_{1,0}+\Gamma_{1,1}
	-\mathrm i\Gamma_{2,0}+\mathrm i\Gamma_{2,1}),\\
	\mathrowstrut D\!\left(\{C_{2z}|00\tfrac12\}\right)&=\Gamma_{0,1},\\
	\mathrowstrut D(\mathcal T)&=\Gamma_{0,0}\mathcal K.
\end{align}
The symmetry-allowed Hamiltonian may be written as
\begin{align}
	\mathrowstrut H_{76}(\mathbf k)={}&\varepsilon
	+2t_3\cos\frac{k_z}{2}\Gamma_{0,1}\notag\\
	\mathrowstrut &+(t_1+t_2\cos k_x)
	\left(\cos\frac{k_z}{4}\Gamma_{1,0}
	-\sin\frac{k_z}{4}\Gamma_{2,0}\right)\notag\\
	\mathrowstrut &+(t_1+t_2\cos k_y)
	\left(\cos\frac{k_z}{4}\Gamma_{1,1}
	+\sin\frac{k_z}{4}\Gamma_{2,1}\right)\notag\\
	\mathrowstrut &+t_2\sin k_y
	\left(\cos\frac{k_z}{4}\Gamma_{1,2}
	+\sin\frac{k_z}{4}\Gamma_{2,2}\right)\notag\\
	\mathrowstrut &+t_2\sin k_x
	\left(\sin\frac{k_z}{4}\Gamma_{1,3}
	+\cos\frac{k_z}{4}\Gamma_{2,3}\right).
\end{align}
Here, $\varepsilon$ is the onsite energy, and $t_i$ ($i=1,2,3$)
denote hopping parameters. We set $t_1=-\tfrac14$, $t_2=\tfrac12$,
and $t_3=-\tfrac14$ (with $\varepsilon=0$). In this case, our
calculations show that the nodal surface in the $k_z=\pi$ plane carries
a topological charge of $+4$. We then set $t_1=-\tfrac14$,
$t_2=\tfrac12$, and $t_3=\tfrac14$ (with $\varepsilon=0$). In this case,
the nodal surface carries a topological charge of $+2$. Finally, we set
$t_1=1$, $t_2=\tfrac45$, and $t_3=\tfrac12$ (with $\varepsilon=0$).
In this case, the nodal surface carries a topological charge of $-2$.

For space group No.\ 78 ($P4_3$), according to the relation between
real-space site-symmetry groups and EBRs, placing a $|p_z\rangle$ orbital
on each of the four sites of the $4a$ Wyckoff position
$\{(x,y,z),(-x,-y,z+\tfrac12),(-y,x,z+\tfrac34),
(y,-x,z+\tfrac14)\}$ (with $x=\tfrac{11}{40}$, $y=\tfrac3{10}$,
and $z=\tfrac34$) corresponds to the EBR $A@4a$, which yields a
four-band lattice model. The matrix representation of generators can be
expressed as
\begin{align}
	\mathrowstrut D\!\left(\{C_{4z}^{+}|00\tfrac34\}\right)
	&=\tfrac12(\Gamma_{1,0}+\Gamma_{1,1}
	-\mathrm i\Gamma_{2,0}+\mathrm i\Gamma_{2,1}),\\
	\mathrowstrut D\!\left(\{C_{2z}|00\tfrac12\}\right)&=\Gamma_{0,1},\\
	\mathrowstrut D(\mathcal T)&=\Gamma_{0,0}\mathcal K.
\end{align}
The symmetry-allowed Hamiltonian may be written as
\begin{align}
	\mathrowstrut H_{78}(\mathbf k)={}&\varepsilon
	+t_1\cos\frac{k_z}{4}(\Gamma_{1,0}+\Gamma_{1,1})
	+t_1\sin\frac{k_z}{4}(\Gamma_{2,0}-\Gamma_{2,1})\notag\\
	\mathrowstrut &+\cos\frac{k_z}{2}
	[2t_2\cos k_x\cos k_y+t_3(\cos k_x+\cos k_y)]\Gamma_{0,1}\notag\\
	\mathrowstrut &+\cos\frac{k_z}{2}
	[-2t_2\cos k_x\sin k_y+t_3(\sin k_x-\sin k_y)]\Gamma_{0,2}\notag\\
	\mathrowstrut &+\cos\frac{k_z}{2}
	[-2t_2\sin k_x\sin k_y+t_3(\cos k_y-\cos k_x)]\Gamma_{3,1}\notag\\
	\mathrowstrut &-\cos\frac{k_z}{2}
	[2t_2\sin k_x\cos k_y+t_3(\sin k_x+\sin k_y)]\Gamma_{3,2}.
\end{align}
Here, $\varepsilon$ is the onsite energy, and $t_i$ ($i=1,2,3$)
denote hopping parameters. We set $t_1=1$, $t_2=\tfrac15$,
and $t_3=-\tfrac15$ (with $\varepsilon=0$). In this case, our
calculations show that the nodal surface in the $k_z=\pi$ plane carries
a topological charge of $-2$. We then set $t_1=t_2=1$ and $t_3=0$
(with $\varepsilon=0$). In this case, the nodal surface carries a
topological charge of $-2$.

\enlargethispage{0.5\baselineskip}
For space group No.\ 90 ($P42_12$), according to the relation between
real-space site-symmetry groups and EBRs, placing one $|p_x\rangle$ and
one $|p_y\rangle$ orbital on each of the two sites of the $2c$ Wyckoff
position $\{(0,\tfrac12,z),(\tfrac12,0,-z)\}$ (with $z=\tfrac15$)
corresponds to the EBR $^{1}E^{2}E@2c$, which yields
a four-band lattice model. The matrix representation of generators can
be expressed as
{\allowdisplaybreaks[4]
	\begin{align}
		\mathrowstrut D\!\left(\{C_{2z}|000\}\right)&=-\Gamma_{0,0},\\
		\mathrowstrut D\!\left(\{C_{2y}|\tfrac12\tfrac120\}\right)&=-\Gamma_{1,3},\\
		\mathrowstrut D\!\left(\{C_{4z}^{+}|\tfrac12\tfrac120\}\right)&=-\mathrm i\Gamma_{0,2},\\
		\mathrowstrut D(\mathcal T)&=\Gamma_{0,0}\mathcal K.
	\end{align}
}
The symmetry-allowed Hamiltonian may be written as
\begin{align}
	\mathrowstrut H_{90}(\mathbf k)={}&[\varepsilon+t_4(\cos k_x+\cos k_y)]\Gamma_{0,0}
	+t_4(\cos k_x-\cos k_y)\Gamma_{0,3}\notag\\
	\mathrowstrut &-4t_5\sin k_x\sin k_y\Gamma_{0,1}
	-2t_6\sin k_z\Gamma_{0,2}\notag\\
	\mathrowstrut &+2\cos\frac{k_x}{2}\cos\frac{k_y}{2}
	[2t_3\Gamma_{1,0}+(t_1-t_2)\Gamma_{2,2}]\notag\\
	\mathrowstrut &-2(t_1+t_2)\sin\frac{k_x}{2}\sin\frac{k_y}{2}\Gamma_{1,1}.
\end{align}
Here, $\varepsilon$ is the onsite energy, and $t_i$ ($i=1,2,3,4,5,6$)
denote hopping parameters. We set $t_3=t_4=5$ and $t_5=t_6=1$
(with $\varepsilon=0$ and all other $t_i$ set to zero). In this case,
our calculations show that the nodal surfaces in the $k_x=\pi$ and
$k_y=\pi$ planes carry a topological charge of $+2$.

For space group No.\ 90 ($P42_12$), according to the relation between
real-space site-symmetry groups and EBRs, placing a $|p_z\rangle$ orbital
on each of the two sites of the $2b$ Wyckoff position
$\{(\tfrac12,\tfrac12,\tfrac12),(0,0,\tfrac12)\}$ corresponds to the
EBR $B_1@2b$, which yields a two-band lattice model. The matrix
representation of generators can be expressed as
\begin{align}
	\mathrowstrut D\!\left(\{C_{2z}|000\}\right)&=\sigma_0,\\
	\mathrowstrut D\!\left(\{C_{2y}|\tfrac12\tfrac120\}\right)&=-\sigma_x,\\
	\mathrowstrut D\!\left(\{C_{4z}^{+}|\tfrac12\tfrac120\}\right)&=\sigma_x,\\
	\mathrowstrut D(\mathcal T)&=\sigma_0\mathcal K.
\end{align}
The symmetry-allowed Hamiltonian may be written as
\begin{align}
	\mathrowstrut H_{90}^{ZR}(\mathbf k)={}&[\varepsilon+2(t_2+t_3)\cos k_x\cos k_y]\sigma_0
	+2(t_2-t_3)\sin k_x\sin k_y\,\sigma_z\notag\\
	\mathrowstrut &+4\cos\tfrac{k_x}{2}\cos\tfrac{k_y}{2}
	\bigl[t_1+2(\cos k_x+\cos k_y-1)(t_4+(t_5+t_6)\cos k_z)\bigr]\sigma_x\notag\\
	\mathrowstrut &+8(t_5-t_6)\cos\tfrac{k_x}{2}\cos\tfrac{k_y}{2}
	(\cos k_x-\cos k_y)\sin k_z\,\sigma_y.
\end{align}
Here, $\varepsilon$ is the onsite energy, and $t_i$ ($i=1,2,3,4,5,6$)
denote hopping parameters. We set $t_1=2$, $t_2=-1$, $t_3=t_4=1$,
and $t_5=-1$ (with $\varepsilon=0$ and all other $t_i$ set to zero).
In this case, our calculations show that the nodal surfaces in the
$k_x=\pi$ and $k_y=\pi$ planes collectively carry a topological charge of $-4$.

For space group No.\ 91 ($P4_1 22$), according to the relation between
real-space site-symmetry groups and EBRs, placing a $|p_z\rangle$ orbital
on each of the four sites of the $4b$ Wyckoff position
$\{(\tfrac12,y,0),(\tfrac12,-y,\tfrac12),(-y,\tfrac12,\tfrac14),
(y,\tfrac12,\tfrac34)\}$ (with $y=\tfrac6{25}$) corresponds to the EBR
$A@4b$, which yields a four-band lattice model. The matrix representation
of generators can be expressed as
\begin{align}
	\mathrowstrut D\!\left(\{C_{2z}|00\tfrac12\}\right)&=\Gamma_{0,1},\\
	\mathrowstrut D\!\left(\{C_{4z}^{+}|00\tfrac14\}\right)
	&=\tfrac12(\Gamma_{1,0}+\Gamma_{1,1}-\mathrm i\Gamma_{2,0}+\mathrm i\Gamma_{2,1}),\\
	\mathrowstrut D\!\left(\{C_{2y}|000\}\right)
	&=-\tfrac12(\Gamma_{0,0}+\Gamma_{3,0}+\Gamma_{0,1}-\Gamma_{3,1}),\\
	\mathrowstrut D(\mathcal T)&=\Gamma_{0,0}\mathcal K.
\end{align}
The symmetry-allowed Hamiltonian may be written as
\begin{align}
	\mathrowstrut H_{91}(\mathbf k)={}&\varepsilon+2t_2\cos\frac{k_z}{2}\Gamma_{0,1}\notag\\
	\mathrowstrut &+t_1\cos\frac{k_z}{4}\Bigg[
	\cos\frac{k_x+k_y}{2}\Gamma_{1,0}
	+\cos\frac{k_y-k_x}{2}\Gamma_{1,1}\notag\\
	\mathrowstrut &-\sin\frac{k_y-k_x}{2}\Gamma_{1,2}
	-\sin\frac{k_x+k_y}{2}\Gamma_{2,3}\Bigg]\notag\\
	\mathrowstrut &+t_1\sin\frac{k_z}{4}\Bigg[
	-\cos\frac{k_x+k_y}{2}\Gamma_{2,0}
	+\cos\frac{k_y-k_x}{2}\Gamma_{2,1}\notag\\
	\mathrowstrut &-\sin\frac{k_y-k_x}{2}\Gamma_{2,2}
	-\sin\frac{k_x+k_y}{2}\Gamma_{1,3}\Bigg].
\end{align}
Here, $\varepsilon$ is the onsite energy, and $t_i$ ($i=1,2$) denote
hopping parameters. We set $t_1=1$ and $t_2=\tfrac25$ (with
$\varepsilon=0$). In this case, our calculations show that the nodal
surface in the $k_z=\pi$ plane carries a topological charge of $-2$.
We then set $t_1=t_2=1$ (with $\varepsilon=0$). In this case, the
nodal surface carries a topological charge of $-2$. Finally, we set
$t_1=1$ and $t_2=-\tfrac34$ (with $\varepsilon=0$). In this case,
the nodal surface carries a topological charge of $-2$.

For space group No.\ 92 ($P4_1 2_1 2$), according to the relation
between real-space site-symmetry groups and EBRs, placing a
$|p_z\rangle$ orbital on each of the four sites of the $4a$ Wyckoff
position $\{(x,x,0),(-x,-x,\tfrac12),(\tfrac12-x,\tfrac12+x,\tfrac14),
(\tfrac12+x,\tfrac12-x,\tfrac34)\}$ (with $x=\tfrac14$) corresponds
to the EBR $A@4a$, which yields a four-band lattice model. The matrix
representation of generators can be expressed as
\begin{align}
	\mathrowstrut D\!\left(\{C_{2z}|00\tfrac12\}\right)&=\Gamma_{1,1},\\
	\mathrowstrut D\!\left(\{C_{4z}^{+}|\tfrac12\tfrac12\tfrac14\}\right)
	&=\tfrac12(\Gamma_{0,1}+\Gamma_{1,0}-\mathrm i\Gamma_{2,3}+\mathrm i\Gamma_{3,2}),\\
	\mathrowstrut D\!\left(\{C_{2y}|\tfrac12\tfrac12\tfrac14\}\right)&=-\Gamma_{1,0},\\
	\mathrowstrut D(\mathcal T)&=\Gamma_{0,0}\mathcal K.
\end{align}
The symmetry-allowed Hamiltonian may be written as
\begin{align}
	\mathrowstrut H_{92}(\mathbf k)={}&\varepsilon
	+2t_1\cos\frac{k_z}{4}
	\left(\cos\frac{k_x}{2}\Gamma_{0,1}+\cos\frac{k_y}{2}\Gamma_{1,0}\right)\notag\\
	\mathrowstrut &+2t_1\sin\frac{k_z}{4}
	\left(\cos\frac{k_x}{2}\Gamma_{3,2}-\cos\frac{k_y}{2}\Gamma_{2,3}\right)\notag\\
	\mathrowstrut &+2t_2\cos\frac{k_z}{2}\Bigg[
	\cos\frac{k_x}{2}\cos\frac{k_y}{2}\Gamma_{1,1}
	-\cos\frac{k_x}{2}\sin\frac{k_y}{2}\Gamma_{1,2}\notag\\
	\mathrowstrut &-\sin\frac{k_x}{2}\cos\frac{k_y}{2}\Gamma_{2,1}
	+\sin\frac{k_x}{2}\sin\frac{k_y}{2}\Gamma_{2,2}\Bigg].
\end{align}
Here, $\varepsilon$ is the onsite energy, and $t_i$ ($i=1,2$) denote
hopping parameters. We set $t_1=1$ and $t_2=\tfrac45$ (with
$\varepsilon=0$). In this case, our calculations show that the nodal
surfaces in the $k_x=\pi$, $k_y=\pi$, and $k_z=\pi$ planes collectively carry a
topological charge of $-2$. We then set $t_1=1$ and $t_2=2$ (with
$\varepsilon=0$). In this case, the nodal surfaces collectively carry a topological
charge of $-2$.

\enlargethispage{\baselineskip}
For space group No.\ 94 ($P4_2 2_1 2$), according to the relation
between real-space site-symmetry groups and EBRs, placing a
$|p_z\rangle$ orbital on each of the two sites of the $2a$ Wyckoff
position $\{(0,0,0),(\tfrac12,\tfrac12,\tfrac12)\}$ corresponds to the
EBR $B_1@2a$, which yields a two-band lattice model. The matrix
representation of generators can be expressed as
\begin{align}
	\mathrowstrut D\!\left(\{C_{2z}|000\}\right)&=I,\\
	\mathrowstrut D\!\left(\{C_{4z}^{+}|\tfrac12\tfrac12\tfrac12\}\right)&=\sigma_x,\\
	\mathrowstrut D\!\left(\{C_{2y}|\tfrac12\tfrac12\tfrac12\}\right)&=-\sigma_x,\\
	\mathrowstrut D(\mathcal T)&=I\mathcal K.
\end{align}
The symmetry-allowed Hamiltonian may be written as
{\allowdisplaybreaks[4]
	\begin{align}
		\mathrowstrut H_{94}^{\Gamma X,Z}(\mathbf k)={}&\Big\{\varepsilon+2[t_2+2t_5\cos k_z](\cos k_x+\cos k_y)\notag\\
		\mathrowstrut &+2t_3\cos k_z+2(t_4+t_6)\cos k_x\cos k_y\Big\}\sigma_0\notag\\
		\mathrowstrut &+8\cos\frac{k_x}{2}\cos\frac{k_y}{2}\Bigg\{\cos\frac{k_z}{2}\Big[t_1\notag\\
		\mathrowstrut &+(t_7+t_8)(\cos k_x+\cos k_y-1)+t_9(2\cos k_z-1)\Big]\sigma_x\notag\\
		\mathrowstrut &+(t_7-t_8)(\cos k_x-\cos k_y)\sin\frac{k_z}{2}\sigma_y\Bigg\}\notag\\
		\mathrowstrut &+2(t_6-t_4)\sin k_x\sin k_y\sigma_z.
	\end{align}
}
Here, $\varepsilon$ is the onsite energy, and $t_i$
($i=1,2,3,4,5,6,7,8,9$) denote hopping parameters. We set
$t_4=t_7=1$ (with $\varepsilon=0$ and all other $t_i$ set to zero).
In this case, our calculations show that the nodal surfaces in the
$k_x=\pi$ and $k_y=\pi$ planes collectively carry a topological charge of $-4$.
We then set $t_1=0.4$, $t_2=0.015$, $t_3=0.03$, $t_4=0.12$,
$t_5=t_8=0$, $t_6=-0.12$, $t_7=0.18$, and $t_9=-0.06$ (with
$\varepsilon=0$). In this case, the nodal surfaces collectively carry a topological
charge of $+2$.

For space group No.\ 94 ($P4_2 2_1 2$), according to the relation
between real-space site-symmetry groups and EBRs, placing one
$|p_x\rangle$ and one $|p_y\rangle$ orbital on each of the two sites of
the $2b$ Wyckoff position $\{(0,0,\tfrac12),
(\tfrac12,\tfrac12,0)\}$ gives two copies of the EBR $B_1@2b$, which
yield a four-band lattice model. The matrix representation of generators can
be expressed as
\begin{align}
	\mathrowstrut D\!\left(\{C_{2z}|000\}\right)&=-\Gamma_{0,0},\\
	\mathrowstrut D\!\left(\{C_{4z}^{+}|\tfrac12\tfrac12\tfrac12\}\right)&=-\mathrm i\Gamma_{1,2},\\
	\mathrowstrut D\!\left(\{C_{2y}|\tfrac12\tfrac12\tfrac12\}\right)&=-\Gamma_{1,3},\\
	\mathrowstrut D(\mathcal T)&=\Gamma_{0,0}\mathcal K.
\end{align}
The symmetry-allowed Hamiltonian may be written as
{\allowdisplaybreaks[4]
	\begin{align}
		\mathrowstrut H_{94}^{\Gamma}(\mathbf k)={}&[\varepsilon+(t_6+t_8)(\cos k_x+\cos k_y)+2t_{11}\cos k_z]\Gamma_{0,0}\notag\\
		\mathrowstrut &+(t_{10}-t_9)\sin k_z\Gamma_{0,2}\notag\\
		\mathrowstrut &+(t_8-t_6)(\cos k_x-\cos k_y)\Gamma_{0,3}\notag\\
		\mathrowstrut &+4\cos\frac{k_x}{2}\cos\frac{k_y}{2}\cos\frac{k_z}{2}(t_2+t_5)\Gamma_{1,0}\notag\\
		\mathrowstrut &-4\sin\frac{k_x}{2}\sin\frac{k_y}{2}\cos\frac{k_z}{2}(t_3+t_4)\Gamma_{1,1}\notag\\
		\mathrowstrut &+4\cos\frac{k_x}{2}\cos\frac{k_y}{2}\sin\frac{k_z}{2}[(t_4-t_3)\Gamma_{1,2}+(t_5-t_2)\Gamma_{2,3}]\notag\\
		\mathrowstrut &+[t_1+2t_7(\cos k_x+\cos k_y)+(t_9+t_{10})\cos k_z]\Gamma_{3,1}.
	\end{align}
}
Here, $\varepsilon$ is the onsite energy, and $t_i$
($i=1,2,3,4,5,6,7,8,9,10,11$) denote hopping parameters. We set
$t_2=t_3=t_6=1$ and $t_8=-1$ (with $\varepsilon=0$ and all other
$t_i$ set to zero). In this case, our calculations show that the nodal
surfaces in the $k_x=\pi$ and $k_y=\pi$ planes collectively carry a topological
charge of $-2$.

For space group No.\ 95 ($P4_3 22$), according to the relation
between real-space site-symmetry groups and EBRs, placing a $|p_z\rangle$ orbital on each of the four sites
of the $4a$ Wyckoff position $\{(0,y,0),\allowbreak (0,-y,\tfrac12),\allowbreak (-y,0,\tfrac34),\allowbreak (y,0,\tfrac14)\}$ (with $y=\tfrac3{10}$)
corresponds to the EBR $A@4a$, which yields a four-band lattice model. The matrix representation of generators can be expressed as
\begin{align}
	\mathrowstrut D\!\left(\{C_{2z}|00\tfrac12\}\right)&=\Gamma_{0,1},\\
	\mathrowstrut D\!\left(\{C_{4z}^{+}|00\tfrac34\}\right)&=\tfrac12(\Gamma_{1,0}+\Gamma_{1,1}-\mathrm i\Gamma_{2,0}+\mathrm i\Gamma_{2,1}),\\
	\mathrowstrut D\!\left(\{C_{2y}|000\}\right)&=-\tfrac12(\Gamma_{0,0}+\Gamma_{3,0}+\Gamma_{0,1}-\Gamma_{3,1}),\\
	\mathrowstrut D(\mathcal T)&=\Gamma_{0,0}\mathcal K.
\end{align}
The symmetry-allowed Hamiltonian may be written as
\begin{align}
	\mathrowstrut H_{95}(\mathbf k)={}&\varepsilon+2t_2\cos\frac{k_z}{2}\Gamma_{0,1}\notag\\
	\mathrowstrut &+t_1\cos\frac{k_z}{4}[\cos\frac{k_x+k_y}{2}\Gamma_{1,0}+\cos\frac{k_y-k_x}{2}\Gamma_{1,1} +\sin\frac{k_y-k_x}{2}\Gamma_{1,2}+\sin\frac{k_x+k_y}{2}\Gamma_{2,3}]\notag\\
	\mathrowstrut &+t_1\sin\frac{k_z}{4}[\cos\frac{k_x+k_y}{2}\Gamma_{2,0}-\cos\frac{k_y-k_x}{2}\Gamma_{2,1} -\sin\frac{k_y-k_x}{2}\Gamma_{2,2}-\sin\frac{k_x+k_y}{2}\Gamma_{1,3}].
\end{align}
Here, $\varepsilon$ is the onsite energy, and $t_i$ ($i=1,2$) denote hopping parameters. We set $t_1=1$ and $t_2=\tfrac25$ (with $\varepsilon=0$). In this case, our calculations show that the nodal surface in the $k_z=\pi$ plane carries a topological charge of $+2$. We then set $t_1=t_2=1$ (with $\varepsilon=0$). In this case, the nodal surface carries a topological charge of $+2$. Finally, we set $t_1=1$ and $t_2=-\tfrac34$ (with $\varepsilon=0$). In this case, the nodal surface carries a topological charge of $+2$.

For space group No.\ 96 ($P4_3 2_1 2$), according to the relation
between real-space site-symmetry groups and EBRs, placing a $|p_z\rangle$ orbital on each of the four sites
of the $4a$ Wyckoff position $\{(x,x,0),\allowbreak (-x,-x,\tfrac12),\allowbreak (-x+\tfrac12,x+\tfrac12,\tfrac34),\allowbreak (x+\tfrac12,-x+\tfrac12,\tfrac14)\}$ (with $x=\tfrac14$)
corresponds to the EBR $A@4a$, which yields a four-band lattice model. The matrix representation of generators can be expressed as
\begin{align}
	\mathrowstrut D\!\left(\{C_{2z}|00\tfrac12\}\right)&=\Gamma_{1,1},\\
	\mathrowstrut D\!\left(\{C_{4z}^{+}|\tfrac12\tfrac12\tfrac34\}\right)&=\tfrac12(\Gamma_{0,1}+\Gamma_{1,0}-\mathrm i\Gamma_{2,3}+\mathrm i\Gamma_{3,2}),\\
	\mathrowstrut D\!\left(\{C_{2y}|\tfrac12\tfrac12\tfrac34\}\right)&=-\Gamma_{1,0},\\
	\mathrowstrut D(\mathcal T)&=\Gamma_{0,0}\mathcal K.
\end{align}
The symmetry-allowed Hamiltonian may be written as
{\allowdisplaybreaks[4]
	\begin{align}
		\mathrowstrut H_{96}(\mathbf k)={}&[\varepsilon+2t_5(\cos k_x+\cos k_y)+2t_9\cos k_z]\Gamma_{0,0}\notag\\
		\mathrowstrut &+2\cos\frac{k_x}{2}\{\cos\frac{k_z}{4}[t_1+(t_7+t_8)\cos k_y]+t_6\cos\frac{3k_z}{4}\}\Gamma_{0,1}\notag\\
		\mathrowstrut &+2\cos\frac{k_y}{2}\{\cos\frac{k_z}{4}[t_1+(t_7+t_8)\cos k_x]+t_6\cos\frac{3k_z}{4}\}\Gamma_{1,0}\notag\\
		\mathrowstrut &+2\cos\frac{k_y}{2}\{\sin\frac{k_z}{4}[t_1+(t_7+t_8)\cos k_x]-t_6\sin\frac{3k_z}{4}\}\Gamma_{2,3}\notag\\
		\mathrowstrut &-2\cos\frac{k_x}{2}\{\sin\frac{k_z}{4}[t_1+(t_7+t_8)\cos k_y]-t_6\sin\frac{3k_z}{4}\}\Gamma_{3,2}\notag\\
		\mathrowstrut &+2(t_7-t_8)\sin k_y\cos\frac{k_x}{2}(\cos\frac{k_z}{4}\Gamma_{0,2}+\sin\frac{k_z}{4}\Gamma_{3,1})\notag\\
		\mathrowstrut &+2(t_7-t_8)\sin k_x\cos\frac{k_y}{2}(\cos\frac{k_z}{4}\Gamma_{2,0}-\sin\frac{k_z}{4}\Gamma_{1,3})\notag\\
		\mathrowstrut &+2(t_2+t_3+2t_4)\cos\frac{k_z}{2}\cos\frac{k_x}{2}\cos\frac{k_y}{2}\Gamma_{1,1}\notag\\
		\mathrowstrut &+2(t_3-t_2)\cos\frac{k_z}{2}(\cos\frac{k_x}{2}\sin\frac{k_y}{2}\Gamma_{1,2}+\sin\frac{k_x}{2}\cos\frac{k_y}{2}\Gamma_{2,1})\notag\\
		\mathrowstrut &+2(t_2+t_3-2t_4)\cos\frac{k_z}{2}\sin\frac{k_x}{2}\sin\frac{k_y}{2}\Gamma_{2,2}.
	\end{align}
}
Here, $\varepsilon$ is the onsite energy, and $t_i$ ($i=1,2,3,4,5,6,7,8,9$) denote hopping parameters. We set $t_1=1$, $t_2=t_3=t_7=-1$, and $t_8=-\tfrac12$ (with $\varepsilon=0$ and all other $t_i$ set to zero). In this case, our calculations show that the nodal surfaces in the $k_x=\pi$, $k_y=\pi$, and $k_z=\pi$ planes collectively carry a topological charge of $+4$. We then set $t_1=-0.15$, $t_2=t_3=t_4=t_5=0.05$, $t_7=0.02$, $t_8=-0.04$, and $t_9=0.14$ (with $\varepsilon=0.55$ and all other $t_i$ set to zero). In this case, the nodal surfaces carry a topological charge of $+2$.

For space group No.\ 169 ($P6_1$), according to the relation
between real-space site-symmetry groups and EBRs, placing a $|p_z\rangle$ orbital on each of the six sites
of the $6a$ Wyckoff position $\{(x,y,z),\allowbreak (-y,x-y,z+\tfrac13),\allowbreak (-x+y,-x,z+\tfrac23),\allowbreak (-x,-y,z+\tfrac12),\allowbreak (y,-x+y,z+\tfrac56),\allowbreak (x-y,x,z+\tfrac16)\}$ (with $x=\tfrac{11}{40}$, $y=\tfrac3{10}$, and $z=\tfrac34$)
corresponds to the EBR $A@6a$, which yields a six-band lattice model. The matrix representation of generators can be expressed as
\begin{align}
	\mathrowstrut D\!\left(\{C_{3z}^{+}|00\tfrac{1}{3}\}\right)&=\tfrac12(\mathcal G_{0,4}-\mathrm i\mathcal G_{0,5}\notag\\
	\mathrowstrut & +\mathcal G_{1,1}+\mathrm i\mathcal G_{1,2}+\mathcal G_{1,6}+\mathrm i\mathcal G_{1,7}),\\
	\mathrowstrut D\!\left(\{C_{2z}|00\tfrac12\}\right)&=\tfrac{\sqrt6}{2}\mathcal G_{1,0},\\
	\mathrowstrut D(\mathcal T)&=I_6\mathcal K.
\end{align}
The symmetry-allowed Hamiltonian may be written as
{\allowdisplaybreaks[4]
	\begin{align}
		\mathrowstrut H_{169}(\mathbf k)={}&\varepsilon+[t_1+t_3\cos(k_x)+t_7\cos(k_x+k_y)](\cos(k_z/6)\mathcal G_{0,1}-\sin(k_z/6)\mathcal G_{0,2})\notag\\
		\mathrowstrut &-[t_3\sin(k_x)+t_7\sin(k_x+k_y)](\sin(k_z/6)\mathcal G_{3,1}+\cos(k_z/6)\mathcal G_{3,2})\notag\\
		\mathrowstrut &+[t_1+t_3\cos(k_x+k_y)+t_7\cos(k_y)](\cos(k_z/6)\mathcal G_{0,6}-\sin(k_z/6)\mathcal G_{0,7})\notag\\
		\mathrowstrut &-[t_3\sin(k_x+k_y)+t_7\sin(k_y)](\sin(k_z/6)\mathcal G_{3,6}+\cos(k_z/6)\mathcal G_{3,7})\notag\\
		\mathrowstrut &+[t_1+t_3\cos(k_y)+t_7\cos(-k_x)](\cos(k_z/6)\mathcal G_{1,4}+\sin(k_z/6)\mathcal G_{1,5})\notag\\
		\mathrowstrut &-[t_3\sin(k_y)+t_7\sin(-k_x)](\cos(k_z/6)\mathcal G_{2,4}+\sin(k_z/6)\mathcal G_{2,5})\notag\\
		\mathrowstrut &+[t_2+t_5\cos(k_x)+t_4\cos(k_x+k_y)](\cos(k_z/3)\mathcal G_{0,4}-\sin(k_z/3)\mathcal G_{0,5})\notag\\
		\mathrowstrut &-[t_5\sin(k_x)+t_4\sin(k_x+k_y)](\sin(k_z/3)\mathcal G_{3,4}+\cos(k_z/3)\mathcal G_{3,5})\notag\\
		\mathrowstrut &+[t_2+t_5\cos(k_x+k_y)+t_4\cos(k_y)](\cos(k_z/3)\mathcal G_{1,1}+\sin(k_z/3)\mathcal G_{1,2})\notag\\
		\mathrowstrut &-[t_5\sin(k_x+k_y)+t_4\sin(k_y)](\cos(k_z/3)\mathcal G_{2,1}+\sin(k_z/3)\mathcal G_{2,2})\notag\\
		\mathrowstrut &+[t_2+t_5\cos(k_y)+t_4\cos(-k_x)](\cos(k_z/3)\mathcal G_{1,6}+\sin(k_z/3)\mathcal G_{1,7})\notag\\
		\mathrowstrut &-[t_5\sin(k_y)+t_4\sin(-k_x)](\cos(k_z/3)\mathcal G_{2,6}+\sin(k_z/3)\mathcal G_{2,7})\notag\\
		\mathrowstrut &+\frac{2t_6}{\sqrt6}\cos(k_z/2)[\cos(k_x+k_y)+\cos(k_y)+\cos(-k_x)]\mathcal G_{1,0}\notag\\
		\mathrowstrut &+t_6\cos(k_z/2)[\cos(k_x+k_y)-\cos(k_y)]\mathcal G_{1,3}\notag\\
		\mathrowstrut &+\frac{t_6}{\sqrt3}\cos(k_z/2)[\cos(k_x+k_y)+\cos(k_y)-2\cos(-k_x)]\mathcal G_{1,8}\notag\\
		\mathrowstrut &-\frac{2t_6}{\sqrt6}\cos(k_z/2)[\sin(k_x+k_y)+\sin(k_y)+\sin(-k_x)]\mathcal G_{2,0}\notag\\
		\mathrowstrut &-t_6\cos(k_z/2)[\sin(k_x+k_y)-\sin(k_y)]\mathcal G_{2,3}\notag\\
		\mathrowstrut &-\frac{t_6}{\sqrt3}\cos(k_z/2)[\sin(k_x+k_y)+\sin(k_y)-2\sin(-k_x)]\mathcal G_{2,8}.
	\end{align}
}
Here, $\varepsilon$ is the onsite energy, and $t_i$ ($i=1,2,3,4,5,6,7$) denote hopping parameters. We set $t_1=1$, $t_2=-2$, $t_3=\tfrac12$, $t_4=t_5=-1$, and $t_6=2$ (with $\varepsilon=0$ and all other $t_i$ set to zero). In this case, our calculations show that the nodal surface in the $k_z=\pi$ plane carries a topological charge of $-4$. We then set $t_1=t_3=1$, $t_2=t_5=-\tfrac12$, $t_6=-2$, and $t_7=\tfrac12$ (with $\varepsilon=0$ and all other $t_i$ set to zero). In this case, the nodal surface carries a topological charge of $-2$. Finally, we set $t_1=\tfrac12$ and $t_3=t_4=-1$ (with $\varepsilon=0$ and all other $t_i$ set to zero). In this case, the nodal surface carries a topological charge of $+2$.

For space group No.\ 170 ($P6_5$), according to the relation
between real-space site-symmetry groups and EBRs, placing a $|p_z\rangle$ orbital on each of the six sites
of the $6a$ Wyckoff position $\{(x,y,z),\allowbreak (-y,x-y,z+\tfrac23),\allowbreak (-x+y,-x,z+\tfrac13),\allowbreak (-x,-y,z+\tfrac12),\allowbreak (y,-x+y,z+\tfrac16),\allowbreak (x-y,x,z+\tfrac56)\}$ (with $x=\tfrac{11}{40}$, $y=\tfrac3{10}$, and $z=\tfrac34$)
corresponds to the EBR $A@6a$, which yields a six-band lattice model. The matrix representation of generators can be expressed as
\begin{align}
	\mathrowstrut D\!\left(\{C_{3z}^{+}|00\tfrac{2}{3}\}\right)&=\tfrac12(\mathcal G_{0,4}-\mathrm i\mathcal G_{0,5}\notag\\
	\mathrowstrut & +\mathcal G_{1,1}+\mathrm i\mathcal G_{1,2}+\mathcal G_{1,6}+\mathrm i\mathcal G_{1,7}),\\
	\mathrowstrut D\!\left(\{C_{2z}|00\tfrac12\}\right)&=\tfrac{\sqrt6}{2}\mathcal G_{1,0},\\
	\mathrowstrut D(\mathcal T)&=I_6\mathcal K.
\end{align}
The symmetry-allowed Hamiltonian may be written as
{\allowdisplaybreaks[4]
	\begin{align}
		\mathrowstrut H_{170}(\mathbf k)={}&\varepsilon+[t_1+t_3\cos(k_x)+t_7\cos(k_x+k_y)](\cos(k_z/6)\mathcal G_{0,1}+\sin(k_z/6)\mathcal G_{0,2})\notag\\
		\mathrowstrut &+[t_3\sin(k_x)+t_7\sin(k_x+k_y)](\sin(k_z/6)\mathcal G_{3,1}-\cos(k_z/6)\mathcal G_{3,2})\notag\\
		\mathrowstrut &+[t_1+t_3\cos(k_x+k_y)+t_7\cos(k_y)](\cos(k_z/6)\mathcal G_{0,6}+\sin(k_z/6)\mathcal G_{0,7})\notag\\
		\mathrowstrut &+[t_3\sin(k_x+k_y)+t_7\sin(k_y)](\sin(k_z/6)\mathcal G_{3,6}-\cos(k_z/6)\mathcal G_{3,7})\notag\\
		\mathrowstrut &+[t_1+t_3\cos(k_y)+t_7\cos(-k_x)](\cos(k_z/6)\mathcal G_{1,4}-\sin(k_z/6)\mathcal G_{1,5})\notag\\
		\mathrowstrut &-[t_3\sin(k_y)+t_7\sin(-k_x)](\cos(k_z/6)\mathcal G_{2,4}-\sin(k_z/6)\mathcal G_{2,5})\notag\\
		\mathrowstrut &+[t_2+t_5\cos(k_x)+t_4\cos(k_x+k_y)](\cos(k_z/3)\mathcal G_{0,4}+\sin(k_z/3)\mathcal G_{0,5})\notag\\
		\mathrowstrut &+[t_5\sin(k_x)+t_4\sin(k_x+k_y)](\sin(k_z/3)\mathcal G_{3,4}-\cos(k_z/3)\mathcal G_{3,5})\notag\\
		\mathrowstrut &+[t_2+t_5\cos(k_x+k_y)+t_4\cos(k_y)](\cos(k_z/3)\mathcal G_{1,1}-\sin(k_z/3)\mathcal G_{1,2})\notag\\
		\mathrowstrut &-[t_5\sin(k_x+k_y)+t_4\sin(k_y)](\cos(k_z/3)\mathcal G_{2,1}-\sin(k_z/3)\mathcal G_{2,2})\notag\\
		\mathrowstrut &+[t_2+t_5\cos(k_y)+t_4\cos(-k_x)](\cos(k_z/3)\mathcal G_{1,6}-\sin(k_z/3)\mathcal G_{1,7})\notag\\
		\mathrowstrut &-[t_5\sin(k_y)+t_4\sin(-k_x)](\cos(k_z/3)\mathcal G_{2,6}-\sin(k_z/3)\mathcal G_{2,7})\notag\\
		\mathrowstrut &+\frac{2t_6}{\sqrt6}\cos(k_z/2)[\cos(k_x+k_y)+\cos(k_y)+\cos(-k_x)]\mathcal G_{1,0}\notag\\
		\mathrowstrut &+t_6\cos(k_z/2)[\cos(k_x+k_y)-\cos(k_y)]\mathcal G_{1,3}\notag\\
		\mathrowstrut &+\frac{t_6}{\sqrt3}\cos(k_z/2)[\cos(k_x+k_y)+\cos(k_y)-2\cos(-k_x)]\mathcal G_{1,8}\notag\\
		\mathrowstrut &-\frac{2t_6}{\sqrt6}\cos(k_z/2)[\sin(k_x+k_y)+\sin(k_y)+\sin(-k_x)]\mathcal G_{2,0}\notag\\
		\mathrowstrut &-t_6\cos(k_z/2)[\sin(k_x+k_y)-\sin(k_y)]\mathcal G_{2,3}\notag\\
		\mathrowstrut &-\frac{t_6}{\sqrt3}\cos(k_z/2)[\sin(k_x+k_y)+\sin(k_y)-2\sin(-k_x)]\mathcal G_{2,8}.
	\end{align}
}
Here, $\varepsilon$ is the onsite energy, and $t_i$ ($i=1,2,3,4,5,6,7$) denote hopping parameters. We set $t_1=\tfrac12$, $t_2=-\tfrac34$, $t_3=t_7=\tfrac14$, $t_4=-\tfrac12$, $t_5=1$, and $t_6=\tfrac34$ (with $\varepsilon=0$). In this case, our calculations show that the nodal surface in the $k_z=\pi$ plane carries a topological charge of $+6$. We then set $t_1=t_3=1$, $t_2=t_5=-\tfrac12$, $t_6=-2$, and $t_7=\tfrac12$ (with $\varepsilon=0$ and all other $t_i$ set to zero). In this case, the nodal surface carries a topological charge of $+2$. Finally, we set $t_1=\tfrac12$ and $t_3=t_4=-1$ (with $\varepsilon=0$ and all other $t_i$ set to zero). In this case, the nodal surface carries a topological charge of $-2$.

For space group No.\ 173 ($P6_3$), according to the relation
between real-space site-symmetry groups and EBRs, placing a $|p_z\rangle$ orbital on each of the two sites
of the $2a$ Wyckoff position $\{(0,0,z),\allowbreak (0,0,z+\tfrac12)\}$ (with $z=\tfrac{11}{40}$)
corresponds to the EBR $A_1@2a$, which yields a two-band lattice model. The matrix representation of generators can be expressed as
\begin{align}
	\mathrowstrut D\!\left(\{C_{3z}^{+}|000\}\right)&=\sigma_0,\\
	\mathrowstrut D\!\left(\{C_{2z}|00\tfrac12\}\right)&=\sigma_x,\\
	\mathrowstrut D(\mathcal T)&=\sigma_0\mathcal K.
\end{align}
The symmetry-allowed Hamiltonian may be written as
{\allowdisplaybreaks[4]
	\begin{align}
		\mathrowstrut H_{173}^{LM}(\mathbf k)={}&\big\{\varepsilon+2t_4\cos(2k_z)+2t_7[\cos(2k_x)+\cos(2k_y)+\cos(2k_x+2k_y)]\notag\\
		\mathrowstrut &+2(t_5+t_6)\cos k_z[\cos(k_x-k_y)+\cos(2k_x+k_y)+\cos(k_x+2k_y)]\big\}\sigma_0\notag\\
		\mathrowstrut &+2\big[(t_1+t_2)\cos\tfrac{k_z}{2}(\cos k_x+\cos k_y+\cos(k_x+k_y))+t_3\cos\tfrac{3k_z}{2}\big]\sigma_x\notag\\
		\mathrowstrut &+2(t_2-t_1)\cos\tfrac{k_z}{2}[\sin k_x+\sin k_y-\sin(k_x+k_y)]\sigma_y\notag\\
		\mathrowstrut &+2(t_6-t_5)\sin k_z[\sin(k_x-k_y)-\sin(2k_x+k_y)+\sin(k_x+2k_y)]\sigma_z.
	\end{align}
}
Here, $\varepsilon$ is the onsite energy, and $t_i$ ($i=1,2,3,4,5,6,7$) denote hopping parameters. We set $t_1=-\tfrac12$ and $t_3=t_5=\tfrac12$ (with $\varepsilon=0$ and all other $t_i$ set to zero). In this case, our calculations show that the nodal surface in the $k_z=\pi$ plane carries a topological charge of $+6$.

\enlargethispage{2\baselineskip}
For space group No.\ 173 ($P6_3$), according to the relation
between real-space site-symmetry groups and EBRs, placing one $|p_x\rangle$ and one $|p_y\rangle$ orbital on each of the two sites
of the $2b$ Wyckoff position $\{(\tfrac13,\tfrac23,z),\allowbreak (\tfrac23,\tfrac13,z+\tfrac12)\}$ (with $z=\tfrac14$)
corresponds to the EBR $^{1}E^{2}E@2b$, which yields a four-band lattice model. The matrix representation of generators can be expressed as
\begin{align}
	\mathrowstrut D\!\left(\{C_{3z}^{+}|000\}\right)&=-\tfrac12 \Gamma_{0,0}-\tfrac{\sqrt3}{2}\mathrm i\Gamma_{0,2},\\
	\mathrowstrut D\!\left(\{C_{2z}|00\tfrac12\}\right)&=-\Gamma_{1,0},\\
	\mathrowstrut D(\mathcal T)&=\Gamma_{0,0} \mathcal K.
\end{align}
The symmetry-allowed Hamiltonian may be written as
{\allowdisplaybreaks[4]
	\begin{align}
		\mathrowstrut H_{173}^{\Gamma}(\mathbf k)={}&\big[\varepsilon+(r_3+r_6)(\cos k_x+\cos k_y+\cos(k_x+k_y))\big]\Gamma_{0,0}\notag\\
		\mathrowstrut &+(t_1+t_4)\cos\frac{k_z}{2}\big[(\cos\frac{2k_x+k_y}{3}+\cos\frac{k_x-k_y}{3}+\cos\frac{k_x+2k_y}{3})\Gamma_{1,0} \notag\\
		\mathrowstrut &+(\sin\frac{2k_x+k_y}{3}-\sin\frac{k_x-k_y}{3}-\sin\frac{k_x+2k_y}{3})\Gamma_{2,0}\big]\notag\\
		\mathrowstrut &+\frac{t_1-t_4}{2}\cos\frac{k_z}{2}\big[(2\cos\frac{k_x-k_y}{3}-\cos\frac{2k_x+k_y}{3}-\cos\frac{k_x+2k_y}{3})\Gamma_{1,3} \notag\\
		\mathrowstrut &-(2\sin\frac{k_x-k_y}{3}+\sin\frac{2k_x+k_y}{3}-\sin\frac{k_x+2k_y}{3})\Gamma_{2,3} +\sqrt3(\cos\frac{2k_x+k_y}{3}\notag\\
		\mathrowstrut &-\cos\frac{k_x+2k_y}{3})\Gamma_{1,1} +\sqrt3(\sin\frac{2k_x+k_y}{3}+\sin\frac{k_x+2k_y}{3})\Gamma_{2,1}\big]\notag\\
		\mathrowstrut &+\frac12\big[(r_3-r_6)(2\cos(k_x+k_y)-\cos k_x-\cos k_y) +\sqrt3(r_4+r_5)(\cos k_x-\cos k_y)\big]\Gamma_{0,3}\notag\\
		\mathrowstrut &+\frac12\big[\sqrt3(r_6-r_3)(\cos k_x-\cos k_y) +(r_4+r_5)(2\cos(k_x+k_y)-\cos k_x-\cos k_y)\big]\Gamma_{0,1}\notag\\
		\mathrowstrut &-2r_1\sin k_z\Gamma_{0,2}\notag\\
		\mathrowstrut &-(r_4-r_5)[\sin k_x+\sin k_y-\sin(k_x+k_y)]\Gamma_{3,2}.
	\end{align}
}
Here, $\varepsilon$ is the onsite energy, and $t_i$ ($i=1,2,3,4,5$) and $r_i$ ($i=1,2,3,4,5,6$) denote hopping parameters. We set $t_1=t_4=-\tfrac16$, $r_1=-\tfrac12$, $r_3=-\tfrac14$, $r_4=\tfrac{\sqrt3}{4}-\tfrac16$, $r_5=\tfrac{\sqrt3}{4}+\tfrac16$, and $r_6=\tfrac14$ (with $\varepsilon=0$ and all other $t_i$ and $r_i$ set to zero). In this case, our calculations show that the nodal surface in the $k_z=\pi$ plane carries a topological charge of $-2$.

For space group No.\ 173 ($P6_3$), according to the relation
between real-space site-symmetry groups and EBRs, placing a $|p_z\rangle$ orbital on each of the two sites
of the $2b$ Wyckoff position $\{(\tfrac13,\tfrac23,z),\allowbreak (\tfrac23,\tfrac13,z+\tfrac12)\}$ (with $z=\tfrac14$)
corresponds to the EBR $A_1@2b$, which yields a two-band lattice model. The matrix representation of generators can be expressed as
\begin{align}
	\mathrowstrut D\!\left(\{C_{3z}^{+}|000\}\right)&=\sigma_0,\\
	\mathrowstrut D\!\left(\{C_{2z}|00\tfrac12\}\right)&=\sigma_x,\\
	\mathrowstrut D(\mathcal T)&=\sigma_0\mathcal K.
\end{align}
The symmetry-allowed Hamiltonian may be written as
\begin{align}
	\mathrowstrut H_{173}^{K}(\mathbf k)={}&\{\varepsilon+2(t_2+t_3)[\cos k_x+\cos k_y+\cos(k_x+k_y)]\cos k_z\}\sigma_0\notag\\
	\mathrowstrut &+2t_1\cos\frac{k_z}{2}\Big\{[\cos\frac{2k_x+k_y}{3}+\cos\frac{k_x-k_y}{3}+\cos\frac{k_x+2k_y}{3}]\sigma_x +[\sin\frac{2k_x+k_y}{3}\notag\\
	\mathrowstrut &-\sin\frac{k_x-k_y}{3}-\sin\frac{k_x+2k_y}{3}]\sigma_y\Big\}\notag\\
	\mathrowstrut &+2(t_3-t_2)\sin k_z[\sin k_x+\sin k_y-\sin(k_x+k_y)]\sigma_z.
\end{align}
Here, $\varepsilon$ is the onsite energy, and $t_i$ ($i=1,2,3$) denote hopping parameters. We set $t_1=0.29$, $t_2=-0.15$, and $t_3=0.14$ (with $\varepsilon=0$). In this case, our calculations show that the nodal surface in the $k_z=\pi$ plane carries a topological charge of $+2$.

For space group No.\ 178 ($P6_1 22$), according to the relation
between real-space site-symmetry groups and EBRs, placing a $|p_z\rangle$ orbital on each of the six sites
of the $6a$ Wyckoff position $\{(x,0,0),\allowbreak (0,x,\tfrac13),\allowbreak (-x,-x,\tfrac23),\allowbreak (-x,0,\tfrac12),\allowbreak (0,-x,\tfrac56),\allowbreak (x,x,\tfrac16)\}$ (with $x=\tfrac{11}{40}$)
corresponds to the EBR $A@6a$, which yields a six-band lattice model. The matrix representation of generators can be expressed as
\begin{align}
	\mathrowstrut D\!\left(\{C_{3z}^{+}|00\tfrac13\}\right)&=\tfrac12(\mathcal G_{0,4}-\mathrm i\mathcal G_{0,5}\notag\\
	\mathrowstrut &+\mathcal G_{1,1}+\mathrm i\mathcal G_{1,2}+\mathcal G_{1,6}+\mathrm i\mathcal G_{1,7}),\\
	\mathrowstrut D\!\left(\{C_{2z}|00\tfrac12\}\right)&=\tfrac{\sqrt6}{2}\mathcal G_{1,0},\\
	\mathrowstrut D\!\left(\{C_{2[110]}|00\tfrac13\}\right)&=-\tfrac13 I_6+\tfrac12\mathcal G_{0,3}-\mathcal G_{0,4}-\tfrac{\sqrt3}{6}\mathcal G_{0,8},\\
	\mathrowstrut D(\mathcal T)&=I_6\mathcal K.
\end{align}
The symmetry-allowed Hamiltonian may be written as
{\allowdisplaybreaks[4]
	\begin{align}
		\mathrowstrut H_{178}(\mathbf k)={}&[\varepsilon+\frac23(2t_8+t_9)(\cos k_x+\cos k_y+\cos(k_x+k_y))]I_6\notag\\
		\mathrowstrut &+[t_{1} + t_{3} \cos{(k_y )} + t_{7} (\cos{(k_x )} + \cos{(k_x + k_y )})](\mathcal G_{0,1} \cos{(k_z/6 )} - \mathcal G_{0,2} \sin{(k_z/6 )})\notag\\
		\mathrowstrut &+[- t_{3} \sin{(k_y )} + t_{7} (\sin{(k_x )} - \sin{(k_x + k_y )})](- \mathcal G_{3,1} \sin{(k_z/6 )} - \mathcal G_{3,2} \cos{(k_z/6 )})\notag\\
		\mathrowstrut &+[t_{1} + t_{3} \cos{(k_x )} + t_{7} (\cos{(k_y )} + \cos{(k_x + k_y )})](\mathcal G_{0,6} \cos{(k_z/6 )} - \mathcal G_{0,7} \sin{(k_z/6 )})\notag\\
		\mathrowstrut &+[t_{3} \sin{(k_x )} + t_{7} (- \sin{(k_y )} + \sin{(k_x + k_y )})](- \mathcal G_{3,6} \sin{(k_z/6 )} - \mathcal G_{3,7} \cos{(k_z/6 )})\notag\\
		\mathrowstrut &+[t_{1} + t_{3} \cos{(k_x + k_y )} + t_{7} (\cos{(k_x )} + \cos{(k_y )})](\mathcal G_{1,4} \cos{(k_z/6 )} + \mathcal G_{1,5} \sin{(k_z/6 )})\notag\\
		\mathrowstrut &+[t_{3} \sin{(k_x + k_y )} + t_{7} (\sin{(k_x )} + \sin{(k_y )})](- \mathcal G_{2,4} \cos{(k_z/6 )} - \mathcal G_{2,5} \sin{(k_z/6 )})\notag\\
		\mathrowstrut &+[t_{2} + t_{4} (\cos{(k_x )} + \cos{(k_y )})](\mathcal G_{0,4} \cos{(k_z/3 )} - \mathcal G_{0,5} \sin{(k_z/3 )})\notag\\
		\mathrowstrut &+[t_{4} (\sin{(k_x )} - \sin{(k_y )})](- \mathcal G_{3,4} \sin{(k_z/3 )} - \mathcal G_{3,5} \cos{(k_z/3 )})\notag\\
		\mathrowstrut &+[t_{2} + t_{4} (\cos{(k_x )} + \cos{(k_x + k_y )})](\mathcal G_{1,1} \cos{(k_z/3 )} + \mathcal G_{1,2} \sin{(k_z/3 )})\notag\\
		\mathrowstrut &+[t_{4} (\sin{(k_x )} + \sin{(k_x + k_y )})](- \mathcal G_{2,1} \cos{(k_z/3 )} - \mathcal G_{2,2} \sin{(k_z/3 )})\notag\\
		\mathrowstrut &+[t_{2} + t_{4} (\cos{(k_y )} + \cos{(k_x + k_y )})](\mathcal G_{1,6} \cos{(k_z/3 )} + \mathcal G_{1,7} \sin{(k_z/3 )})\notag\\
		\mathrowstrut &+[t_{4} (\sin{(k_y )} + \sin{(k_x + k_y )})](- \mathcal G_{2,6} \cos{(k_z/3 )} - \mathcal G_{2,7} \sin{(k_z/3 )})\notag\\
		\mathrowstrut &+\frac{\sqrt6}{3}\cos(k_z/2)[3t_6+t_5(\cos k_x+\cos k_y+\cos(k_x+k_y))]\mathcal G_{1,0}\notag\\
		\mathrowstrut &+t_5\cos(k_z/2)[\cos k_x-\cos(k_x+k_y)]\mathcal G_{1,3}\notag\\
		\mathrowstrut &+\frac{t_5}{\sqrt3}\cos(k_z/2)[\cos k_x-2\cos k_y+\cos(k_x+k_y)]\mathcal G_{1,8}\notag\\
		\mathrowstrut &-\frac{\sqrt6}{3}t_5\cos(k_z/2)[\sin k_x+\sin k_y+\sin(k_x+k_y)]\mathcal G_{2,0}\notag\\
		\mathrowstrut &+t_5\cos(k_z/2)[-\sin k_x+\sin(k_x+k_y)]\mathcal G_{2,3}\notag\\
		\mathrowstrut &-\frac{t_5}{\sqrt3}\cos(k_z/2)[\sin k_x-2\sin k_y+\sin(k_x+k_y)]\mathcal G_{2,8}\notag\\
		\mathrowstrut &+(t_8-t_9)[\cos(k_x+k_y)-\cos k_x]\mathcal G_{0,3}\notag\\
		\mathrowstrut &+\frac{t_8-t_9}{\sqrt3}[2\cos k_y-\cos(k_x+k_y)-\cos k_x]\mathcal G_{0,8}.
	\end{align}
}
Here, $\varepsilon$ is the onsite energy, and $t_i$ ($i=1,2,3,4,5,6,7,8,9$) denote hopping parameters. We set $t_1=0.567$, $t_2=-0.302$, $t_3=-0.827$, $t_4=-0.939$, $t_5=0.853$, $t_6=-0.844$, and $t_7=-1$ (with $\varepsilon=0$ and all other $t_i$ set to zero). In this case, our calculations show that the nodal surface in the $k_z=\pi$ plane carries a topological charge of $-6$. We then set $t_1=-1$, $t_2=-0.9968$, $t_3=0.9911$, $t_4=0.8504$, $t_5=0.4887$, $t_6=-0.9895$, $t_7=0.2135$, $t_8=-0.9836$, and $t_9=-0.2651$ (with $\varepsilon=0$). In this case, the nodal surface carries a topological charge of $+2$. Finally, we set $t_1=-1$, $t_2=0.865$, $t_3=-0.743$, $t_4=-0.949$, $t_5=0.912$, $t_6=0.854$, and $t_7=-0.782$ (with $\varepsilon=0$ and all other $t_i$ set to zero). In this case, the nodal surface carries a topological charge of $-2$.

For space group No.\ 179 ($P6_5 22$), according to the relation
between real-space site-symmetry groups and EBRs, placing a $|p_z\rangle$ orbital on each of the six sites
of the $6a$ Wyckoff position $\{(x,0,0),\allowbreak (0,x,\tfrac23),\allowbreak (-x,-x,\tfrac13),\allowbreak (-x,0,\tfrac12),\allowbreak (0,-x,\tfrac16),\allowbreak (x,x,\tfrac56)\}$ (with $x=\tfrac{11}{20}$) corresponds to the EBR $A@6a$,
which yields a six-band lattice model. The matrix representation of generators can be expressed as
\begin{align}
	\mathrowstrut D\!\left(\{C_{3z}^{+}|00\tfrac23\}\right)&=\tfrac12(\mathcal G_{0,4}-\mathrm i\mathcal G_{0,5}\notag\\
	\mathrowstrut &+\mathcal G_{1,1}+\mathrm i\mathcal G_{1,2}+\mathcal G_{1,6}+\mathrm i\mathcal G_{1,7}),\\
	\mathrowstrut D\!\left(\{C_{2z}|00\tfrac12\}\right)&=\tfrac{\sqrt6}{2}\mathcal G_{1,0},\\
	\mathrowstrut D\!\left(\{C_{2[110]}|00\tfrac23\}\right)&=-\tfrac13 I_6+\tfrac12\mathcal G_{0,3}-\mathcal G_{0,4}-\tfrac{\sqrt3}{6}\mathcal G_{0,8},\\
	\mathrowstrut D(\mathcal T)&=I_6\mathcal K.
\end{align}
The symmetry-allowed Hamiltonian may be written as
{\allowdisplaybreaks[4]
	\begin{align}
		\mathrowstrut H_{179}(\mathbf k)={}&\varepsilon+[t_{1} \cos{(k_y )} + t_{2} + t_{5} (\cos{(k_x )} + \cos{(k_x + k_y )})](\mathcal G_{0,1} \cos{(k_z/6 )} + \mathcal G_{0,2} \sin{(k_z/6 )})\notag\\
		\mathrowstrut &+[- t_{1} \sin{(k_y )} + t_{5} (\sin{(k_x )} - \sin{(k_x + k_y )})](\mathcal G_{3,1} \sin{(k_z/6 )} - \mathcal G_{3,2} \cos{(k_z/6 )})\notag\\
		\mathrowstrut &+[t_{1} \cos{(k_x )} + t_{2} + t_{5} (\cos{(k_y )} + \cos{(k_x + k_y )})](\mathcal G_{0,6} \cos{(k_z/6 )} + \mathcal G_{0,7} \sin{(k_z/6 )})\notag\\
		\mathrowstrut &+[t_{1} \sin{(k_x )} + t_{5} (- \sin{(k_y )} + \sin{(k_x + k_y )})](\mathcal G_{3,6} \sin{(k_z/6 )} - \mathcal G_{3,7} \cos{(k_z/6 )})\notag\\
		\mathrowstrut &+[t_{1} \cos{(k_x + k_y )} + t_{2} + t_{5} (\cos{(k_x )} + \cos{(k_y )})](\mathcal G_{1,4} \cos{(k_z/6 )} - \mathcal G_{1,5} \sin{(k_z/6 )})\notag\\
		\mathrowstrut &+[t_{1} \sin{(k_x + k_y )} + t_{5} (\sin{(k_x )} + \sin{(k_y )})](- \mathcal G_{2,4} \cos{(k_z/6 )} + \mathcal G_{2,5} \sin{(k_z/6 )})\notag\\
		\mathrowstrut &+[t_{3} (\cos{(k_x )} + \cos{(k_y )}) + t_{6} \cos{(k_x - k_y )} + t_{7}](\mathcal G_{0,4} \cos{(k_z/3 )} + \mathcal G_{0,5} \sin{(k_z/3 )})\notag\\
		\mathrowstrut &+[t_{3} (\sin{(k_x )} - \sin{(k_y )}) + t_{6} \sin{(k_x - k_y )}](\mathcal G_{3,4} \sin{(k_z/3 )} - \mathcal G_{3,5} \cos{(k_z/3 )})\notag\\
		\mathrowstrut &+[t_{3} (\cos{(k_x )} + \cos{(k_x + k_y )}) + t_{6} \cos{(2 k_x + k_y )} + t_{7}]\notag\\
		\mathrowstrut &\phantom{+}(\mathcal G_{1,1} \cos{(k_z/3 )} - \mathcal G_{1,2} \sin{(k_z/3 )})\notag\\
		\mathrowstrut &+[t_{3} (\sin{(k_x )} + \sin{(k_x + k_y )}) + t_{6} \sin{(2 k_x + k_y )}](- \mathcal G_{2,1} \cos{(k_z/3 )} + \mathcal G_{2,2} \sin{(k_z/3 )})\notag\\
		\mathrowstrut &+[t_{3} (\cos{(k_y )} + \cos{(k_x + k_y )}) + t_{6} \cos{(k_x + 2 k_y )} + t_{7}]\notag\\
		\mathrowstrut &\phantom{+}(\mathcal G_{1,6} \cos{(k_z/3 )} - \mathcal G_{1,7} \sin{(k_z/3 )})\notag\\
		\mathrowstrut &+[t_{3} (\sin{(k_y )} + \sin{(k_x + k_y )}) + t_{6} \sin{(k_x + 2 k_y )}](- \mathcal G_{2,6} \cos{(k_z/3 )} + \mathcal G_{2,7} \sin{(k_z/3 )})\notag\\
		\mathrowstrut &+\frac{\sqrt6}{3}t_4\cos(k_z/2)[\cos k_x+\cos k_y+\cos(k_x+k_y)]\mathcal G_{1,0}\notag\\
		\mathrowstrut &+t_4\cos(k_z/2)[\cos k_x-\cos(k_x+k_y)]\mathcal G_{1,3}\notag\\
		\mathrowstrut &+\frac{t_4}{\sqrt3}\cos(k_z/2)[\cos k_x-2\cos k_y+\cos(k_x+k_y)]\mathcal G_{1,8}\notag\\
		\mathrowstrut &-\frac{\sqrt6}{3}t_4\cos(k_z/2)[\sin k_x+\sin k_y+\sin(k_x+k_y)]\mathcal G_{2,0}\notag\\
		\mathrowstrut &+t_4\cos(k_z/2)[-\sin k_x+\sin(k_x+k_y)]\mathcal G_{2,3}\notag\\
		\mathrowstrut &-\frac{t_4}{\sqrt3}\cos(k_z/2)[\sin k_x-2\sin k_y+\sin(k_x+k_y)]\mathcal G_{2,8}.
	\end{align}
}
Here, $\varepsilon$ is the onsite energy, and $t_i$ ($i=1,2,3,4,5,6,7$) denote hopping parameters. We set $t_1=-0.523$, $t_2=0.7$, $t_3=-0.696$, $t_4=0.66$, $t_5=1$, $t_6=-0.878$, and $t_7=0.699$ (with $\varepsilon=0$). In this case, our calculations show that the nodal surface in the $k_z=\pi$ plane carries a topological charge of $-6$. We then set $t_1=-0.127$, $t_2=-0.915$, $t_3=-0.618$, $t_4=-0.748$, $t_5=0.426$, $t_6=-1$, and $t_7=0.909$ (with $\varepsilon=0$). In this case, the nodal surface carries a topological charge of $+2$. Finally, we set $t_1=0.765$, $t_2=0.938$, $t_3=-1$, $t_4=0.429$, $t_5=0.01$, $t_6=0.876$, and $t_7=0.825$ (with $\varepsilon=0$). In this case, the nodal surface carries a topological charge of $+2$.

For space group No.\ 182 ($P6_3 22$), according to the relation
between real-space site-symmetry groups and EBRs, placing a $|p_z\rangle$ orbital on each of the two sites
of the $2a$ Wyckoff position $\{(0,0,0),\allowbreak (0,0,\tfrac12)\}$ corresponds to the EBR $A_2@2a$,
which yields a two-band lattice model. The matrix representation of generators can be expressed as
\begin{align}
	\mathrowstrut D\!\left(\{C_{3z}^{+}|000\}\right)&=I,\\
	\mathrowstrut D\!\left(\{C_{2z}|00\tfrac12\}\right)&=\sigma_x,\\
	\mathrowstrut D\!\left(\{C_{2[110]}|000\}\right)&=-I,\\
	\mathrowstrut D(\mathcal T)&=I\mathcal K.
\end{align}
The symmetry-allowed Hamiltonian may be written as
{\allowdisplaybreaks[4]
	\begin{align}
		\mathrowstrut H_{182}^{\Gamma A}(\mathbf k)={}&[\varepsilon+2(t_5+t_6)\cos k_z(\cos(k_x-k_y)+\cos(2k_x+k_y)+\cos(k_x+2k_y))]\sigma_0\notag\\
		\mathrowstrut &+2\cos\tfrac{k_z}{2}[t_1+(t_2+t_3)(\cos k_x+\cos k_y+\cos(k_x+k_y))]\sigma_x\notag\\
		\mathrowstrut &+2t_4\cos\tfrac{3k_z}{2}\sigma_x+8(t_2-t_3)\cos\tfrac{k_z}{2}\sin\tfrac{k_x}{2}\sin\tfrac{k_y}{2}\sin\tfrac{k_x+k_y}{2}\sigma_y\notag\\
		\mathrowstrut &+8(t_5-t_6)\sin k_z\sin\tfrac{k_x+2k_y}{2}\sin\tfrac{k_x-k_y}{2}\sin\tfrac{2k_x+k_y}{2}\sigma_z.
	\end{align}
}
Here, $\varepsilon$ is the onsite energy, and $t_i$ ($i=1,2,3,4,5,6$) denote hopping parameters. We set $t_1=-3$, $t_2=t_5=1$, and $t_4=t_6=-1$ (with $\varepsilon=0$ and all other $t_i$ set to zero). In this case, our calculations show that the nodal surface in the $k_z=\pi$ plane carries a topological charge of $+6$.

For space group No.\ 182 ($P6_3 22$), according to the relation
between real-space site-symmetry groups and EBRs, placing a $|p_z\rangle$ orbital on each of the two sites
of the $2c$ Wyckoff position $\{(\tfrac13,\tfrac23,\tfrac14),\allowbreak (\tfrac23,\tfrac13,\tfrac34)\}$ corresponds to the EBR $A_2@2c$,
which yields a two-band lattice model. The matrix representation of generators can be expressed as
\begin{align}
	\mathrowstrut D\!\left(\{C_{3z}^{+}|000\}\right)&=I,\\
	\mathrowstrut D\!\left(\{C_{2z}|00\tfrac12\}\right)&=\sigma_x,\\
	\mathrowstrut D\!\left(\{C_{2[110]}|000\}\right)&=-\sigma_x,\\
	\mathrowstrut D(\mathcal T)&=I \mathcal K.
\end{align}
The symmetry-allowed Hamiltonian may be written as
{\allowdisplaybreaks[4]
	\begin{align}
		\mathrowstrut H_{182}^{K}(\mathbf k)={}&[\varepsilon+2(t_4+t_5)\cos k_z(\cos k_x+\cos k_y+\cos(k_x+k_y))]\sigma_0\notag\\
		\mathrowstrut &-8(t_4-t_5)\sin k_z\sin\frac{k_x}{2}\sin\frac{k_y}{2}\sin\frac{k_x+k_y}{2}\sigma_z\notag\\
		\mathrowstrut &+2\cos\frac{k_z}{2}\Bigl\{t_1[\cos\frac{2k_x+k_y}{3}+\cos\frac{k_x-k_y}{3}+\cos\frac{k_x+2k_y}{3}] +t_2[\cos\frac{2k_x+4k_y}{3}\notag\\
		\mathrowstrut &+\cos\frac{2k_y-2k_x}{3}+\cos\frac{4k_x+2k_y}{3}] +t_3[\cos\frac{5k_x+4k_y}{3}+\cos\frac{k_x-4k_y}{3}+\cos\frac{k_x+5k_y}{3} \notag\\
		\mathrowstrut &+\cos\frac{5k_x+k_y}{3}+\cos\frac{4k_x+5k_y}{3}+\cos\frac{4k_x-k_y}{3}]\Bigr\}\sigma_x\notag\\
		\mathrowstrut &-2\cos\frac{k_z}{2}\Bigl\{t_1[-\sin\frac{2k_x+k_y}{3}+\sin\frac{k_x-k_y}{3}+\sin\frac{k_x+2k_y}{3}] +t_2[-\sin\frac{2k_x+4k_y}{3}\notag\\
		\mathrowstrut &+\sin\frac{2k_y-2k_x}{3}+\sin\frac{4k_x+2k_y}{3}] +t_3[-\sin\frac{5k_x+4k_y}{3}+\sin\frac{k_x-4k_y}{3}+\sin\frac{k_x+5k_y}{3} \notag\\
		\mathrowstrut &-\sin\frac{5k_x+k_y}{3}+\sin\frac{4k_x+5k_y}{3}+\sin\frac{4k_x-k_y}{3}]\Bigr\}\sigma_y.
	\end{align}
}
Here, $\varepsilon$ is the onsite energy, and $t_i$ ($i=1,2,3,4,5$) denote hopping parameters. We set $t_1=0.77$, $t_2=-0.06$, $t_3=0.16$, $t_4=0.21$, and $t_5=-0.29$ (with $\varepsilon=0$). In this case, our calculations show that the nodal surface in the $k_z=\pi$ plane carries a topological charge of $-2$.

For space group No.\ 182 ($P6_3 22$), according to the relation
between real-space site-symmetry groups and EBRs, placing one $|p_x\rangle$ and one $|p_y\rangle$ orbital on each of the two sites
of the $2c$ Wyckoff position $\{(\tfrac13,\tfrac23,\tfrac14),\allowbreak (\tfrac23,\tfrac13,\tfrac34)\}$ corresponds to the EBR $E@2c$,
which yields a four-band lattice model. The matrix representation of generators can be expressed as
\begin{align}
	\mathrowstrut D\!\left(\{C_{3z}^{+}|000\}\right)&=-\tfrac12\Gamma_{0,0}-\tfrac{\mathrm i\sqrt3}{2}\Gamma_{0,2},\\
	\mathrowstrut D\!\left(\{C_{2z}|00\tfrac12\}\right)&=-\Gamma_{1,0},\\
	\mathrowstrut D\!\left(\{C_{2[110]}|000\}\right)&=\tfrac{\sqrt3}{2}\Gamma_{1,1}-\tfrac12\Gamma_{1,3},\\
	\mathrowstrut D(\mathcal T)&=\Gamma_{0,0}\mathcal K
\end{align}
The symmetry-allowed Hamiltonian may be written as
{\allowdisplaybreaks[4]
	\begin{align}
		\mathrowstrut H_{182}^{\Gamma}(\mathbf k)={}&\varepsilon+\cos\frac{k_z}{2}\Bigl\{\Bigl[2t_3-\frac{\sqrt3}{3}(t_1+t_2)\Bigr]\Bigl[\cos\frac{2k_x+k_y}{3}+\cos\frac{k_x+2k_y}{3}\notag\\
		\mathrowstrut &+\cos\frac{k_x-k_y}{3}\Bigr]\Gamma_{1,0} +(t_1+t_2)\Bigl[-\cos\frac{2k_x+k_y}{3}+\cos\frac{k_x-k_y}{3}\Bigr]\Gamma_{1,1} \notag\\
		\mathrowstrut &+\frac{\sqrt3}{3}(t_1+t_2)\Bigl[-\cos\frac{2k_x+k_y}{3}+2\cos\frac{k_x+2k_y}{3}-\cos\frac{k_x-k_y}{3}\Bigr]\Gamma_{1,3} \notag\\
		\mathrowstrut &+\Bigl\{\frac{\sqrt3}{3}(t_1+t_2)\Bigl[-\sin\frac{2k_x+k_y}{3}+\sin\frac{k_x+2k_y}{3}+\sin\frac{k_x-k_y}{3}\Bigr] \notag\\
		\mathrowstrut &+2t_3\Bigl[\sin\frac{2k_x+k_y}{3}-\sin\frac{k_x+2k_y}{3}-\sin\frac{k_x-k_y}{3}\Bigr]\Bigr\}\Gamma_{2,0} -(t_1\notag\\
		\mathrowstrut &+t_2)\Bigl[\sin\frac{2k_x+k_y}{3}+\sin\frac{k_x-k_y}{3}\Bigr]\Gamma_{2,1} +\frac{\sqrt3}{3}(t_1+t_2)\Bigl[-\sin\frac{2k_x+k_y}{3}\notag\\
		\mathrowstrut &-2\sin\frac{k_x+2k_y}{3}+\sin\frac{k_x-k_y}{3}\Bigr]\Gamma_{2,3}\Bigr\}\notag\\
		\mathrowstrut &+\sin\frac{k_z}{2}\Bigl\{(t_2-t_1)\Bigl[\cos\frac{2k_x+k_y}{3}+\cos\frac{k_x+2k_y}{3}+\cos\frac{k_x-k_y}{3}\Bigr]\Gamma_{1,2} \notag\\
		\mathrowstrut &+(t_1-t_2)\Bigl[-\sin\frac{2k_x+k_y}{3}+\sin\frac{k_x+2k_y}{3}+\sin\frac{k_x-k_y}{3}\Bigr]\Gamma_{2,2}\Bigr\}.
	\end{align}
}
Here, $\varepsilon$ is the onsite energy, and $t_i$ ($i=1,2,3$) denote hopping parameters. We set $t_1=1$ and $t_2=0.8$ (with $\varepsilon=0$ and all other $t_i$ set to zero). In this case, our calculations show that the nodal surface in the $k_z=\pi$ plane carries a topological charge of $+2$.

For space group No.\ 198 ($P2_1 3$), according to the relation
between real-space site-symmetry groups and EBRs, placing a $|s\rangle$ orbital on each of the four sites
of the $4a$ Wyckoff position $\{(x,x,x),\allowbreak (-x+\tfrac12,-x,x+\tfrac12),\allowbreak (-x,x+\tfrac12,-x+\tfrac12),\allowbreak (x+\tfrac12,-x+\tfrac12,-x)\}$ (with $x=\tfrac14$) corresponds to the EBR $A_1@4a$,
which yields a four-band lattice model. The matrix representation of generators can be expressed as
\begin{align}
	\mathrowstrut D\!\left(\{C_{2z}|\tfrac12 0\tfrac12\}\right)&=\Gamma_{1,1},\\
	\mathrowstrut D\!\left(\{C_{2y}|0\tfrac12\tfrac12\}\right)&=\Gamma_{1,0},\\
	\mathrowstrut D\!\left(\{C^+_{3[111]}|000\}\right)&=\tfrac14\big[\Gamma_{0,0}+\Gamma_{0,3}+\Gamma_{3,0}\notag\\
	\mathrowstrut &+\Gamma_{3,3}+\Gamma_{0,1}+\Gamma_{1,0}+\Gamma_{1,1}-\Gamma_{1,3}+\Gamma_{2,2}-\Gamma_{3,1}\notag\\
	\mathrowstrut &+\mathrm i(-\Gamma_{0,2}+\Gamma_{1,2}+\Gamma_{2,0}-\Gamma_{2,1}-\Gamma_{2,3}+\Gamma_{3,2})\big],\\
	\mathrowstrut D(\mathcal T)&=\Gamma_{0,0}\mathcal K.
\end{align}
The symmetry-allowed Hamiltonian may be written as
{\allowdisplaybreaks[4]
	\begin{align}
		\mathrowstrut H_{198}(\mathbf k)={}&\varepsilon+2\cos\frac{k_x}{2}\Big\{[(t_3 \cos(k_y ) + t_4 \cos(k_y ) + t_5 \cos(k_y ) + t_6 \cos(k_y ) + t_1 + t_2) \cos(\frac{k_z}{2} )]\Gamma_{0,1} \notag\\
		\mathrowstrut &+[(t_3 + t_4 - t_5 - t_6) \sin(k_y ) \cos(\frac{k_z}{2} )]\Gamma_{0,2} +[(t_3 - t_4 - t_5 + t_6) \sin(k_y ) \sin(\frac{k_z}{2} )]\Gamma_{3,1} \notag\\
		\mathrowstrut &-[(t_3 \cos(k_y ) - t_4 \cos(k_y ) + t_5 \cos(k_y ) - t_6 \cos(k_y ) - t_1 + t_2) \sin(\frac{k_z}{2} )]\Gamma_{3,2}\Big\}\notag\\
		\mathrowstrut &+2\cos\frac{k_y}{2}\Big\{[(t_3 \cos(k_z ) + t_4 \cos(k_z ) + t_5 \cos(k_z ) + t_6 \cos(k_z ) + t_1 + t_2) \cos(\frac{k_x}{2} )]\Gamma_{1,0} \notag\\
		\mathrowstrut &+[(t_3 - t_4 - t_5 + t_6) \sin(\frac{k_x}{2} ) \sin(k_z )]\Gamma_{1,3} -[(t_3 \cos(k_z ) - t_4 \cos(k_z ) + t_5 \cos(k_z ) \notag\\
		\mathrowstrut &- t_6 \cos(k_z ) - t_1 + t_2) \sin(\frac{k_x}{2} )]\Gamma_{2,0} +[(t_3 + t_4 - t_5 - t_6) \sin(k_z ) \cos(\frac{k_x}{2} )]\Gamma_{2,3}\Big\}\notag\\
		\mathrowstrut &+2\cos\frac{k_z}{2}\Big\{[(t_3 \cos(k_x ) + t_4 \cos(k_x ) + t_5 \cos(k_x ) + t_6 \cos(k_x ) + t_1 + t_2) \cos(\frac{k_y}{2} )]\Gamma_{1,1} \notag\\
		\mathrowstrut &-[(t_3 \cos(k_x ) - t_4 \cos(k_x ) + t_5 \cos(k_x ) - t_6 \cos(k_x ) - t_1 + t_2) \sin(\frac{k_y}{2} )]\Gamma_{1,2} \notag\\
		\mathrowstrut &+[(t_3 + t_4 - t_5 - t_6) \sin(k_x ) \cos(\frac{k_y}{2} )]\Gamma_{2,1} -[(t_3 - t_4 - t_5 + t_6) \sin(k_x ) \sin(\frac{k_y}{2} )]\Gamma_{2,2}\Big\}.
	\end{align}
}
Here, $\varepsilon$ is the onsite energy, and $t_i$ ($i=1,2,3,4,5,6$) denote hopping parameters. We set $t_1=0.912$, $t_2=-1$, $t_3=1$, and $t_6=0.56$ (with $\varepsilon=0$ and all other $t_i$ set to zero). In this case, our calculations show that the nodal surfaces in the $k_x=\pi$, $k_y=\pi$, and $k_z=\pi$ planes collectively carry a topological charge of $+8$.

For space group No.\ 212 ($P4_3 32$), according to the relation
between real-space site-symmetry groups and EBRs, placing a $|s\rangle$ orbital on each of the four sites
of the $4a$ Wyckoff position $\{(\tfrac18,\tfrac18,\tfrac18),\allowbreak (\tfrac38,\tfrac78,\tfrac58),\allowbreak (\tfrac78,\tfrac58,\tfrac38),\allowbreak (\tfrac58,\tfrac38,\tfrac78)\}$ corresponds to the EBR $A_1@4a$,
which yields a four-band lattice model. The matrix representation of generators can be expressed as
{\allowdisplaybreaks[4]
	\begin{align}
		\mathrowstrut D\!\left(\{C_{2z}|\tfrac12 0\tfrac12\}\right)&=\Gamma_{1,1},\\
		\mathrowstrut D\!\left(\{C_{2y}|0\tfrac12\tfrac12\}\right)&=\Gamma_{1,0},\\
		\mathrowstrut D\!\left(\{C^+_{3[111]}|000\}\right)&=\tfrac14\big[\Gamma_{0,0}+\Gamma_{0,3}+\Gamma_{3,0}\notag\\
		\mathrowstrut &+\Gamma_{3,3}+\Gamma_{0,1}+\Gamma_{1,0}+\Gamma_{1,1}-\Gamma_{1,3}+\Gamma_{2,2}-\Gamma_{3,1}\notag\\
		\mathrowstrut &+\mathrm i(-\Gamma_{0,2}+\Gamma_{1,2}+\Gamma_{2,0}-\Gamma_{2,1}-\Gamma_{2,3}+\Gamma_{3,2})\big],\\
		\mathrowstrut D\!\left(\{C_{2[110]}|\tfrac14\tfrac34\tfrac34\}\right)&=\tfrac12(\Gamma_{0,0}+\Gamma_{1,1}-\Gamma_{2,2}-\Gamma_{3,3}),\\
		\mathrowstrut D(\mathcal T)&=\Gamma_{0,0}\mathcal K.
	\end{align}
}
The symmetry-allowed Hamiltonian may be written as
{\allowdisplaybreaks[4]
	\begin{align}
		\mathrowstrut &H_{212}(\mathbf k)=\varepsilon+2[t_2 (\cos\frac{k_y}{4} \cos\frac{3k_z}{4} + \cos\frac{3k_y}{4} \cos\frac{k_z}{4}) \cos\frac{3k_x}{2} + t_1 \cos\frac{k_x}{2} \cos\frac{k_y}{4} \cos\frac{k_z}{4}]\Gamma_{0,1}\notag\\
		\mathrowstrut &+2[t_2 (- \sin\frac{k_y}{4} \cos\frac{3k_z}{4} + \sin\frac{3k_y}{4} \cos\frac{k_z}{4}) \cos\frac{3k_x}{2} - t_1 \sin\frac{k_y}{4} \cos\frac{k_x}{2} \cos\frac{k_z}{4}]\Gamma_{0,2}\notag\\
		\mathrowstrut &+2[t_2 (- \sin\frac{k_y}{4} \sin\frac{3k_z}{4} - \sin\frac{3k_y}{4} \sin\frac{k_z}{4}) \cos\frac{3k_x}{2} + t_1 \sin\frac{k_y}{4} \sin\frac{k_z}{4} \cos\frac{k_x}{2}]\Gamma_{3,1}\notag\\
		\mathrowstrut &+2[t_2 (\sin\frac{k_z}{4} \cos\frac{3k_y}{4} - \sin\frac{3k_z}{4} \cos\frac{k_y}{4}) \cos\frac{3k_x}{2} + t_1 \sin\frac{k_z}{4} \cos\frac{k_x}{2} \cos\frac{k_y}{4}]\Gamma_{3,2}\notag\\
		\mathrowstrut &+2[t_2 (\cos\frac{k_x}{4} \cos\frac{3k_z}{4} + \cos\frac{3k_x}{4} \cos\frac{k_z}{4}) \cos\frac{3k_y}{2} + t_1 \cos\frac{k_x}{4} \cos\frac{k_y}{2} \cos\frac{k_z}{4}]\Gamma_{1,0}\notag\\
		\mathrowstrut &+2[t_2 (- \sin\frac{k_x}{4} \sin\frac{3k_z}{4} - \sin\frac{3k_x}{4} \sin\frac{k_z}{4}) \cos\frac{3k_y}{2} + t_1 \sin\frac{k_x}{4} \sin\frac{k_z}{4} \cos\frac{k_y}{2}]\Gamma_{1,3}\notag\\
		\mathrowstrut &+2[t_2 (\sin\frac{k_x}{4} \cos\frac{3k_z}{4} - \sin\frac{3k_x}{4} \cos\frac{k_z}{4}) \cos\frac{3k_y}{2} + t_1 \sin\frac{k_x}{4} \cos\frac{k_y}{2} \cos\frac{k_z}{4}]\Gamma_{2,0}\notag\\
		\mathrowstrut &+2[t_2 (- \sin\frac{k_z}{4} \cos\frac{3k_x}{4} + \sin\frac{3k_z}{4} \cos\frac{k_x}{4}) \cos\frac{3k_y}{2} - t_1 \sin\frac{k_z}{4} \cos\frac{k_x}{4} \cos\frac{k_y}{2}]\Gamma_{2,3}\notag\\
		\mathrowstrut &+2[t_2 (\cos\frac{k_x}{4} \cos\frac{3k_y}{4} + \cos\frac{3k_x}{4} \cos\frac{k_y}{4}) \cos\frac{3k_z}{2} + t_1 \cos\frac{k_x}{4} \cos\frac{k_y}{4} \cos\frac{k_z}{2}]\Gamma_{1,1}\notag\\
		\mathrowstrut &+2[t_2 (\sin\frac{k_y}{4} \cos\frac{3k_x}{4} - \sin\frac{3k_y}{4} \cos\frac{k_x}{4}) \cos\frac{3k_z}{2} + t_1 \sin\frac{k_y}{4} \cos\frac{k_x}{4} \cos\frac{k_z}{2}]\Gamma_{1,2}\notag\\
		\mathrowstrut &+2[t_2 (- \sin\frac{k_x}{4} \cos\frac{3k_y}{4} + \sin\frac{3k_x}{4} \cos\frac{k_y}{4}) \cos\frac{3k_z}{2} - t_1 \sin\frac{k_x}{4} \cos\frac{k_y}{4} \cos\frac{k_z}{2}]\Gamma_{2,1}\notag\\
		\mathrowstrut &+2[t_2 (\sin\frac{k_x}{4} \sin\frac{3k_y}{4} + \sin\frac{3k_x}{4} \sin\frac{k_y}{4}) \cos\frac{3k_z}{2} - t_1 \sin\frac{k_x}{4} \sin\frac{k_y}{4} \cos\frac{k_z}{2}]\Gamma_{2,2}.
	\end{align}
}
Here, $\varepsilon$ is the onsite energy, and $t_i$ ($i=1,2$) denote hopping parameters. We set $t_1=-\tfrac34$ and $t_2=-\tfrac14$ (with $\varepsilon=0$). In this case, our calculations show that the nodal surfaces in the $k_x=\pi$, $k_y=\pi$, and $k_z=\pi$ planes collectively carry a topological charge of $-8$.

For space group No.\ 213 ($P4_1 32$), according to the relation
between real-space site-symmetry groups and EBRs, placing a $|s\rangle$ orbital on each of the four sites
of the $4a$ Wyckoff position $\{(\tfrac38,\tfrac38,\tfrac38),\allowbreak (\tfrac18,\tfrac58,\tfrac78),\allowbreak (\tfrac58,\tfrac78,\tfrac18),\allowbreak (\tfrac78,\tfrac18,\tfrac58)\}$ corresponds to the EBR $A_1@4a$,
which yields a four-band lattice model. The matrix representation of generators can be expressed as
{\allowdisplaybreaks[4]
	\begin{align}
		\mathrowstrut D\!\left(\{C_{2z}|\tfrac12 0\tfrac12\}\right)&=\Gamma_{1,1},\\
		\mathrowstrut D\!\left(\{C_{2y}|0\tfrac12\tfrac12\}\right)&=\Gamma_{1,0},\\
		\mathrowstrut D\!\left(\{C^+_{3[111]}|000\}\right)&=\tfrac14\big[\Gamma_{0,0}+\Gamma_{0,3}+\Gamma_{3,0}\notag\\
		\mathrowstrut &+\Gamma_{3,3}+\Gamma_{0,1}+\Gamma_{1,0}+\Gamma_{1,1}-\Gamma_{1,3}+\Gamma_{2,2}-\Gamma_{3,1}\notag\\
		\mathrowstrut &+\mathrm i(-\Gamma_{0,2}+\Gamma_{1,2}+\Gamma_{2,0}-\Gamma_{2,1}-\Gamma_{2,3}+\Gamma_{3,2})\big],\\
		\mathrowstrut D\!\left(\{C_{2[110]}|\tfrac34\tfrac14\tfrac14\}\right)&=\tfrac12(\Gamma_{0,0}+\Gamma_{1,1}-\Gamma_{2,2}-\Gamma_{3,3}),\\
		\mathrowstrut D(\mathcal T)&=\Gamma_{0,0}\mathcal K.
	\end{align}
}
The symmetry-allowed Hamiltonian may be written as
\begin{align}
	\mathrowstrut &H_{213}(\mathbf k)=\varepsilon+2[t_2 (\cos\frac{k_y}{4} \cos\frac{3k_z}{4} + \cos\frac{3k_y}{4} \cos\frac{k_z}{4}) \cos\frac{3k_x}{2} + t_1 \cos\frac{k_x}{2} \cos\frac{k_y}{4} \cos\frac{k_z}{4}]\Gamma_{0,1}\notag\\
	\mathrowstrut &+2[t_2 (\sin\frac{k_y}{4} \cos\frac{3k_z}{4} - \sin\frac{3k_y}{4} \cos\frac{k_z}{4}) \cos\frac{3k_x}{2} + t_1 \sin\frac{k_y}{4} \cos\frac{k_x}{2} \cos\frac{k_z}{4}]\Gamma_{0,2}\notag\\
	\mathrowstrut &+2[t_2 (- \sin\frac{k_y}{4} \sin\frac{3k_z}{4} - \sin\frac{3k_y}{4} \sin\frac{k_z}{4}) \cos\frac{3k_x}{2} + t_1 \sin\frac{k_y}{4} \sin\frac{k_z}{4} \cos\frac{k_x}{2}]\Gamma_{3,1}\notag\\
	\mathrowstrut &+2[t_2 (- \sin\frac{k_z}{4} \cos\frac{3k_y}{4} + \sin\frac{3k_z}{4} \cos\frac{k_y}{4}) \cos\frac{3k_x}{2} - t_1 \sin\frac{k_z}{4} \cos\frac{k_x}{2} \cos\frac{k_y}{4}]\Gamma_{3,2}\notag\\
	\mathrowstrut &+2[t_2 (\cos\frac{k_x}{4} \cos\frac{3k_z}{4} + \cos\frac{3k_x}{4} \cos\frac{k_z}{4}) \cos\frac{3k_y}{2} + t_1 \cos\frac{k_x}{4} \cos\frac{k_y}{2} \cos\frac{k_z}{4}]\Gamma_{1,0}\notag\\
	\mathrowstrut &+2[t_2 (- \sin\frac{k_x}{4} \sin\frac{3k_z}{4} - \sin\frac{3k_x}{4} \sin\frac{k_z}{4}) \cos\frac{3k_y}{2} + t_1 \sin\frac{k_x}{4} \sin\frac{k_z}{4} \cos\frac{k_y}{2}]\Gamma_{1,3}\notag\\
	\mathrowstrut &+2[t_2 (- \sin\frac{k_x}{4} \cos\frac{3k_z}{4} + \sin\frac{3k_x}{4} \cos\frac{k_z}{4}) \cos\frac{3k_y}{2} - t_1 \sin\frac{k_x}{4} \cos\frac{k_y}{2} \cos\frac{k_z}{4}]\Gamma_{2,0}\notag\\
	\mathrowstrut &+2[t_2 (\sin\frac{k_z}{4} \cos\frac{3k_x}{4} - \sin\frac{3k_z}{4} \cos\frac{k_x}{4}) \cos\frac{3k_y}{2} + t_1 \sin\frac{k_z}{4} \cos\frac{k_x}{4} \cos\frac{k_y}{2}]\Gamma_{2,3}\notag\\
	\mathrowstrut &+2[t_2 (\cos\frac{k_x}{4} \cos\frac{3k_y}{4} + \cos\frac{3k_x}{4} \cos\frac{k_y}{4}) \cos\frac{3k_z}{2} + t_1 \cos\frac{k_x}{4} \cos\frac{k_y}{4} \cos\frac{k_z}{2}]\Gamma_{1,1}\notag\\
	\mathrowstrut &+2[t_2 (- \sin\frac{k_y}{4} \cos\frac{3k_x}{4} + \sin\frac{3k_y}{4} \cos\frac{k_x}{4}) \cos\frac{3k_z}{2} - t_1 \sin\frac{k_y}{4} \cos\frac{k_x}{4} \cos\frac{k_z}{2}]\Gamma_{1,2}\notag\\
	\mathrowstrut &+2[t_2 (\sin\frac{k_x}{4} \cos\frac{3k_y}{4} - \sin\frac{3k_x}{4} \cos\frac{k_y}{4}) \cos\frac{3k_z}{2} + t_1 \sin\frac{k_x}{4} \cos\frac{k_y}{4} \cos\frac{k_z}{2}]\Gamma_{2,1}\notag\\
	\mathrowstrut &+2[t_2 (\sin\frac{k_x}{4} \sin\frac{3k_y}{4} + \sin\frac{3k_x}{4} \sin\frac{k_y}{4}) \cos\frac{3k_z}{2} - t_1 \sin\frac{k_x}{4} \sin\frac{k_y}{4} \cos\frac{k_z}{2}]\Gamma_{2,2}.
\end{align}
Here, $\varepsilon$ is the onsite energy, and $t_i$ ($i=1,2$) denote hopping parameters. We set $t_1=-\tfrac34$ and $t_2=-\tfrac14$ (with $\varepsilon=0$). In this case, our calculations show that the nodal surfaces in the $k_x=\pi$, $k_y=\pi$, and $k_z=\pi$ planes collectively carry a topological charge of $+8$.

\begin{figure}[tb]
\centering
\includegraphics[width=0.7\columnwidth]{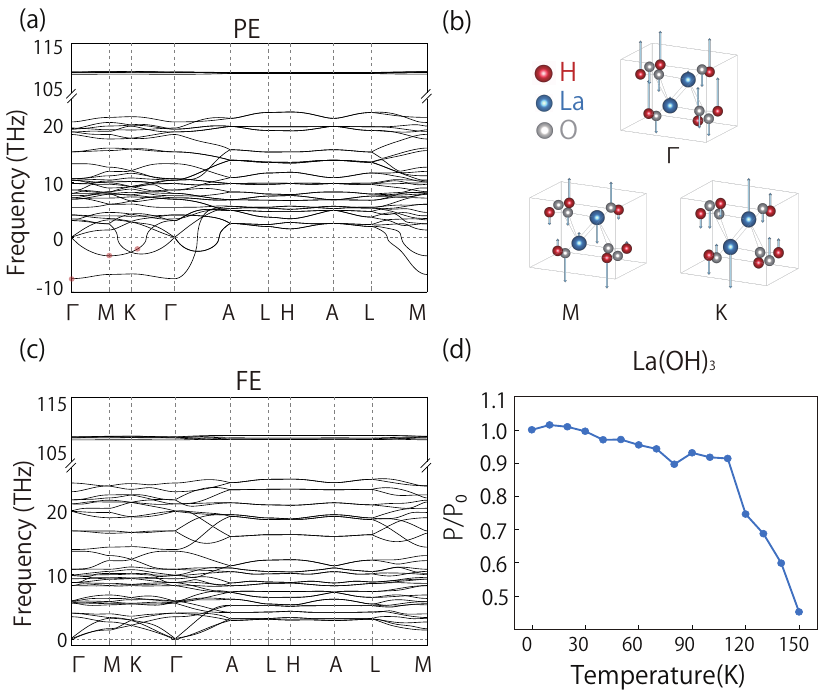} \caption{(a) Phonon dispersion of the centrosymmetric PE phase of La(OH)$_3$. (b) Vibrational eigenvectors of the three unstable phonon modes at the $\Gamma$, $M$, and $K$ points. (c) Phonon dispersion of the polar FE phase of La(OH)$_3$. (d) Temperature dependence of the normalized out-of-plane polarization ($P/P_0$), obtained from molecular dynamics simulations.} ~\label{figs1}
\end{figure}

\section{Computational Methods}

First-principles calculations based on density functional theory (DFT) were performed using the Vienna Ab initio Simulation Package (VASP)~\cite{1}. The exchange-correlation functional was described within the generalized gradient approximation (GGA) using the revised Perdew--Burke--Ernzerhof functional for solids (PBEsol)~\cite{PRL77.3865,2}. A plane-wave cutoff energy of 520 eV was adopted for both La(OH)$_3$ and BaAl$_2$O$_4$. Brillouin-zone integrations were performed using $\Gamma$-centered $k$-point meshes of $2\times2\times3$ and $2\times2\times2$ for La(OH)$_3$ and BaAl$_2$O$_4$, respectively. The convergence criteria for the total energy and atomic forces were set to $10^{-8}$ eV and $10^{-2}$ eV/\AA, respectively. Van der Waals interactions in La(OH)$_3$ were treated using Grimme's DFT-D3 dispersion correction with Becke--Johnson damping~\cite{grimme2011effect}.

The energy barriers associated with ferroelectric switching were calculated using the climbing-image nudged elastic band (CI-NEB) method~\cite{3}. The spontaneous polarization was evaluated using the Berry-phase method~\cite{PhysRevB.47.1651}. Phonon spectra were calculated from the interatomic force constants obtained using VASP and PHONOPY~\cite{4}. Surface phonon states were calculated using the iterative Green's function method, as implemented in WannierTools~\cite{5}, based on the corresponding phononic tight-binding Hamiltonians.

\section{Lattice dynamics and thermal stability of La(OH)$_3$}

The phonon dispersion of the centrosymmetric PE phase of La(OH)$_3$ is shown in Fig.~\ref{figs1}(a). Three distinct unstable phonon branches are observed, indicating the dynamical instability of the high-symmetry PE structure. The vibrational eigenvectors at three representative wave vectors (red points), $\Gamma$, $M$, and $K$, are illustrated in Fig.~\ref{figs1}(b), revealing distinct atomic displacement patterns. In particular, the lowest-energy unstable mode at the $\Gamma$ point involves cooperative out-of-plane displacements of H and O atoms in opposite directions, with all H atoms moving along the same $z$ direction. This polar optical mode provides the primary structural distortion driving the transition from the PE phase to the FE phase. Structural relaxation along this polar distortion leads to the polar FE structure with space group $P6_3$. Its phonon dispersion, shown in Fig.~\ref{figs1}(c), exhibits no imaginary frequencies throughout the Brillouin zone, confirming the dynamical stability of the FE phase. In contrast, the unstable modes at the $M$ and $K$ points exhibit distinct displacement patterns, involving substantial contributions from the La--O framework as well as the OH groups. These finite-wave-vector instabilities represent additional spatially modulated lattice distortions beyond the polar instability at the $\Gamma$ point.
The thermal stability of the polar phase is further investigated using molecular dynamics (MD) simulations. Figure~\ref{figs1}(d) shows the temperature dependence of the normalized out-of-plane polarization, $P/P_0$, obtained from the MD simulations. The polarization exhibits a pronounced decrease around 110 K, indicating the suppression of ferroelectric order with increasing temperature. This behavior provides an approximate estimate of the ferroelectric transition temperature.

\section{Structural and topological properties of BaAl$_2$O$_4$}

\begin{figure*}[t]
\includegraphics[width=16.2cm]{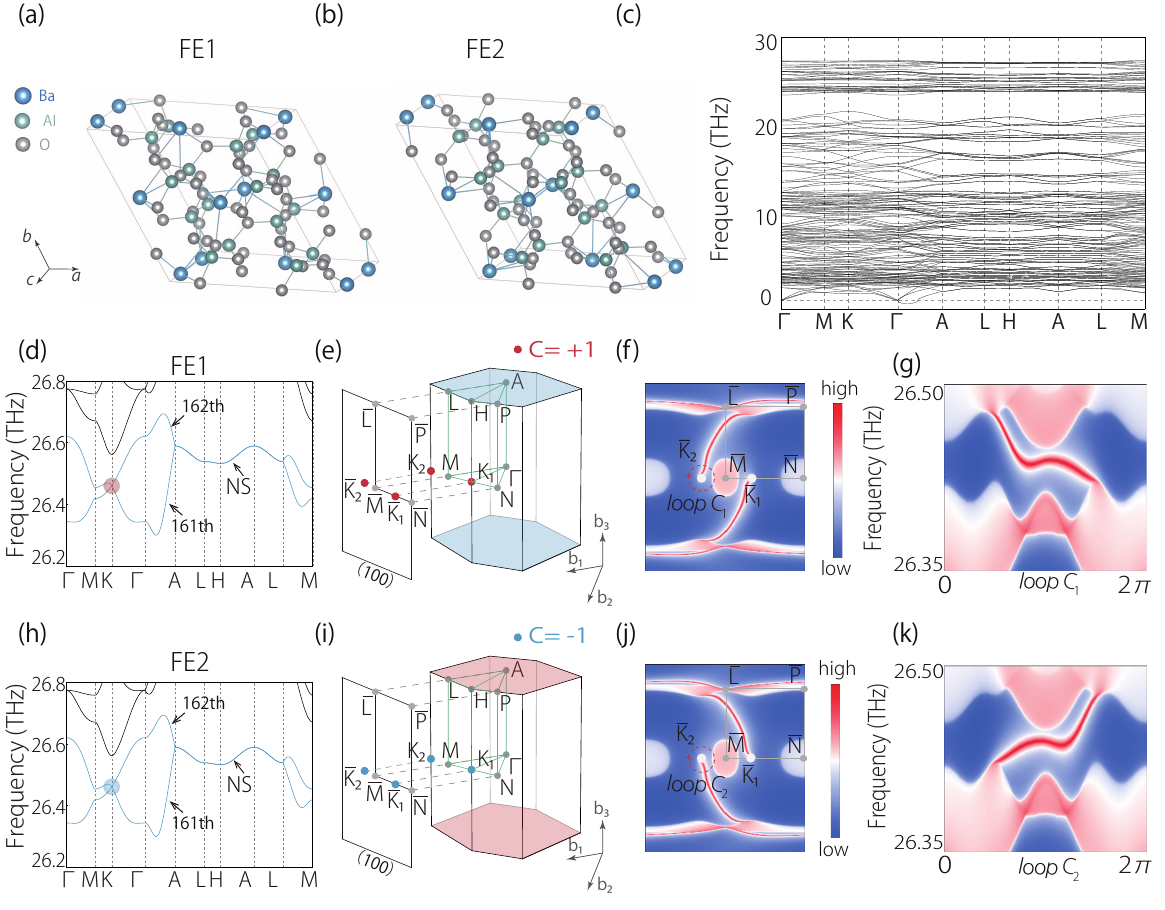}
\caption{Crystal structures, phonon spectra, and topological properties of BaAl$_2$O$_4$.
(a), (b) Crystal structures of the FE1 and FE2 configurations, respectively.
(c) Phonon dispersion over the full frequency range.
(d) Enlarged phonon dispersion highlighting the bands forming the CNS in the FE1 configuration.
(e) Bulk and surface Brillouin zones showing the CNS and Weyl points in the FE1 configuration.
(f) Projected phonon spectrum on the (100) surface and (g) surface-state dispersion along a closed momentum-space loop for the FE1 configuration.
(h)--(k) Same as (d)--(g), respectively, but for the FE2 configuration.}~\label{figs2}
\end{figure*}

BaAl$_2$O$_4$ is an experimentally synthesized stuffed tridymite-type oxide, consisting of a three-dimensional network of corner-sharing AlO$_4$ tetrahedra with Ba atoms occupying the hexagonal channels. Its structural phase transition and associated ferroelectric properties have been investigated in several experimental and theoretical studies~\cite{huang1994structural,PhysRevB.65.064105,PhysRevB.79.064111,PhysRevB.93.134108}. The high-temperature PE phase belongs to the space group $P6_322$ (No. 182), while the low-temperature polar phase has been commonly described by the space group $P6_3$ (No. 173), accompanied by cooperative tilting of the AlO$_4$ tetrahedra and enlargement of the unit cell in the plane. A ferroelectric phase transition has been reported at $T_{\mathrm{C}} \approx 396$ K~\cite{huang1994structural,PhysRevB.65.064105} or at 451.4 K for different experiments. 
More recently, synchrotron x-ray thermal diffuse scattering measurements identified a structural phase transition at 451.4 K, associated with the softening of phonon modes at the $M$ and $K$ points~\cite{PhysRevB.93.134108}. The transition is generally characterized as improper ferroelectric, with a small spontaneous polarization induced by coupling to the primary structural distortion. These established structural and ferroic properties, together with the symmetry compatibility of the polar phase with our proposed mechanism, make BaAl$_2$O$_4$ an interesting material platform for exploring ferroelectrically tunable phonon topology.

The crystal structures of the two inversion-related polar configurations, denoted as FE1 and FE2, are shown in Figs.~\ref{figs2}(a) and \ref{figs2}(b), respectively. Their full phonon dispersions are identical, as illustrated in Fig.~\ref{figs2}(c). The absence of imaginary frequencies throughout the Brillouin zone confirms the dynamical stability of both polar configurations within the harmonic approximation.
The phonon band topology of the two configurations is examined in the frequency range of 26.2--26.8 THz, where the relevant band crossings occur. For FE1, Fig.~\ref{figs2}(d) shows the enlarged phonon dispersion around the 161st and 162nd branches. A Weyl point appears at the $K$ point, while an extended CNS is formed on the Brillouin-zone boundary, as indicated in the figure. The corresponding bulk and surface Brillouin zones, together with the locations of the Weyl points and CNS, are shown in Fig.~\ref{figs2}(e). The topological charge of the CNS is $C=+1$. The projected phonon spectrum on the (100) surface [Fig.~\ref{figs2}(f)] exhibits surface states associated with the bulk band crossings. Their dispersion along the closed momentum-space loop $C_1$ is further presented in Fig.~\ref{figs2}(g), revealing the characteristic winding of the surface states.
Upon reversing the ferroelectric polarization, the corresponding phonon dispersion and bulk topological configuration remain essentially unchanged, as shown in Figs.~\ref{figs2}(h) and \ref{figs2}(i). However, the topological charge of the CNS is reversed from $+1$ to $-1$. The projected surface phonon spectrum for FE2 is shown in Fig.~\ref{figs2}(j), while the surface band dispersion along the corresponding closed loop $C_2$ is presented in Fig.~\ref{figs2}(k). The reversal of the surface-state winding structure accompanies the reversal of the bulk topological charge. These results demonstrate that ferroelectric polarization switching provides an effective means of reversing the topological charge of the phonon CNS in BaAl$_2$O$_4$.


\section{Nonlinear phonon Hall effect in La(OH)$_3$ and BaAl$_2$O$_4$}

The nonlinear phonon Hall effect (NPHE) has been proposed to
exist in non-centrosymmetric phonon systems~\cite{PhysRevB.107.L241107}, and the thermal
current induced at second order in the temperature gradient
can be written as
\begin{equation}
	j_a=\chi_{adb}\nabla_d T\nabla_b T,
\end{equation}
with
\begin{equation}
	\chi_{adb}
	=
	\frac{\tau}{V\hbar^2}
	\sum_{\mathbf{q},n}
	\frac{E_{n,\mathbf{q}}^3}{T^2}
	\frac{\partial\rho_0}{\partial q_d}
	\Omega_{n,ab}(\mathbf{q}).
\end{equation}
Here, $T$ is the temperature and $V$ is the material's volume.
$k_B$ is the Boltzmann constant, and $\hbar$ is the reduced
Planck constant. $\mathbf{q}$ is the phonon Bloch wave vector,
and $n$ is the band index. The phonon relaxation time $\tau$
depends on $\mathbf{q}$ and $n$ and is understood to be
included inside the summation when this dependence is retained.
$\rho_0$ and $E_{n,\mathbf{q}}$ are the equilibrium phonon
distribution function and energy, respectively.
$\Omega$ represents the phonon Berry curvature.
$a$, $d$, and $b$ (equivalent to $x$, $y$, and $z$)
serve as Cartesian coordinates, with $z$ along the
crystallographic $c$ axis.

The ferroelectric phases of La(OH)$_3$ and BaAl$_2$O$_4$ belong to space group $P6_3$ (No.~173), with point group $C_6$.
This symmetry implies that the response coefficient
$\chi_{adb}$ has the form
\begin{equation}
	\chi_{a,(db)}
	=
	\begin{pmatrix}
		0 & 0 & -\chi_{zxx} &
		0 & 0 & \chi_{xyz} &
		0 & \chi_{xzy} & 0 \\
		
		0 & 0 & -\chi_{xyz} &
		0 & 0 & -\chi_{zxx} &
		-\chi_{xzy} & 0 & 0 \\
		
		\chi_{zxx} & \chi_{xyz} & 0 &
		-\chi_{xyz} & \chi_{zxx} & 0 &
		0 & 0 & 0
	\end{pmatrix},
\end{equation}
where the rows correspond to $a=(x,y,z)$ and the columns
are ordered as $(db)=(xx,xy,xz,yx,yy,yz,zx,zy,zz)$.
Here, the convention
$\Omega_{n,ab}=\epsilon_{abc}\Omega_{n,c}$ is used.

In the main text, we choose the $\chi_{zxx}$ component
as an example to construct an electrically controlled
nonlinear thermal current device. A temperature gradient
along the $x$ direction induces a nonlinear Hall thermal
current along the $z$ direction,
\begin{equation}
	j_z=\chi_{zxx}(\nabla_x T)^2.
\end{equation}

\bibliography{supref}